\documentclass[onecolumn]{IEEEtran}
\usepackage{amsmath, amsthm, amsfonts,amssymb}
\usepackage{algorithmic}
\usepackage{algorithm}
\usepackage{array}
\usepackage{textcomp}
\usepackage{stfloats}
\usepackage{url}
\usepackage{verbatim}
\usepackage{graphicx}

\usepackage{mathrsfs}
\usepackage{caption}
\usepackage{subcaption}
\usepackage{bm}
\usepackage{indentfirst}
\usepackage{subfiles}
\usepackage{float}
\usepackage{longtable}
\usepackage{multirow}
\usepackage{multicol}
\usepackage{xcolor}
\usepackage{latexsym}
\RequirePackage[numbers,sort&compress]{natbib}
\RequirePackage[colorlinks,linkcolor=blue,citecolor=blue,urlcolor=blue]{hyperref}

\newcommand{\bE}{\mathbb{E}}

\newtheorem{theorem}{Theorem}
\newtheorem{remark}{Remark}
\newtheorem{corollary}{Corollary}
\newtheorem{lemma}{Lemma}

\newtheorem{proposition}{Proposition}
\newtheorem{assumption}{Assumption}

\begin{document}

\title{Transfer Learning for Singular Subspace Estimation: Minimax Optimality and Principal-Angle Penalization}

\author{Zhengchi Ma, Chenyin Gao, Rong Ma and Rui Duan
         
\thanks{Zhengchi Ma is with the Department of Electrical \& Computer Engineering at Duke University, Durham, NC 27705 USA (email: zhengchi.ma@duke.edu).}
 
\thanks{Chenyin Gao is with Google Inc., Mountain View, CA 94043 USA (email: gaochenyin@google.com).} 
\thanks{Rong Ma is with the Department of Biostatistics at Harvard University, Boston, MA 02115 USA (email: rongma@hsph.harvard.edu).}

\thanks{Rui Duan is with the Department of Biostatistics at Harvard University, Boston, MA 02115 USA (email: rduan@hsph.harvard.edu).}}

\maketitle

\begin{abstract}
Transfer learning can improve statistical estimation when target data are limited or signals are weak by borrowing information from related sources. For singular subspace estimation from noisy low-rank matrices, principal-angle penalization estimates the target subspace using the leading eigenvectors of the target Gram matrix plus a weighted projection onto the estimated source subspace. Variants of this strategy are widely used in transfer and multi-task PCA, spectral clustering, and data integration, yet its statistical properties remain poorly understood. We develop a theoretical foundation for this framework, which we call penalization-based transfer SVD (PT-SVD). We establish non-asymptotic error bounds that characterize the impact of signal strength, source--target discrepancy, dimensionality, and heterogeneous noise, identify the order of the optimal penalty level, and characterize when transfer provably improves upon target-only estimation. We further derive a minimax lower bound for subspace transfer learning and show that, under suitable conditions, the optimally tuned PT-SVD is minimax optimal. A comparative analysis with Average-SVD and Stack-SVD reveals regimes in which these fixed-weight integration methods are inconsistent or rate-suboptimal, whereas PT-SVD remains consistent or rate-optimal. In addition, we propose a data-driven tuning procedure based on bi-cross-validation with theoretical guarantees, and extend the theory to multi-source transfer learning through two source-aggregation strategies. Simulation studies and an application to large electronic health records data corroborate the theory.
\end{abstract}


\section{Introduction}

The issues of insufficient training data and weak signals pose substantial challenges to effective data analysis in various domains, such as finance \citep{finance1,finance2}, precision medicine \citep{precisionmed1,precisionmed2}, and rare disease studies \citep{raredisease}. To address these challenges, transfer learning has been extensively explored as a means to improve performance on target tasks by leveraging information from related external data sources. In recent years, the successful application of transfer learning in statistics has spurred the development of new methodologies and insights across a broad range of problems. These include high-dimensional linear regression \citep{linearmodel1,linearmodel2,linearmodel3,linearmodel4,linearmodel5}, nonparametric function estimation \citep{nonpara1,nonpara2,nonpara3,nonpara4}, probabilistic graphical models \citep{graph1,graph2,graph3}, matrix completion \citep{liu2025transfer}, among other problems. Comprehensive surveys of transfer learning can be found in \cite{TLsurvey1} and \cite{TLsurvey2}.

Estimating singular subspaces from noisy low-rank matrices is a fundamental task in statistics and machine learning, serving as the foundation for a wide range of methods such as principal component analysis, factor analysis, and spectral clustering, and playing a vital role in diverse applications, including genetics \citep{genetics1,genetics2,genetics3}, electronic health record (EHR) analysis \citep{zhou2023multi}, and econometrics \citep{bai2016econometric}. The theoretical underpinnings of subspace estimation, particularly analyses concerning perturbation bounds, have been extensively investigated in the literature \citep{daviskahantheorem,perturbation2,perturbation6}. These foundational theories have since been extended to address more intricate scenarios, encompassing settings with geometric or computational constraints \citep{structuredPCASVD,constraint2,constraint3}, challenging distance measures \citep{measure1,measure2,measure3}, non-Gaussian or heteroskedastic noise \citep{nonG1,nonG2,nonG3,nonG4}, multi-sample heterogeneity \citep{ding2025kernel,ma2024optimal,baharav2025stacked,chen2025statistical,landa2024entropic}, missing data \citep{missing1,missing2,missing3}, and tensor data \citep{tensor1,tensor2,tensor3}.

When a related source dataset is available, a simple and natural way to transfer information for singular subspace estimation is to augment the spectral objective of the target data with a term that encourages alignment with a subspace estimated from the source. Specifically, the target subspace is estimated by maximizing the usual principal component criterion on the target data plus a weighted term that favors small principal angles between the candidate subspace and the estimated source subspace, where the weight is a tuning parameter that governs the strength of transfer. The resulting estimator is given by the leading eigenvectors of the target Gram matrix augmented by a weighted projection matrix onto the estimated source subspace, and can therefore be computed by a single eigendecomposition. We refer to this strategy as principal-angle penalization and, for ease of reference, to the resulting estimator as the Penalization-based Transfer SVD (PT-SVD) estimator. Its formal definition is given in Section~\ref{mainresults}.

Principal-angle penalization has been used in several areas, either in exactly the form studied here or as one step of a larger procedure. The pretrained-source version of TL-PCA \citep{hendy2024tl} coincides with PT-SVD when all source principal directions are transferred. It augments the principal component analysis (PCA) objective of a data-scarce target task with a penalty on the distance between the projection matrices of the target subspace and a pretrained source subspace, which is equivalent to principal-angle penalization up to a reparametrization of the tuning parameter (see Section~\ref{mainresults}). In other methods, the same penalty is one step of a larger algorithm. Co-regularized spectral clustering \citep{kumar2011co} rewards agreement between the spectral embeddings of different views and updates one view at a time. With the other views held fixed, each update is a PT-SVD step in which the normalized graph Laplacian of the current view plays the role of the target Gram matrix and the embeddings of the other views play the role of the source subspace. The preserving-cluster-membership framework of evolutionary spectral clustering \citep{chi2007evolutionary} performs one such step at each time point, with the current similarity matrix in place of the target Gram matrix and the embedding from the previous time point as the reference subspace. Multi-task PCA \citep{yamane2016multitask} adds the same penalty between every pair of related tasks and estimates all task subspaces jointly. With all but one subspace held fixed, its objective reduces to the PT-SVD criterion, although the joint problem is solved by Riemannian optimization rather than by eigendecompositions.

Other procedures share the spirit of principal-angle penalization without using the same estimator. For example, robust multi-task PCA \citep{liu2026robust} shrinks the estimated projection matrix of each task toward a robustly estimated common center, which pulls the task subspaces together in principal-angle distance. Unlike PT-SVD, which keeps the full target Gram matrix, it operates on the estimated projection matrix of each task. From a Bayesian perspective, the principal-angle penalty can be identified with the logarithm of a matrix Bingham prior density concentrated around the source subspace \citep{hoff2009simulation}, so that, under suitable likelihood models, PT-SVD can also be interpreted as a maximum a posteriori estimator under a source-informed prior (see Section~\ref{mainresults}). By contrast, spectral data-integration methods such as Stack-SVD and Average-SVD \citep{ma2024optimal,yang2025estimating}, in their standard forms, combine the data matrices, or their estimated projection matrices, into a single matrix with weights that are fixed by construction, so the strength of transfer is not adjusted to the relative quality of the target and source. Section~\ref{sec:advantages} compares PT-SVD with these methods.

Despite the prevalence of principal-angle penalization, its statistical properties remain poorly understood. In many of the works above, the penalty is motivated heuristically and evaluated empirically, and the available theoretical guarantees, when provided, are tailored to specific models or algorithms. Consequently, several fundamental questions remain open. First, how do the signal strengths of the target and source, the source--target discrepancy, the dimensions, and the noise levels jointly determine the estimation error, and how should the penalty level be chosen to balance information from the two domains? Second, when does penalization provably improve upon target-only estimation, and to what extent does it protect against negative transfer from biased or weakly informative sources? Third, what are the fundamental statistical limits of subspace transfer learning, and can the penalized estimator attain them? Fourth, how does this framework compare with other spectral integration strategies, such as Average-SVD and Stack-SVD, which combine the target and source with fixed weights and therefore cannot adaptively regulate the strength of transfer when the two domains differ substantially in their subspaces or signal-to-noise ratios? Finally, since the optimal penalty level depends on unknown quantities, how can it be selected from data with theoretical guarantees, and how should information from multiple sources be aggregated?

In this paper, we address these questions by developing a statistical theory for principal-angle penalized transfer learning in singular subspace estimation. We study the PT-SVD estimator described above under a general low-rank signal-plus-noise model that allows the target and source to have different dimensions, signal strengths, and noise levels, and that quantifies the source--target discrepancy through principal angles. Our main contributions are summarized as follows.
\begin{itemize}
    \item \textbf{Non-asymptotic upper bounds.} We establish non-asymptotic risk bounds for an oracle version of PT-SVD that uses the true source subspace, and for the practical version that uses an estimated source subspace (Theorems~\ref{U2penalupper} and \ref{U2hatpenalupper}). The bounds make explicit the bias--variance trade-off induced by the penalty: they recover the exact rate of the target-only SVD when no penalty is imposed and approach the error of the source-only estimator as the penalty level grows, quantify how the source estimation error propagates to the target, and determine the order of the optimal penalty level.
    \item \textbf{When transfer helps.} We characterize regimes in which principal-angle penalization provably improves upon target-only estimation, including regimes in which the target-only estimator is inconsistent while PT-SVD is consistent (Proposition~\ref{improve-to-consistent}), and regimes in which PT-SVD attains a faster convergence rate (Proposition~\ref{imrpove-to-optimalrate}). Moreover, the optimized upper bound is never worse than the bounds at the target-only and source-only endpoints.
    \item \textbf{Minimax lower bound and optimality.} We derive a minimax lower bound for subspace transfer learning in which the source signal enters through a geometry-aware factor determined by the source--target discrepancy (Theorem~\ref{lower}), and show that the optimally tuned PT-SVD attains the minimax-optimal rate under suitable conditions.
    \item \textbf{Comparison with existing integration approaches.} We establish a lower bound for Average-SVD and two-sided bounds for Stack-SVD (Theorems~\ref{averagesvd} and \ref{stacksvd}), showing that these fixed-weight methods can be inconsistent or rate-suboptimal under source--target mismatch and signal imbalance, in regimes where PT-SVD remains consistent or rate-optimal.
    \item \textbf{Data-driven tuning.} We propose a column hold-out bi-cross-validation procedure for selecting the penalty level, and show that the selected tuning parameter is asymptotically oracle-optimal over the candidate grid and, under additional separation conditions, concentrates around an oracle minimizer that is of the theoretically optimal order (Theorem~\ref{thm:BCV-consistency}).
    \item \textbf{Multiple sources.} We extend the theory to multi-source transfer learning by analyzing two source-aggregation strategies, namely a signal-weighted spectral aggregation (Theorem~\ref{weightedAVE} and Corollary~\ref{weightaveragesvdpenalize}) and a Stack-SVD-based aggregation (Proposition~\ref{Stack-SVD} and Corollary~\ref{stacksvdpenalize}).
\end{itemize}
The theoretical findings are illustrated through extensive simulations and an application to learning EHR concept embeddings across age groups using data from the All of Us Research Program.

The remainder of the paper is organized as follows. Section~\ref{mainresults} introduces the problem setup and the PT-SVD estimator, establishes its non-asymptotic upper bounds, and presents the bi-cross-validation tuning procedure together with its theoretical guarantees. Section~\ref{disucssion1} characterizes when transfer improves upon target-only estimation, establishes the minimax lower bound, and compares PT-SVD with Average-SVD and Stack-SVD. Section~\ref{multiplesources} extends the theory to multiple sources. Section~\ref{numerical} presents numerical studies and the real-data application, and Section~\ref{sec:discussion} concludes with a discussion. Additional theoretical results, simulation details, and all proofs are deferred to the Appendix.

\section{Principal-Angle Penalized Transfer Learning: Setup, Error Bounds, and Tuning}\label{mainresults}

\subsection{Notation}
For a matrix $A\in\mathbb{R}^{n\times p}$, write the SVD as $A=U\Sigma V^T$, where $\Sigma=\operatorname{diag}\{\sigma_{1}(A),\sigma_{2}(A),\cdots\}$ with the singular values $\sigma_1(A)\geq\sigma_{2}(A)\geq\cdots\geq0$ in descending order. We use $\sigma_i(A)$ to denote the $i$-th largest singular value of $A$. For matrix norms, $\|A\|=\sigma_{\max}(A)$ is the spectral norm and  $\|A\|_F=\surd{\sum\sigma_i^2(A)}$ is the Frobenius norm. The $\sin\Theta$ distance between matrices A and B is denoted as $||\sin\Theta(A,B)||$. The $\psi_2$-norm of a random variable is denoted as $\|X\|_{\psi_2}=\inf \{t>0:\bE \exp(X^2/t^2)\leq 2\}$. For two scalar sequences $\{a_n\}_{n\geq 1}$ and $\{b_n\}_{n\geq 1}$, we denote $a_n \lesssim b_n$ if there exists a universal constant $C$ such that $a_n\leq Cb_n$ and $a_n \gtrsim b_n$ if $a_n \geq Cb_n$. We denote $a_n \asymp b_n$ if both $a_n\lesssim b_n$ and $b_n \lesssim a_n$. For random sequences \(a_n\) and deterministic positive sequences \(b_n\), 
we write \(a_n = O_p(b_n)\) if \(a_n/b_n\) is bounded in probability, 
and \(a_n = o_p(b_n)\) if \(a_n/b_n \rightarrow_p 0\), where \(X_n \rightarrow_p X\) denotes convergence in probability. We use $\mathbb{O}(n,p)$ to denote the class of orthonormal matrices of dimension $n\times p$.

\subsection{Problem Setup and the PT-SVD Estimator}

To simplify our presentation, we begin by considering two observed data matrices: a target matrix denoted by $Y_0\in \mathbb{R}^{n\times p_0}$ and a source matrix $Y_1\in  \mathbb{R}^{n\times p_1}$. We assume both the target and the source matrices are noisy observations of some low-rank signal matrices, so that they can be viewed as realizations of a low-rank signal-plus-noise model
\begin{equation}\label{model}
    Y_0=X_0+Z_0, \qquad Y_1=X_1+Z_1, 
\end{equation}
where $X_0$ and $X_1$ are low-rank signal matrices, whereas $Z_0$ and $Z_1$ are random noise matrices.
We denote the SVD of the target and source signal matrices by
\begin{equation}\label{svd}
X_0=U_0\Sigma_0V_0^T, \qquad X_1=U_1\Sigma_1V_1^T,
\end{equation}
where $U_i \in \mathbb{O}(n,r)$ and $V_i \in \mathbb{O}(p_i, r)$ represent orthonormal matrices whose columns span the left and right singular subspaces, and $\Sigma_i\in\mathbb{R}^{r\times r}$ are diagonal matrices containing the singular values arranged in non-increasing order. 

Under the assumption that there is a  partial overlap between the left singular subspaces $\text{span}(U_0)$ and $\text{span}(U_1)$ of the two signal matrices $X_0$ and $X_1$, respectively, our goal is to understand how, and to what extent, information in the source data $Y_1$ can be transferred through principal-angle penalization to estimate the target left singular subspace $\text{span}(U_0)$ from the observed target data $Y_0$. In particular, by  (\ref{svd}), we can quantify the degree of information sharing between the source and target data via the difference between the projection matrices of their respective left singular subspaces, characterized by $\|U_0U_0^T-U_1U_1^T\|\le \delta$ for some $0\le \delta\le 1$. This restriction is equivalent to controlling the principal angles between $U
_0$ and $U_1$ by the equivalence of $\|\sin\Theta( U_0, U_1)\|$ and $\|U_0U_0^T-U_1U_1^T\|$. This formulation allows us to rigorously examine the impact of bias in the source data relative to the target subspace and to characterize when, and to what extent, penalization mitigates the risk of negative transfer. For generality, model~(\ref{model}) allows the target and source matrices to have different dimensions, $p_0$ and $p_1$. This flexibility is important in practice, as target and source datasets often contain measurements from different numbers of samples while sharing a common underlying structure. For example, $Y_0$ and $Y_1$ may represent two related datasets collected from $p_0$ and $p_1$ samples, respectively, with the goal of leveraging the source dataset to improve latent factor estimation in the target dataset. As shown below, both $p_0$ and $p_1$ play important roles in determining the fundamental difficulty of the problem. Moreover, our model (\ref{model}) accommodates the realistic setting where the source data themselves can be noisy.

To estimate the singular subspace $U_0$ from $Y_0$ while leveraging the external information contained in the source data $Y_1$, we study the following principal-angle penalized subspace estimator, which formalizes the strategy described in the Introduction.
Given $\hat U_1$, an estimator of $U_1$ based on $Y_1$, we define
\begin{align}\label{U0.hat}
\hat{U}_0&=\mathop{\arg\max}\limits_{U\in \mathbb{O}(n,r)}\left\{\text{tr}(U^TY_0Y_0^TU)+\lambda\text{tr}(U^T\hat{U}_1\hat{U}_1^TU)\right\}.
\end{align}
The first term $\text{tr}(U^TY_0Y_0^TU)$ is maximized by the leading left singular vectors of $Y_0$; the second term $\text{tr}(U^T\hat{U}_1\hat{U}_1^TU)= r- \|\sin\Theta(\hat U_1, U)\|_F^2$ encourages the estimator $\hat U_0$ to have a small principal angle with the subspace $\text{span}(\hat U_1)$ based on the source data; and $\lambda \geq 0$ is a tuning parameter controlling the level of information borrowing from the subspace estimator $\hat U_1$.  When $\hat{U}_1$ is a reliable estimator of $U_1$ and $U_1$ lies close to $U_0$, penalizing the principal angle with respect to $\hat{U}_1$ allows the estimator to effectively leverage useful information from the source data, thereby improving the estimation of $U_0$. In this work, to minimize the uncertainty due to estimating $U_1$ from $Y_1$,  we take $\hat U_1$ as the minimax optimal subspace estimator of $U_1$, defined as the leading $r$ left singular vectors of $Y_1$.  
This estimation framework reveals a fundamental trade-off: when $\lambda$ is small, $\hat{U}_0$ closely approximates the direct SVD estimate based solely on $Y_0$; conversely, as $\lambda$ increases, $\hat{U}_0$ increasingly aligns with $\hat{U}_1$. Hence, careful selection of $\lambda$ is essential to achieve a balance between the target and source data, thereby minimizing the estimation error of the resulting estimator.

Since the objective function in (\ref{U0.hat}) equals $\text{tr}\{U^T(Y_0Y_0^T+\lambda\hat{U}_1\hat{U}_1^T)U\}$, a solution $\hat{U}_0$ is given by the leading $r$ eigenvectors of $Y_0Y_0^T+\lambda\hat{U}_1\hat{U}_1^T$, so that the estimator can be computed by a single eigendecomposition. As discussed in the Introduction, this structure, namely a target Gram matrix augmented by a weighted matrix that carries source information, is shared, explicitly or implicitly, by many existing procedures. For instance, since $\|UU^T-\hat{U}_1\hat{U}_1^T\|_F^2=2r-2\,\text{tr}(U^T\hat{U}_1\hat{U}_1^TU)$ for any $U\in\mathbb{O}(n,r)$, penalizing the squared Frobenius distance between the target and source projection matrices, as in TL-PCA \citep{hendy2024tl}, leads to (\ref{U0.hat}) up to a reparametrization of $\lambda$. Similarly, each update of co-regularized spectral clustering \citep{kumar2011co}, as well as each step of the preserving-cluster-membership framework of evolutionary spectral clustering \citep{chi2007evolutionary}, solves a problem of the same form as (\ref{U0.hat}), in which $Y_0Y_0^T$ is replaced by a normalized graph Laplacian or similarity matrix, and $\hat{U}_1\hat{U}_1^T$ is replaced by the projection matrix onto the spectral embedding of another view or onto the embedding obtained at the previous time point. Moreover, the penalty term $\lambda\,\text{tr}(U^T\hat{U}_1\hat{U}_1^TU)$ is, up to an additive constant, the log-density of a matrix Bingham distribution concentrated around $\text{span}(\hat{U}_1)$ \citep{hoff2009simulation}. Hence $\hat{U}_0$ can also be viewed as a maximum a posteriori estimator under this source-informed prior whenever the target log-likelihood is proportional to $\text{tr}(U^TY_0Y_0^TU)$. Our goal is to provide a rigorous understanding of the statistical behavior of (\ref{U0.hat}). For ease of reference, we refer to $\hat{U}_0$ in (\ref{U0.hat}) as the PT-SVD estimator.

\subsection{Convergence Rates of the PT-SVD Estimator}\label{sec:2.3}

This section establishes non-asymptotic upper bounds on the estimation risk of the PT-SVD estimator $\hat{U}_0$, which elucidate how the benefit of principal-angle penalization depends on the signal strengths, the source--target discrepancy, the dimensions, and the penalty level. Specifically, we study the estimation problem over the following parameter space, which defines the class of low-rank signal matrices under consideration. For some universal constants $L_1\ge L_2>0$ and  $L_3\ge L_4>0$, we define the parameter space $\mathscr{F}$ as
{\small \begin{align}\label{parameterspace1}
\mathscr{F}(\delta, \alpha,\beta, n, p_0, p_1, r) = \left\{\begin{array}{c}X_0 \in \mathbb{R}^{n \times p_0}\\X_1 \in \mathbb{R}^{n \times p_1}\end{array} \begin{array}{c} :\end{array}\begin{array}{c}
       X_i=U_i\Sigma_iV_i^T, ~U_i\in \mathbb{O}(n,r),\\ V_i\in \mathbb{O}(p_i,r),i=0,1,~
      \Sigma_0=\text{diag}(\alpha_1,...,\alpha_r),\\
      \Sigma_1=\text{diag}(\beta_1,...,\beta_r),~\left\|U_0U_0^T-U_1U_1^T\right\|\leq\delta, \\L_1\alpha\geq \alpha_1 \geq \cdots \geq \alpha_r \geq L_2\alpha>0,\\ L_3\beta \geq \beta_1 \geq \cdots \geq \beta_r \geq L_4\beta>0
\end{array} \right\}.
    \end{align}}
The index $\delta$ indicates the overall information sharing between the target and the source signal subspaces, $\alpha$ indicates the overall signal strength of the target matrix, and $\beta$ indicates the overall signal strength of the source matrix.

To rigorously assess  the potential benefits of  principal-angle penalization, we first introduce and analyze an oracle PT-SVD estimator. This oracle estimator serves as a theoretical benchmark by leveraging complete knowledge of the true underlying signal subspace of the source data. While not practically implementable, its analysis provides valuable insights into the optimal performance achievable when perfect side information is available, thereby establishing a theoretical upper bound on the effectiveness of  the penalization approach.

The oracle estimator is defined  in the same form as (\ref{U0.hat}), which incorporates a penalty on the deviation from the true signal subspace $U_1$ of the source data. Formally, it is 
\begin{align} \label{oracle.def}
\tilde{U}_0=\tilde{U}_0(\lambda)&=\mathop{\arg\max}\limits_{U\in \mathbb{O}(n,r)}\left\{\text{tr}(U^TY_0Y_0^TU)+\lambda\text{tr}(U^TU_1U_1^TU)\right\}.
\end{align}
For this oracle estimator, we establish the following theoretical result concerning its rate of convergence as a function of the tuning parameter $\lambda$. Throughout, we assume i.i.d. mean-zero sub-Gaussian noise for both the source and target data. That is, both \(Z_k\in\mathbb R^{n\times p_k}\), $k=0,1$ have independent mean-zero entries satisfying
\[
\mathbb E Z_{k,ij}^2=\sigma^2,
\qquad
\|Z_{k,ij}\|_{\psi_2}=\inf \{t>0:\bE \exp(Z_{k,ij}^2/t^2)\leq 2\}\le \kappa\sigma,
\]
where different fixed variance parameters $\sigma_0$ and $\sigma_1$ for $Z_0$ and $Z_1$ are allowed. 
For notational clarity and simplicity, we present the results with unit noise variance of $\sigma_i^2=1$. Different fixed noise variances only modify the corresponding constants.

\begin{theorem}\label{U2penalupper}
    Suppose the noise matrices $Z_0$ and $Z_1$ contain i.i.d. sub-Gaussian random variables as defined above. Assume that $nr\lesssim p_0$. Then it holds that
    \begin{align} \label{thm1.eq}
\mathop{\sup}\limits_{X_0,X_1\in \mathscr{F}}\mathbb{E}&\left\|\tilde{U}_0\tilde{U}_0^T-U_0U_0^T\right\|_F\lesssim 
        \frac{\left\{nr(\alpha^2+p_0)+\lambda^2r^2\delta^2\right\}^{1/2}}{\alpha^2+\lambda}.
    \end{align}
    \end{theorem}

Theorem \ref{U2penalupper} provides a theoretical guarantee for the oracle PT-SVD estimator, revealing several key aspects of its performance. The estimation error is inversely related to the signal strength of the target, quantified by $\alpha$, indicating that stronger target signals yield more accurate subspace recovery. The error increases with higher dimensions and higher rank, reflecting the greater complexity of estimation in such settings. Moreover, the upper bound also depends on $\delta$, the distance between the true target subspace $U_0$ and the true source subspace $U_1$, with larger values of $\delta$ naturally leading to greater estimation error due to increased bias.

The risk upper bound (\ref{thm1.eq}) suggests the existence of an optimal $\lambda$ that minimizes the estimation risk over the parameter space $\mathscr{F}$, highlighting the necessity of balancing the information from the target data and the source data. Specifically, by minimizing the right-hand side of (\ref{thm1.eq}) with respect to $\lambda$, we obtain the order-wise optimal tuning parameter for the established upper bound \[\lambda_{\text{opt}}\asymp \frac{n(\alpha^2+p_0)}{\alpha^2r\delta^2}.\] The closed-form expression of the corresponding risk  is given in Eq (\ref{closedexpression1}) of the Appendix. 

The theoretical relevance of our risk upper bound can be further elaborated by examining some extreme cases. In the definition (\ref{oracle.def}) of the oracle estimator, as $\lambda$ approaches zero, the estimator $\tilde U_0(\lambda)$ effectively reduces to the leading $r$ left singular vectors $\check U_0\in \mathbb{O}(n,r)$ of $Y_0$, whose exact rate under unit variance has been established in Theorems 3 and 4 of \cite{caizhang2018}:
\begin{equation} \label{svd.rate}
\mathop{\sup}\limits_{X_0,X_1\in \mathscr{F}}\mathbb{E}\left\|\check U_0\check U_0^T-U_0U_0^T\right\|_F\asymp \frac{\left\{nr(\alpha^2+p_0)\right\}^{1/2}}{\alpha^2}\wedge r^{1/2}.
\end{equation}
Comparing (\ref{svd.rate}) with our risk upper bound (\ref{thm1.eq}) in Theorem \ref{U2penalupper}, we see that our upper bound sharply recovers the exact rate of convergence in this special case where no knowledge is transferred from the source.
On the other hand, as $\lambda$ tends to infinity, the subspace estimator converges to $U_1$ (up to an orthonormal transformation of its columns) by definition. In this case, the estimator behaves essentially like a deterministic matrix, and its error bound according to Theorem \ref{U2penalupper} has a limiting form
\[
\lim_{\lambda \to\infty}\frac{\left\{nr(\alpha^2+p_0)+\lambda^2r^2\delta^2\right\}^{1/2}}{\alpha^2+\lambda}=r\delta,
\]
reflecting the inherent subspace distance between $U_0$ and $U_1$. This observation again aligns with our intuition, suggesting the usefulness of our risk bound.

From a non-asymptotic perspective, when the target signal \(\alpha\) is weak, the target-only bound in \eqref{svd.rate} can be large. In contrast, the transfer bound in Theorem \ref{U2penalupper} allows \(\lambda\) to enlarge the denominator from \(\alpha^2\) to \(\alpha^2+\lambda\), reducing the target-driven error at the cost of an additional subspace-misalignment term involving \(\delta\). When \(\delta\) is sufficiently small, this additional cost can be much smaller than the original target-only error, leading to a substantial improvement.

Having analyzed the performance of the oracle PT-SVD estimator with access to the true source subspace $U_1$, we now proceed to present our results on the rate of convergence of the  empirical PT-SVD estimator $\hat U_0$ in (\ref{U0.hat}). The following theorem provides an upper bound on its estimation risk  over parameter space $\mathscr{F}$.

\begin{theorem}\label{U2hatpenalupper}
    Suppose the assumptions of Theorem \ref{U2penalupper} hold. It then follows that
    \begin{align} \label{thm2.eq}
\mathop{\sup}\limits_{X_0,X_1\in \mathscr{F}}\mathbb{E}&\left\|\hat{U}_0\hat{U}_0^T-U_0U_0^T\right\|_F\lesssim 
        \frac{\left\{nr(\alpha^2+p_0)+\lambda^2r^2(\delta^2+n(\beta^2+p_1)/\beta^4)\right\}^{1/2}}{\alpha^2+\lambda}.
    \end{align}
    \end{theorem}

The implications of Theorem \ref{U2hatpenalupper} closely parallel those of Theorem \ref{U2penalupper} for the oracle estimator, particularly showing an inverse relationship with signal strength and increasing error with dimensionality, rank, and subspace misalignment $\delta$. A key distinction, however, is the presence of an additional term, $n(\beta^2 + p_1)/\beta^4$, in the upper bound of Theorem \ref{U2hatpenalupper}. Analogous to the estimation risk (\ref{svd.rate}), we have the spectral norm case
\begin{equation}\label{U1.hat}
\mathop{\sup}\limits_{X_0,X_1\in \mathscr{F}}\mathbb{E}\left\|\hat U_1\hat U_1^T-U_1U_1^T\right\|\asymp \frac{\left\{n(\beta^2+p_1)\right\}^{1/2}}{\beta^2}\wedge 1.
\end{equation}
It can be seen that the additional term  arises from  estimating $U_1$ with $\hat{U}_1$ based on the noisy source data $Y_1$. This term quantifies the propagation of uncertainty from the source subspace estimation into the final error bound for $\hat{U}_0$. It underscores a fundamental aspect of information transfer in practice: the overall performance of the transfer-learning subspace estimator critically depends on the quality of the source subspace estimation. In this regard, Theorem \ref{U2hatpenalupper} demonstrates that more accurate estimation of $U_1$ directly yields a tighter, and hence improved, upper bound on the estimation error of $U_0$.

As in the oracle case, we can derive the optimal tuning parameter $\lambda_{\text{opt}}$ that minimizes the established risk upper bound in (\ref{thm2.eq}), which is 
\[
\lambda_{\text{opt}} \asymp \frac{n(\alpha^2+p_0)}{\alpha^2r(\delta^2+n(\beta^2+p_1)/\beta^4)}.
\]
The corresponding risk also has a closed-form expression, which is given in Eq (\ref{closedexpression2}) of the Appendix. In addition, later in Section \ref{section3.1}, we analyze in detail the performance of PT-SVD at $\lambda_{\text{opt}}$. In particular, under additional conditions, we show that PT-SVD with optimal $\lambda_{\text{opt}}$ achieves minimax optimality.
The expression of $\lambda_{\text{opt}}$ reflects the previously discussed trade-off between the target and source data. On the one hand, a smaller distance between $U_0$ and $U_1$, or a more accurate estimation of $U_1$, yields a larger penalty. On the other hand, a stronger target signal strength $\alpha$ corresponds to a smaller optimal tuning parameter $\lambda_{\text{opt}}$ and thus a weaker penalty, indicating that when the target data contain sufficiently strong signals, less information needs to be borrowed from the source to achieve accurate estimation.

\subsection{Tuning Parameter Selection}\label{tuning}

\begin{figure*}[hbt!]
  \centering
  \begin{subfigure}[t]{0.33\textwidth}
    \centering
    \includegraphics[width=\linewidth]{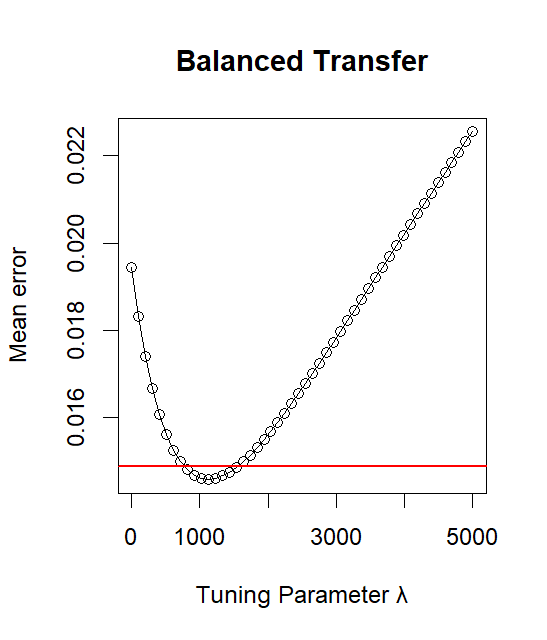}
  \end{subfigure}\hfill
  \begin{subfigure}[t]{0.33\textwidth}
    \centering
    \includegraphics[width=\linewidth]{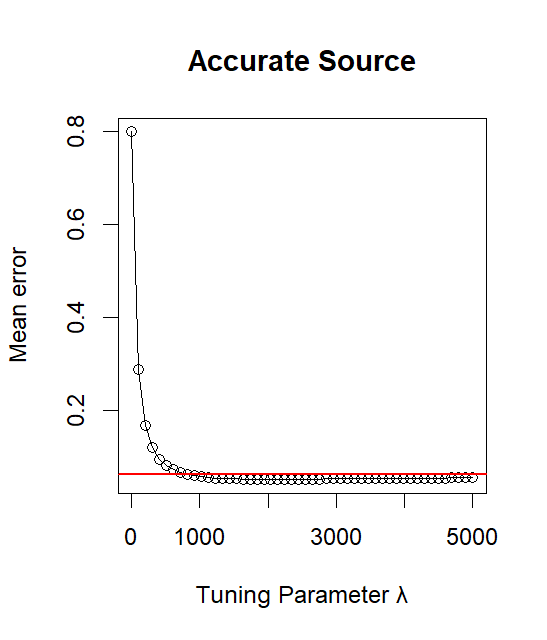}
  \end{subfigure}\hfill
  \begin{subfigure}[t]{0.33\textwidth}
    \centering
    \includegraphics[width=\linewidth]{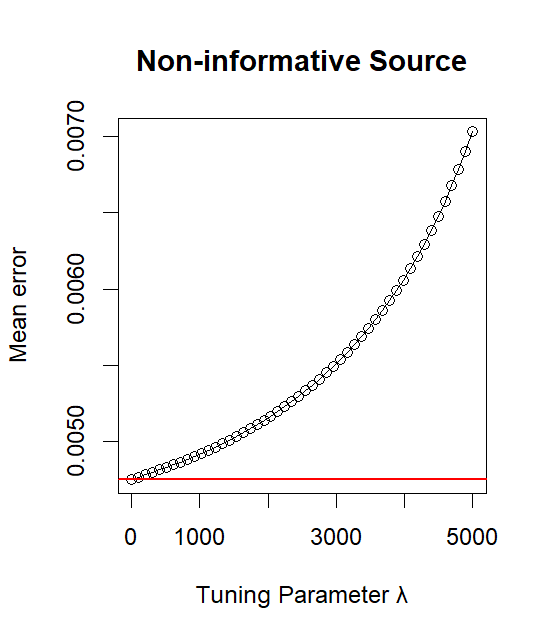}
  \end{subfigure}\hfill

  \caption{Bi-cross-validation tuning performance under three source informativeness regimes.
  Each panel plots the mean subspace estimation error as a function of the tuning parameter $\lambda$ (black circles),
  computed by evaluating the estimator at a grid of $\lambda$ values and averaging over 100 repeated  simulations.
  The red horizontal line shows the mean error attained at the data-driven choice $\hat\lambda$
  returned by bi-cross-validation,  averaged over 100 repetitions. The left panel considers moderate subspace misalignment and strong signals in both target and source data. The middle panel considers the case where the target has weak signal strength while the source has  a small misalignment with the target and a  strong signal strength. The right panel demonstrates the case where the source data are completely non-informative.} 
  \label{fig:BCV}
\end{figure*}

The practical performance of principal-angle penalization hinges on the choice of $\lambda$, which governs how much information is borrowed from the source. In existing applications of this framework, the penalty level is typically set by heuristics or generic validation, and theoretical guarantees for data-driven choices of $\lambda$ are, to the best of our knowledge, largely lacking.
Since the theoretically optimal tuning parameter depends on unknown quantities, we propose a practical Column Hold-Out Bi-Cross-Validation framework to select the tuning parameter $\lambda$. Bi-cross-validation is widely used for matrix inference problems \citep{owen2016bi,zohar2020bi}.

To perform the $K$-fold column hold-out bi-cross-validation, we first split the columns of $Y_0$ into $K$ folds. For each fold $k$, we fit the PT-SVD estimator $\hat{U}^{(-k)}_0(\lambda)$ on the remaining columns. Then we score the held-out columns by projection error
\[
\text{Err}_{\text{BCV}}(\lambda)=\frac{1}{K}\sum_{k=1}^{K}\left\|(I-\hat{U}^{(-k)}_0(\lambda)\hat{U}^{(-k)}_0(\lambda)^T )Y_{0,k}\right\|_F^2.
\]
We select $\lambda$ by minimizing the error over the candidate grid.

Figure~\ref{fig:BCV} presents simulation results illustrating the effectiveness of the bi-cross-validation rule for selecting $\lambda$, with details of the simulation design provided in Appendix \ref{sec:additionalnumerical}. Across a range of settings, bi-cross-validation selects $\hat{\lambda}$ with error close to the oracle minimum.

Next, we give the theoretical properties of the bi-cross-validation selected parameter. Let
\(
P_0=U_0U_0^T\),  \(P_1=U_1U_1^T\).
Let \(\widehat U_1\) be the leading \(r\) left singular vectors of \(Y_1\), and define
\(
\widehat P_1=\widehat U_1\widehat U_1^T
\).
For any \(\lambda\ge 0\), denote the full-data PT-SVD estimator as $\widehat U_0(\lambda)$. Now split the target columns into \(K\) folds,
\(
\{1,\ldots,p_0\}
=
I_1\cup\cdots\cup I_K\), 
\(I_j\cap I_k=\varnothing\).
Let
\(
m_k=|I_k|\), 
\(
Y_{0,k}=Y_0[:,I_k]\), 
\(Y_{0,-k}=Y_0[:,I_k^c]\).
Similarly define
\(
X_{0,k}=X_0[:,I_k]\), 
\(Z_{0,k}=Z_0[:,I_k]\).
For fold \(k\), define the training-fold PT-SVD estimator
\[
\widehat U_{0,-k}(\lambda)
=
\arg\max_{U\in\mathbb O(n,r)}
\left\{
\operatorname{tr}(U^T Y_{0,-k}Y_{0,-k}^T U)
+
\lambda\operatorname{tr}(U^T\widehat P_1U)
\right\},
\]
and
\(
\widehat P_{0,-k}(\lambda)
=
\widehat U_{0,-k}(\lambda)
\widehat U_{0,-k}(\lambda)^T
\).
Let \(\Lambda_n\subset[0,\infty)\) be the finite candidate grid for \(\lambda\), and let
\(
M_n=|\Lambda_n|\).
The bi-cross-validation tuning parameter is
\(
\widehat\lambda
=
\arg\min_{\lambda\in\Lambda_n}
{\rm Err}_{\rm BCV}(\lambda)
\).
Define the oracle bi-cross-validation signal loss
\[
\mathcal L_n(\lambda)
=
\frac1{\alpha^2}
\sum_{k=1}^K
\left\|
\left(I-\widehat P_{0,-k}(\lambda)\right)X_{0,k}
\right\|_F^2.
\]
Define the oracle minimizer set
\(
\Lambda_n^\star
=
\arg\min_{\lambda\in\Lambda_n}
\mathcal L_n(\lambda)
\).
If the minimizer is unique, write
\(
\Lambda_n^\star=\{\lambda_n^\star\}\). Define the tuning-distance
\(
\Delta_n(\lambda,\lambda')
=
|\lambda-\lambda'|/
(\lambda_{\rm ref}+\lambda')
\).
For a set \(A\subset[0,\infty)\), define
\(
\Delta_n(\lambda,A)
=
\inf_{\lambda'\in A}
|\lambda-\lambda'|/(\lambda_{\rm ref}+\lambda')
\). We make the following assumptions:

\begin{assumption}\label{assumption1}
Assume the following hold:

\begin{itemize}
    \item
 The target and source signals have rank \(r\). Their singular values satisfy
\(
L_1\alpha
\ge
\sigma_1(X_0)
\ge
\cdots
\ge
\sigma_r(X_0)
\ge
L_2\alpha>0
\),
and
\(
L_3\beta
\ge
\sigma_1(X_1)
\ge
\cdots
\ge
\sigma_r(X_1)
\ge
L_4\beta>0
\).
The source and target left singular subspaces satisfy
\(
\|P_0-P_1\|\le\delta
\).
The entries of \(Z_0\) are independent, mean-zero, variance-\(\sigma^2\) sub-Gaussian random variables satisfying
\(
\|Z_{0,ij}\|_{\psi_2}\le \kappa\sigma
\)
for some fixed constant \(\kappa>0\).

\item Let
\(
t_n=\log(KM_n).
\)
Assume the signal strength is large enough and the grid size is controlled such that
\[
b_n
=
\sigma^2\surd(Knp_0t_n)/\alpha^2
+
\sigma^2Kt_n/\alpha^2
+
\sigma\surd(Krt_n)/\alpha\to 0
.\]

\item Fix a deterministic reference scale
\(
\lambda_{\rm ref}>0\).
For every fixed \(\epsilon>0\), define
\[
\omega_n(\epsilon)
=
\inf_{\lambda\in\Lambda_n:
\Delta_n(\lambda,\Lambda_n^\star)\ge\epsilon}
\left\{
\mathcal L_n(\lambda)
-
\inf_{\lambda'\in\Lambda_n}\mathcal L_n(\lambda')
\right\}.
\]
Assume
\(
b_n/\omega_n(\epsilon)
\rightarrow_p0
\)
for every fixed \(\epsilon>0\).

\item The grid contains at least one candidate of the theoretical order. That is, there exists \(\lambda_n^\dagger\in\Lambda_n\) such that
\(
\lambda_n^\dagger\asymp\lambda_{\rm opt}\).
Assume further that there exist constants
\(
0<c_0<1<C_0<\infty
\)
and a positive sequence \(\eta_n>0\) such that, with probability tending to one,
\[
\inf_{\lambda\in\Lambda_n:
\lambda<c_0\lambda_{\rm opt}
\ \text{or}\
\lambda>C_0\lambda_{\rm opt}}
\left\{
\mathcal L_n(\lambda)
-
\mathcal L_n(\lambda_n^\dagger)
\right\}
\ge
\eta_n
.\]
\end{itemize}
\end{assumption}

We then have the following theorem.
\begin{theorem}\label{thm:BCV-consistency}
    Suppose the first two conditions in Assumption \ref{assumption1} hold. Then
    \[
\mathcal L_n(\widehat\lambda)
=
\inf_{\lambda\in\Lambda_n}
\mathcal L_n(\lambda)
+
O_p(b_n)=\inf_{\lambda\in\Lambda_n}
\mathcal L_n(\lambda)
+o_P(1).
\]
If the third assumption also holds, then
\(
\Delta_n(\widehat\lambda,\Lambda_n^\star)
\rightarrow_p0
\). If the fourth assumption also holds, then the oracle minimizer satisfies, with probability tending to one,
\[
\lambda_n^\star\asymp\lambda_{\mathrm{opt}}\asymp \frac{n(\alpha^2+p_0)}{\alpha^2r(\delta^2+n(\beta^2+p_1)/\beta^4)}.
\]
\end{theorem}

Theorem \ref{thm:BCV-consistency} shows that the bi-cross-validation-selected tuning parameter is asymptotically oracle-optimal over the candidate grid. In particular, the bi-cross-validation criterion uniformly approximates the oracle signal loss, so the selected value $\widehat{\lambda}$ achieves the same loss as the best grid candidate up to a negligible error. Moreover, under a separation condition on the oracle loss curve, $\widehat{\lambda}$ concentrates near the oracle minimizer. The resulting order of $\lambda_n^\star$ agrees with the theoretically optimal tuning parameter, reflecting the same bias-variance trade-off as in previous theorems, and the effectiveness of the bi-cross-validation tuning method.

\section{Comparative Theoretical Analysis and Minimax Optimality}\label{disucssion1}

\subsection{Benefits of Principal-Angle Penalization over Target-Only Estimation}\label{section3.1}

A basic question for any transfer learning procedure is whether, and to what extent, borrowing information from the source improves upon target-only estimation. For principal-angle penalization, one expects the benefit to be most pronounced when estimation based solely on the target dataset is statistically challenging, such as in cases with limited sample sizes or low signal-to-noise ratios in the target data. In this section, we make this intuition precise.

First, we emphasize that the target-only  estimator $\check{U}_0$ and the source-only estimator $\hat{U}_1$ are special cases of the PT-SVD estimator, obtained by setting $\lambda = 0$ and $\lambda = \infty$, respectively. The optimized PT-SVD upper bound is no worse than the corresponding bounds at the target-only and source-only endpoints.
More pragmatically, for any large enough tuning parameter satisfying 
\[\lambda \gtrsim \left(\frac{nr(\alpha^2+p_0)}{\delta^2+n(\beta^2+p_1)/\beta^4}\right)^{1/2}-\alpha^2,\] the resulting PT-SVD estimator effectively behaves like the source-only estimator $\hat{U}_1$, achieving the same convergence rate to $U_1$ as in (\ref{U1.hat}). 

Next, we demonstrate how a properly tuned PT-SVD estimator can outperform the target-only estimator by leveraging informative source data. We first consider an extreme scenario where the signal strength of the target data is so low that the minimax optimal target-only subspace estimator $\check U_0$ fails to yield a consistent estimate, whereas the source data remain informative. Specifically, in light of the estimation risks given in (\ref{svd.rate}) and (\ref{U1.hat}), we consider the setting where 
\begin{equation} \label{cond1}
    \alpha^2\lesssim \left\{nr(nr+p_0)\right\}^{1/2}, \qquad \beta^2\gg \left\{nr(nr+p_1)\right\}^{1/2},\qquad \delta\to 0.
\end{equation}
The first two conditions imply that $\check U_0$ is inconsistent for estimating $U_0$, whereas $\hat U_1$ is a consistent estimator of $U_1$. The last condition ensures that the source data is informative for the target subspace $U_0$.
In this regime, we show that whenever the tuning parameter is optimally chosen or sufficiently large, the PT-SVD estimator effectively transfers information from the source data to achieve consistent estimation of $U_0$, thereby improving upon the target-only estimator. This result is formalized in the following proposition.

\begin{proposition}\label{improve-to-consistent}
    Suppose the assumptions of Theorem \ref{U2hatpenalupper} and condition  (\ref{cond1}) hold. Assume a finite rank $r=O(1)$. Then the upper bound in Theorem \ref{U2penalupper} for the target-only estimator $\check U_0$ does not converge to 0. However, 
    when choosing a large enough parameter $\lambda\gg \left\{nr(nr+p_0)\right\}^{1/2}$, we have
    \[
    \mathop{\sup}\limits_{X_0,X_1\in \mathscr{F}}\mathbb{E}\left\|\hat{U}_0\hat{U}_0^T-U_0U_0^T\right\|_F\to 0 \quad \text{as}~~\alpha, \beta\to \infty.
    \]
    Moreover, the optimal parameter $\lambda_{\text{opt}}$ is large enough to belong to the regime $\lambda_{\text{opt}}\gg \left\{nr(nr+p_0)\right\}^{1/2}$.
\end{proposition}

For convergence, the requirement $\lambda\gg \left\{nr(nr+p_0)\right\}^{1/2}$ in the above proposition could be further relaxed to  $\lambda \gg \left\{nr(\alpha^2+p_0)\right\}^{1/2}$, especially for small $\alpha \ll \left\{nr(nr+p_0)\right\}^{1/2}$. 
Furthermore, we show that even when the target data matrix exhibits strong signal strength, borrowing information from the source data can still improve the estimation performance, provided the signal subspace of the source data is sufficiently informative about the target subspace. In the next proposition, we establish that  when $\delta\to0$ at a sufficiently fast rate, the optimally tuned PT-SVD estimator is guaranteed to achieve an improved rate under the conditions specified. 

\begin{proposition}\label{imrpove-to-optimalrate}
   Under the assumptions of Theorem \ref{U2hatpenalupper},  suppose the strong signal strength conditions hold that 
$\beta^2 \gtrsim p_1$ and $\alpha^2 \gtrsim p_0$. Suppose the distance between the true subspaces satisfies  $\delta\lesssim n^{^{1/2}}/\beta$ and the rank is finite $r=O(1)$.
Then, choosing $\lambda=\lambda_{\textup{opt}}$, we have
\begin{equation}\label{opt.rate}
    \mathop{\sup}\limits_{X_0,X_1\in \mathscr{F}}\mathbb{E}\left\|\hat{U}_0\hat{U}_0^T-U_0U_0^T\right\|_F\lesssim \frac{\left\{ n(\alpha^2+\beta^2+p_0)\right\}^{1/2}}{\alpha^2+\beta^2}.
\end{equation}
\end{proposition}

The conditions imposed on the signal strengths $\alpha$ and $\beta$ are  mild. In particular, when the dimensions are comparable ($n \asymp p_0 \asymp p_1$), the requirements $\alpha^2 \gtrsim p_0$ and $\beta^2 \gtrsim p_1$
correspond to the signal scale required for nontrivial target-only and
source-only subspace estimation, respectively. Consistency of the individual
subspace estimators requires the stronger conditions $\alpha^2 \gg p_0$
and $\beta^2 \gg p_1$, respectively.

For the upper bound in Proposition \ref{imrpove-to-optimalrate}, it is straightforward to identify the settings where the convergence rate of PT-SVD surpasses that of direct SVD on the target. Both the convergence rates of the target-only estimator in (\ref{svd.rate}) and the optimally tuned PT-SVD estimator in (\ref{opt.rate}) admit the general form $\left\{n(x+p_0)\right\}^{1/2}/x$, where $x=\alpha^2$
 for the target-only estimator and $x=\alpha^2+\beta^2$
 for the PT-SVD estimator. Since the function $\left\{ n  (x +  p_0)\right\}^{1/2}/x$ is strictly decreasing in $x$, the PT-SVD estimator exhibits improved performance over the target-only estimator whenever $\beta$ is substantially larger than $\alpha$. This situation arises naturally in many transfer learning applications, where the need for borrowing information stems from prior knowledge that the source data possess stronger signal strength, thereby improving estimation on the target dataset.

\subsection{Minimax Lower Bound and Optimality of PT-SVD}\label{sec:minimax}

In this section, we establish a minimax lower bound for the subspace estimation problem considered in this paper. Minimax lower bounds are fundamental theoretical tools in statistical inference, quantifying the inherent limits of estimation accuracy for any estimator within a given class of problems. They provide a worst-case performance benchmark, representing the highest achievable precision under the most challenging parameter configurations.

Crucially, by comparing the upper bounds derived for the PT-SVD estimator in Section~\ref{sec:2.3} with this corresponding minimax lower bound, we can ascertain its minimax rate optimality. This comparison is essential for understanding whether principal-angle penalization achieves the best possible performance up to a constant factor.

The following theorem presents the minimax lower bound for the estimation of the target subspace $U_0$ under the specified parameter space:
\begin{theorem}\label{lower}
   Under the assumptions of Theorem \ref{U2penalupper}, suppose $\alpha^2+(1-\delta^2)\beta^2 \gtrsim p_0$ and $r\le n/3$. 
   When estimating within the parameter space (\ref{parameterspace1}), we have the minimax lower bound that
    \[
\inf_{\hat U}
\sup_{(X_0,X_1)\in\mathscr F}
\mathbb{E}
\left\|
\hat U\hat U^T-U_0U_0^T
\right\|_F
\gtrsim
\frac{
\left\{
nr\left[
\alpha^2+(1-\delta^2)\beta^2+p_0
\right]
\right\}^{1/2}
}{
\alpha^2+(1-\delta^2)\beta^2
}\wedge r^{1/2}.
\]
\end{theorem}

In the assumption, the factor $1-\delta^2$ encodes how aligned the target and source subspaces are. By definition, $\|U_0U_0^T-U_1U_1^T\|\leq \delta$. By the property of projection distance, $\|U_0U_0^T-U_1U_1^T\|\leq 1$, where equality holds if and only if $U_0$ and $U_1$ have a large first principal angle such that $\|\sin\Theta(U_0,U_1)\|=1$. In this case, $1-\delta^2=0$, information from the source is almost non-informative in rate for the target, and the weight on $\beta$ (source signal strength) should be zero, which means $\beta$ does not contribute to the final rate. Consequently, the factor $1-\delta^2$ serves as a geometry-aware weight that interpolates between full transfer ($\delta^2=0$) and no transfer ($\delta^2=1$), justifying its appearance in the assumption and the rate.

Theorem \ref{lower} establishes the minimax lower bound for the class of subspace estimation problems considered here. It is worth noting that this result bears a close resemblance to the minimax lower bounds previously derived for both total and partial shared subspace scenarios in \cite{ma2024optimal}. In particular, when $\delta$ is bounded by a sufficiently small constant ($0\le \delta<1-\epsilon$ for some constant $\epsilon>0$),  
the above minimax lower bound reduces to the following form
\begin{equation}\label{minimaxnodelta}
    \mathop{\inf}\limits_{\Tilde{U}}\mathop{\sup}\limits_{X_0,X_1\in \mathscr{F}}\mathbb{E}\left\|\Tilde{U}\Tilde{U}^T-U_0U_0^T\right\|_F \gtrsim 
        \frac{\left[nr(\alpha^2+\beta^2+p_0)\right]^{1/2}}{\alpha^2+\beta^2}.
\end{equation}
This form of  minimax lower bound is particularly useful for assessing the performance of the PT-SVD estimator. Specifically, by comparing the upper bound established in Proposition \ref{imrpove-to-optimalrate} with the minimax lower bound in (\ref{minimaxnodelta}), we find that the optimally tuned PT-SVD estimator attains the minimax optimal rate of convergence. This result implies that, under the conditions of Proposition \ref{imrpove-to-optimalrate}, principal-angle penalization not only improves upon the convergence rate of direct SVD on the target data $Y_0$, but also achieves the minimax optimal rate within the specified parameter space $\mathscr{F}$. This underscores the effectiveness of the optimally tuned PT-SVD estimator in leveraging auxiliary information to reach the fundamental limits of estimation.

\subsection{Comparison with Existing Integration Approaches}\label{sec:advantages}

This section compares principal-angle penalization with two other widely used data integration techniques for subspace estimation, namely the Average-SVD and the Stack-SVD approaches. Like PT-SVD, both methods combine target and source information into a single matrix before a spectral decomposition. Unlike PT-SVD, however, the relative contributions of the target and source are fixed by construction rather than tuned to their relative quality. While these methods are widely used for combining information from multiple matrices, we characterize when and why they may not be suited for the transfer learning problem considered in this paper, thereby identifying the regimes in which the adaptivity offered by the penalty parameter $\lambda$ yields provable advantages.

We first consider the Average-SVD method.
The Average-SVD method, closely related to projection-aggregation approaches studied in aJIVE \citep{yang2025estimating}, Distributed PCA \citep{fan2019distributed,constraint2}, and Principal Angle Analysis \citep{feng2018angle}, is a popular method for subspace estimation across multiple matrices and has been extensively studied in recent statistical research. Briefly, for a collection of noisy matrices $\{Y_i\}_{1 \le i \le K}$ whose underlying low-rank signal matrices share similar left singular subspaces, the Average-SVD estimator is defined as the leading $r$ eigenvectors of
\begin{equation}\label{ave}
    \hat{\Sigma}_{\text{ave}}=\frac{1}{K}\sum_{i=1}^K \hat{U}_i\hat{U}_i^T,
\end{equation}
where each $\hat{U}_i$ contains the leading $r$ left singular vectors of $Y_i$.
Under suitable conditions, particularly when the principal angles between the true singular subspaces $\{U_i\}$ are sufficiently small and the signal strengths across datasets are well balanced, recent studies have shown that Average-SVD achieves excellent performance in subspace estimation tasks \citep{yang2025estimating}.

However, our analysis shows that, in the context of transfer learning with $K=2$, particularly under challenging scenarios characterized by unbalanced signal strengths between the two matrices, the subspace estimator based on the Average-SVD approach exhibits substantial limitations as compared with the  penalization approach.

To simplify our presentation, we focus on the rank-one setting, where the target and the source signal matrices are  \(X_0=\alpha u_0 v_0^T\in \mathbb{R}^{n\times p_0}, ~ X_1=\beta u_1 v_1^T\in \mathbb{R}^{n\times p_1}\), with \(\alpha,~\beta\) being the true singular values while \(u_i\in \mathbb{O}(n,1),~v_i\in \mathbb{O}(p_i,1),~i=0,1,\) are the singular vectors satisfying \(\|u_0u_0^T-u_1u_1^T\|=\delta\). Clearly, $(X_0, X_1)$ belongs to the parameter space $\mathscr{F}$ defined earlier with $r=1$. Let $\bar{u}_0$ denote the Average-SVD estimator of the target subspace $u_0$. The following theorem reveals an intrinsic limitation of the Average-SVD estimator in accommodating discrepancies between the target and source signal subspaces.

\begin{theorem}\label{averagesvd}
    Suppose the assumptions of Theorem \ref{U2penalupper} hold. Denote the first left singular vectors of $Y_0$ and $Y_1$ by $\hat{u}_0$ and $\hat{u}_1$, respectively. Then, under the above rank-one  setup, for some constant $c>0$, it holds that
    \[
    \mathbb{E}\left\|\bar{u}_{0}\bar{u}_{0}^T-u_0u_0^T\right\|\geq \frac{\delta}{4}-c\left\{\left(\frac{n(\alpha^2+p_0)}{\alpha^4}\right)^{1/2}+\left(\frac{n(\beta^2+p_1)}{\beta^4}\right)^{1/2}\right\}.
    \]
\end{theorem}

Recall that in Proposition \ref{imrpove-to-optimalrate}, we have established that under the additional signal strength conditions $\alpha^2\gtrsim p_0$ and $\beta^2\gtrsim p_1$, for any subspace discrepancy $\delta \lesssim n^{1/2}/\beta$, the optimally tuned PT-SVD estimator attains the minimax optimal rate  (\ref{opt.rate}). In particular, when $\alpha \gg \beta$, we have
$
\mathbb{E} \|\hat u_0\hat u_0^T-u_0u_0^T\|\lesssim \left\{n(\alpha^2+p_0)\right\}^{1/2}/\alpha^2,
$
where $\hat u_0$ is the optimally tuned PT-SVD estimator.
However, under the same set of conditions, Theorem \ref{averagesvd} implies that,
when the target and source subspaces are not sufficiently close, for
example when
\begin{equation*}
\delta
=
C_0\frac{\{n(\beta^2+p_1)\}^{1/2}}{\beta^2}
\asymp
C_0\frac{n^{1/2}}{\beta},
\end{equation*}
for a sufficiently large constant $C_0>0$, the Average-SVD estimator
$\bar u_0$ satisfies
\begin{equation*}
\mathbb{E}\left\|\bar{u}_{0}\bar{u}_{0}^T-u_0u_0^T\right\|\gtrsim\left(\frac{n(\beta^2+p_1)}{\beta^4}\right)^{1/2}\gg \left(\frac{n(\alpha^2+p_0)}{\alpha^4}\right)^{1/2}\gtrsim \mathbb{E} \|\hat u_0\hat u_0^T-u_0u_0^T\|.
\end{equation*}
In this case, the convergence rate of Average-SVD is substantially slower than that of PT-SVD. This difference arises because, when the source data are noisy and not highly informative about the target subspace, Average-SVD indiscriminately incorporates information from the source, whereas PT-SVD adaptively balances the contributions from the source and target according to their relative quality.

Another important case of  interest arises when $\delta\to c> 0$ for some constant $c$, and $\alpha$ and $\beta$ are sufficiently large. In this case,  the target-only estimator is a consistent estimator of $U_0$ while the source subspace $U_1$ is less informative. In this setting, as noted earlier, PT-SVD performs no worse than the target-only estimator, thereby retaining statistical consistency, whereas the Average-SVD estimator remains inconsistent, as established in Theorem \ref{averagesvd}:
\[
    \mathbb{E}\left\|\bar{u}_{0}\bar{u}_{0}^T-u_0u_0^T\right\|\geq \frac{\delta}{4}-c\left\{\left(\frac{n(\alpha^2+p_0)}{\alpha^4}\right)^{1/2}+\left(\frac{n(\beta^2+p_1)}{\beta^4}\right)^{1/2}\right\}\to c.
    \]
Similarly, the performance of Average-SVD is severely degraded by the imprecise source, as it assigns equal weights to the source and target datasets regardless of their relative quality.

We next consider the Stack-SVD method. The Stack-SVD method, which forms the basis of many existing concatenation-based data integration algorithms \citep{ma2024optimal,hie2019efficient,argelaguet2020mofa+,gan2025arch}, has also been widely applied across diverse domains. Using the notation introduced above, for a collection of noisy matrices $\{Y_i\}_{1\le i\le K}$ with $Y_i\in\mathbb{R}^{n\times p_i}$, the Stack-SVD subspace estimator $\hat{u}_s$ is defined as the leading $r$ left singular vectors of the concatenated matrix $Y=(Y_1~Y_2\cdots Y_K)\in\mathbb{R}^{n\times \sum_i p_i}$.  Focusing again on the rank-one setting, we consider the case where the relationship between the target subspace $u_0$ and the source subspace $u_1$ is 
$u_1=(1-\delta^2)^{1/2}u_0+\delta u$, where $u$ is an orthogonal vector satisfying $u^{\top} u_0 = 0$. This construction ensures that the $\sin \Theta$ distance between the true subspaces spanned by $u_0$ and $u_1$ is \(\left\|\sin\Theta(u_0,u_1)\right\|=\delta\), which implicitly controls the difference between their projection matrices via the relationship $\left\|\sin\Theta(u_0,u_1)\right\|\leq\left\|u_0u_0^T-u_1u_1^T\right\|\leq 2\left\|\sin\Theta(u_0,u_1)\right\|.$
Focusing on our transfer learning problem with $K=2$, for the Stack-SVD estimator $\hat{u}_s$, we have the following.

\begin{theorem}\label{stacksvd}
    Suppose the assumptions of Theorem \ref{U2penalupper} hold. Under the rank-one setup and $u_1=(1-\delta^2)^{1/2}u_0+\delta u$, assume in addition that, for some fixed constant
$c_{\mathrm{gap}}\in(0,1]$,
\(
\sqrt{(\alpha^2+\beta^2)^2
      -4\delta^2\alpha^2\beta^2}
\ge
c_{\mathrm{gap}}(\alpha^2+\beta^2).
\) When the signal strengths satisfy $\alpha, \beta\to \infty$, we have
    \[
    \mathbb{T}_1+\mathbb{T}_2\geq \mathbb{E}\left\|\sin\Theta(\hat{u}_s,u_0)\right\|\geq \mathbb{T}_1-\mathbb{T}_2=\mathbb{T},
    \]
    where
    \[
    \mathbb{T}_1=\left[\frac{\left(1-2\delta^2+\alpha^2/\beta^2-\{\alpha^4/\beta^4+1+(2-4\delta^2)\alpha^2/\beta^2\}^{1/2}\right)^2}{4\delta^2(1-\delta^2)+\left(1-2\delta^2+\alpha^2/\beta^2-\{\alpha^4/\beta^4+1+(2-4\delta^2)\alpha^2/\beta^2\}^{1/2}\right)^2}\right]^{1/2},
    \]
    and
    \[
\mathbb{T}_2=c\left[\frac{n[\alpha^2+\beta^2+\{(\alpha^2+\beta^2)^2-4\delta^2\alpha^2\beta^2\}^{1/2}+p_0+p_1]}{(\alpha^2+\beta^2+\{(\alpha^2+\beta^2)^2-4\delta^2\alpha^2\beta^2\}^{1/2})^2}\right]^{1/2}. 
    \]
    At parameter values where the displayed expression for $\mathbb T_1$ is
indeterminate, $\mathbb T_1$ is understood by continuous extension.
\end{theorem}

It is evident that the second term $\mathbb{T}_2$ diminishes to zero as the signal strengths $\alpha$ and $ \beta$ increase, whenever the signal strength is large such that $\alpha^2+\beta^2\gg [n(n+p_0+p_1)]^{1/2}$. Consequently, the efficacy of Stack-SVD in high signal-to-noise ratio regimes is predominantly governed by the term $\mathbb{T}_1$, implying that
$
\mathop{\lim}_{\alpha,\beta\to\infty}\mathbb{E}\left\|\sin\Theta(\hat{u}_s,u_0)\right\|=\mathop{\lim}_{\alpha,\beta\to\infty}\mathbb{T}_1
$.
Thus, the following observations can be derived through direct limit analysis:
First, when \(\beta\gg\alpha\), we have \(\mathop{\lim}_{\alpha,\beta\to\infty}\mathbb{T}_1=\mathop{\lim}_{\alpha,\beta\to\infty}\delta\);
Second, when \(\alpha/\beta\to c_0\), we have for some constant $c$, \[\mathop{\lim}_{\alpha,\beta\to\infty}\mathbb{T}_1=\left[\frac{\left[1-2\delta^2+c-\{c^2+1+(2-4\delta^2)c\}^{1/2}\right]^2}{4\delta^2(1-\delta^2)+\left[1-2\delta^2+c-\{c^2+1+(2-4\delta^2)c\}^{1/2}\right]^2}\right]^{1/2}.\]

Similar to the preceding analysis for Average-SVD, it becomes evident that when $\delta\to c\neq0$ for some constant $c$, Stack-SVD exhibits inconsistency, particularly in scenarios where both $\alpha$ and $\beta$ are large, and when $\beta\gg \alpha$ or $\beta\asymp\alpha$. In contrast, the PT-SVD estimator remains consistent, provided that $\alpha$ is sufficiently large (due to the consistency of the target-only estimator). This indicates that Stack-SVD is also susceptible to a relatively large $\delta$.

Conversely, when $\beta \ll \alpha$, the Stack-SVD method yields a consistent estimator of $u_0$, whose performance is essentially comparable to that of PT-SVD. Specifically, when $\delta \ne 0$, it follows that \(\mathop{\lim}_{\alpha,\beta\to\infty}\mathbb{T}_1=0\), which can also be attained by PT-SVD. When $\delta = 0$, the Stack-SVD estimator achieves the optimal rate established in Theorem 2.1 of \cite{ma2024optimal}, a benchmark likewise attainable by PT-SVD according to Theorem \ref{U2hatpenalupper}. Taken together, these results highlight the advantages of PT-SVD relative to Stack-SVD in the regimes analyzed above.

\section{Transfer Learning from Multiple Data Sources}\label{multiplesources}

This section extends the theory of principal-angle penalization to settings with multiple source datasets, moving beyond the single-source configuration. The main additional question is how information from heterogeneous sources should be aggregated before it is transferred to the target.

To enable multi-source integration, a natural strategy, which we adopt here, is to first construct an aggregated subspace estimator, $\hat{U}_{\text{agg}}$, obtained collectively from all available source datasets. The target subspace is then estimated by regularizing its representation with respect to this aggregated source subspace, specifically by replacing $\hat{U}_1$ with $\hat{U}_{\text{agg}}$ in Equation (\ref{U0.hat}), thereby promoting alignment with the shared information extracted from multiple sources.

Throughout this section, we let $Y_0 \in \mathbb{R}^{n \times p_0}$ denote the observed target data matrix, decomposed as $Y_0 = X_0 + Z_0$, where $X_0$ and $Z_0$ represent the signal and noise components, respectively. For $s$ auxiliary source matrices, we assume the observations satisfy $Y_i = X_i + Z_i \in \mathbb{R}^{n \times p_i}$ $(i = 1, \ldots, s)$, where each $X_i$ has rank $r$ and left singular subspace $U_i \in \mathbb{O}(n,r)$. Regarding the subspace discrepancy between the source and target data and the noise matrices $\{Z_i\}$, we assume
that  the source subspaces satisfy $\|U_i U_i^{\top} - U_0 U_0^{\top}\| \le \delta$ for some $0\le \delta \le 1$; and  each $Z_i$ consists of $i.i.d.$ mean-zero sub-Gaussian entries with unit variance. 
In particular, we allow the signal matrices $\{X_i\}$ to have different levels of signal strength, thereby accommodating heterogeneity across datasets. 
To enable efficient integration of multiple sources in transfer learning, we consider a weighted spectral aggregation scheme that generalizes the Average-SVD approach by incorporating source-specific weights to account for heterogeneous signal strengths across sources.  Weighted averages of projection matrices have also been used for knowledge transfer in PCA and factor models \citep{subspaceTL4,he2025transpca}.

If the source signal singular values $\{\sigma_r(X_i)\}_{i=1}^s$ are known, they could serve as oracle weights to control each source's contribution. Motivated by the Average-SVD estimator~(\ref{ave}), we define the oracle-weighted aggregated source subspace as the top $r$ eigenvectors of
$\hat{\Sigma}^{O}_{\mathrm{agg}}=\sum_{i=1}^{s}\sigma_r^2(X_i)\hat U_i \hat U_i^{T},
$
where $\hat U_i$ contains the leading $r$ left singular vectors of $Y_i$. We denote the resulting estimator by $\hat U_{\mathrm{agg}}^{O}$. Its analysis is deferred to Appendix~\ref{sec:supporacleweighted}.

In practice, the exact values of $\sigma_r(X_i)$ are typically unknown. A direct and intuitive approach to address this is to replace these unknown values with plug-in estimators, $\hat{\sigma}_r(X_i)$, which can be obtained as ${\sigma}_r(Y_i)$, the $r$-th singular value of the observed data matrix $Y_i$. Consequently, the weighted aggregated source subspace estimator $\hat{U}_{\textup{agg}}$ can be defined as the top $r$ eigenvectors of the matrix:
\[
\hat{\Sigma}_{\textup{agg}}=\sum_{i=1}^{s}\hat{\sigma}_r^2(X_i)\hat{U}_i\hat{U}_i^T=\sum_{i=1}^{s}{\sigma}_r^2(Y_i)\hat{U}_i\hat{U}_i^T.
\]

The next theorem demonstrates that the weighted source subspace estimator can achieve the same convergence rate as the oracle one, provided that the signal strength associated with each data source is sufficiently large and comparable.

\begin{theorem}\label{weightedAVE}
    Under the assumptions of this section, also assume $\sigma_r(X_i)\geq C(n^{1/2}+p_i^{1/2})$ for some large enough constant $C$, a finite rank $r=O(1)$, and a fixed number of source datasets $s$. Then for some constant $c_0>0$,
    \begin{equation}
    \mathbb{E}\left\|\hat{U}_{\textup{agg}}\hat{U}_{\textup{agg}}^T-U_0U_0^T\right\|\lesssim \frac{\left\{n(\sum_{i=1}^{s}\sigma^2_r(X_i)+\sum_{i=1}^{s}p_i)\right\}^{1/2}}{\sum_{j=1}^{s}\sigma_r^2(X_j)}+\sum_{i=1}^{s}\exp\{-c_0\sigma_r^2(X_i)\}+\delta.
    \end{equation}
    If we further assume the source signal matrices satisfy
    \begin{equation}\label{cond}
    \sigma_r(X_i)\lesssim \exp\{c_0\sigma_r^2(X_j)\}, \qquad for~all~(i,j),      
    \end{equation}
    we have
    \begin{equation} \label{agg.2}
    \mathbb{E}\left\|\hat{U}_{\textup{agg}}\hat{U}_{\textup{agg}}^T-U_0U_0^T\right\|\lesssim \frac{\left\{n(\sum_{i=1}^{s}\sigma^2_r(X_i)+\sum_{i=1}^{s}p_i)\right\}^{1/2}}{\sum_{j=1}^{s}\sigma_r^2(X_j)}+\delta.
    \end{equation}
\end{theorem}

Condition (\ref{cond}) in Theorem \ref{weightedAVE}, which ensures that replacing the oracle weights with their plug-in estimators incurs no loss in the rate of convergence, is generally mild. For instance, it is automatically satisfied when the signal strengths of all source matrices are comparable, that is, when $\sigma_r(X_1) \asymp \sigma_r(X_2) \asymp \cdots \asymp \sigma_r(X_s)$.

After obtaining $\hat U_{\textup{agg}}$, which summarizes the multiple source matrices, we proceed to define the final target subspace estimator, which is 
\begin{align}\label{multisourcedef}
\hat{U}_{0,s}&=\mathop{\arg\max}\limits_{U\in \mathbb{O}(n,r)}\left\{\text{tr}(U^TY_0Y_0^TU)+\lambda\text{tr}(U^T\hat{U}_{\text{agg}}\hat{U}_{\text{agg}}^TU)\right\}.
\end{align}
The following corollary provides a theoretical guarantee for the efficacy of the resulting estimator. For notational simplicity, we use $\mathscr{F}_s$ to denote the collection of $(X_0,X_1,...,X_s)$ satisfying the above multi-source assumptions.

\begin{corollary}\label{weightaveragesvdpenalize}
    Under the assumptions of Theorems \ref{U2hatpenalupper} and \ref{weightedAVE}, including \eqref{cond},  
    it holds that
    \begin{align}
        \nonumber &\mathop{\sup}\limits_{(X_0,...,X_s)\in \mathscr{F}_s}\mathbb{E}\left\|\hat{U}_{0,s}\hat{U}_{0,s}^T-U_0U_0^T\right\|_F\\
        &\qquad\lesssim \frac{\left[nr(\sigma_r^2(X_0)+p_0)+\lambda^2r^2\left\{\delta^2+n(\sum_{i=1}^{s}\sigma^2_r(X_i)+\sum_{i=1}^{s}p_i)/\left(\sum_{j=1}^{s}\sigma_r^2(X_j)\right)^2\right\}\right]^{1/2}}{\sigma_r^2(X_0)+\lambda}. \label{rate.agg}
    \end{align}
    \end{corollary}

This corollary follows directly from Theorem~\ref{U2hatpenalupper} and has an analogous form. The main difference is the additional aggregation term
$n(\sum_{i=1}^{s}\sigma^2_r(X_i)+\sum_{i=1}^{s}p_i)/\left(\sum_{j=1}^{s}\sigma_r^2(X_j)\right)^2$
in (\ref{rate.agg}), which reflects combining multiple sources. Consequently, the discussions of Theorem~\ref{U2hatpenalupper} in Sections~\ref{sec:minimax} and \ref{sec:advantages} extend to the multi-source setting via Corollary~\ref{weightaveragesvdpenalize}.

\begin{remark}
    Weighted subspace aggregation also appears in the Grassmannian barycenter approach of \cite{subspaceTL4}, which estimates a shared covariance subspace by averaging projection matrices with sample-size weights and then extracting leading eigenvectors, followed by a target-specific refinement. PT-SVD differs in key ways. First, the Grassmannian barycenter approach weights by sample size for covariance estimation, whereas PT-SVD weights by singular values, emphasizing matrix-level signal directions. Second, the Grassmannian barycenter approach aggregates target and sources to form a shared subspace and then re-estimates the target private subspace in its orthogonal complement, while PT-SVD constructs an intermediate subspace using only sources and adapts the target via a single penalized SVD. Finally, the Grassmannian barycenter approach assumes an explicit shared-private covariance decomposition with identifiability conditions and uses Grassmann-manifold optimization and dataset-selection to mitigate negative transfer, whereas PT-SVD does not impose a geometric shared-subspace structure and instead adapts the target toward the aggregated source subspace through target-side penalization.
\end{remark}

In addition to the main approach, we also analyze an alternative source-aggregation strategy, deferred to Appendix~\ref{sec:stackintegration} for brevity. It is based on a Stack-SVD construction, which concatenates multiple datasets and performs a single SVD, providing another way to pool information across sources with properties similar to the weighted average scheme. 

\section{Numerical Studies}\label{numerical}

\subsection{Simulation Studies}\label{sec:simulations}

We present numerical experiments to illustrate the theoretical findings and to evaluate the finite-sample performance of PT-SVD. We compare its performance with that of existing methods, including individual SVD, Stack-SVD, Average-SVD, Weighted-Average-SVD (W-A-SVD) and oracle knowledge transfer (OKT) \citep{subspaceTL4}, across various scenarios. We first study a single-source setting with one target and one source dataset, varying subspace alignment and target signal strength. Target and source matrices follow a rank-$r=3$ model with $n=20$ rows and $(p_0,p_1)=(100,200)$ columns. The signals are generated as $X_i=U_i\Sigma_iV_i^T$, where $U_0$ and $U_1$ are $n\times r$ orthonormal matrices and the source subspace is constructed as $U_1=(1-\delta^2)^{1/2}\,U_0+\delta\,U_{\mathrm{mid}}$, for some $U_{\mathrm{mid}}^TU_0=0$ so $\delta$ controls target-source misalignment. The singular values are set to $\Sigma_0=\mathrm{diag}(3\alpha,2\alpha,\alpha)$ and $\Sigma_1=\mathrm{diag}(3\beta,2\beta,\beta)$, with a fixed strong source $\beta=100$ and varying target strength $\alpha\in\{10,15,20,30,100\}$. Independent Gaussian noise is added to form the observed matrices, and performance is measured by the projection-matrix error $1/2 ~\|\hat U\hat U^T-U_0U_0^T\|_F^2$ averaged over 200 replicates. For PT-SVD, the tuning parameter $\lambda$ is selected by 3-fold column hold-out bi-cross-validation on the target matrix.
We consider large ($\delta=0.3$) and small ($\delta=0.1$) subspace misalignment. Results are summarized in Tables~\ref{simulation-large-delta} and \ref{simulation-small-delta}, with the two lowest errors in each column shown in bold.

\begin{table}[!htbp]
\caption{Average estimation error across different signal strengths.}\label{simulation1}
\begin{subtable}{0.49\textwidth}
    \caption{$\delta=0.3$}
    \label{simulation-large-delta}
    \centering
    \scalebox{0.9}{
    \begin{tabular}{c|ccccc}
$(\alpha_r,\beta_r)$ & $(10,100)$      & $(15,100)$      & $(20,100)$      & $(30,100)$      & $(100,100)$     \\ \hline
PT-SVD               & \textbf{0.1438} & \textbf{0.0801} & \textbf{0.0497} & \textbf{0.0238} & \textbf{0.0023} \\
SVD-$Y_0$            & 0.3988          & 0.1315          & \textbf{0.0665} & \textbf{0.0271} & \textbf{0.0023} \\
SVD-$Y_1$            & 0.2717          & 0.2717          & 0.2717          & 0.2717          & 0.2717          \\
Stack-SVD            & 0.2668          & 0.2609          & 0.2530          & 0.2320          & 0.0703          \\
Ave-SVD              & \textbf{0.1882} & \textbf{0.1044} & 0.0869          & 0.0765          & 0.0701          \\
W-Ave-SVD            & 0.2626          & 0.2566          & 0.2489          & 0.2287          & 0.0709          \\
OKT                  & 0.4428          & 0.2195          & 0.1616          & 0.1234          & 0.0911          \\ 
\end{tabular}}
\end{subtable}
\hspace{\fill}
\begin{subtable}{0.49\textwidth}
    \caption{$\delta=0.1$}
    \label{simulation-small-delta}
    \centering
    \scalebox{0.9}{
    \begin{tabular}{c|ccccc}
$(\alpha_r,\beta_r)$ & $(10,100)$      & $(15,100)$      & $(20,100)$      & $(30,100)$      & $(100,100)$     \\ \hline
PT-SVD         & \textbf{0.0308} & \textbf{0.0238} & \textbf{0.0191} & \textbf{0.0129} & \textbf{0.0021} \\
SVD-$Y_0$            & 0.3988          & 0.1315          & 0.0665          & 0.0271          & \textbf{0.0023} \\
SVD-$Y_1$            & 0.0322          & 0.0322          & 0.0322          & 0.0322          & 0.0322          \\
Stack-SVD            & 0.0316          & 0.0308          & 0.0299          & 0.0273          & 0.0086          \\
Ave-SVD              & 0.1222          & 0.0418          & \textbf{0.0248} & \textbf{0.0148} & 0.0086          \\
W-Ave-SVD            & \textbf{0.0311} & \textbf{0.0303} & 0.0294          & 0.0269          & 0.0087          \\
OKT                  & 0.3543          & 0.1212          & 0.0664          & 0.0341          & 0.0123          \\ 
\end{tabular}}
\end{subtable}
\end{table}

Tables~\ref{simulation-large-delta} and \ref{simulation-small-delta} report mean estimation errors for seven algorithms across signal strengths $(\alpha_r,\beta_r)$ under large ($\delta=0.3$) and small ($\delta=0.1$) subspace misalignment. PT-SVD achieves the lowest error in all configurations, indicating robustness across weak and strong target signals. These results are consistent with the theory in Sections~\ref{mainresults} and \ref{disucssion1}. When the target signal is weak, PT-SVD substantially improves upon the target-only SVD by borrowing information from the strong source. When the target signal is strong, it performs comparably to the target-only SVD. Under the larger misalignment $\delta=0.3$, the errors of the fixed-weight Average-SVD and Stack-SVD remain substantially larger than that of PT-SVD even when both signals are strong, in line with Theorems~\ref{averagesvd} and \ref{stacksvd}.

\begin{figure*}[t]
  \centering
  \begin{subfigure}[t]{0.2\textwidth}
    \centering
    \includegraphics[width=\linewidth]{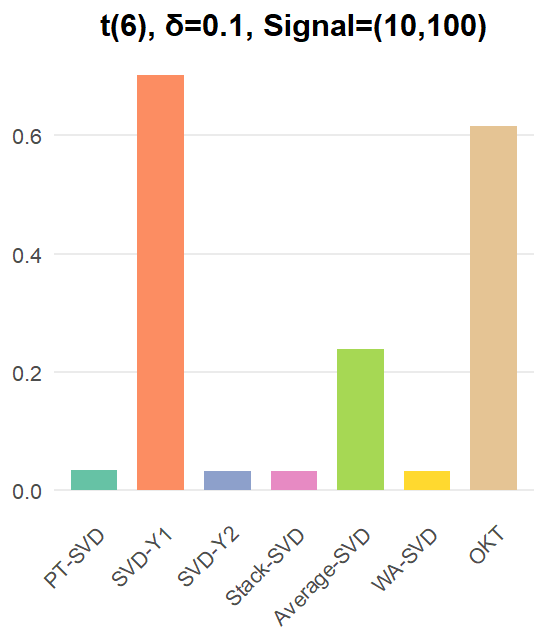}
  \end{subfigure}\hfill
  \begin{subfigure}[t]{0.2\textwidth}
    \centering
    \includegraphics[width=\linewidth]{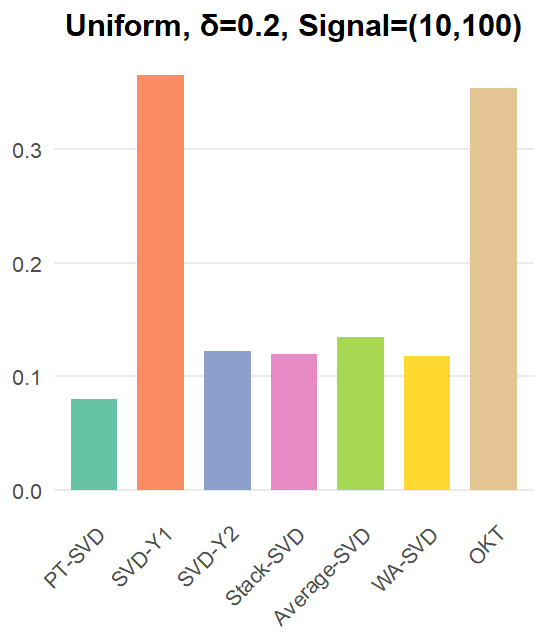}
  \end{subfigure}\hfill
  \begin{subfigure}[t]{0.2\textwidth}
    \centering
    \includegraphics[width=\linewidth]{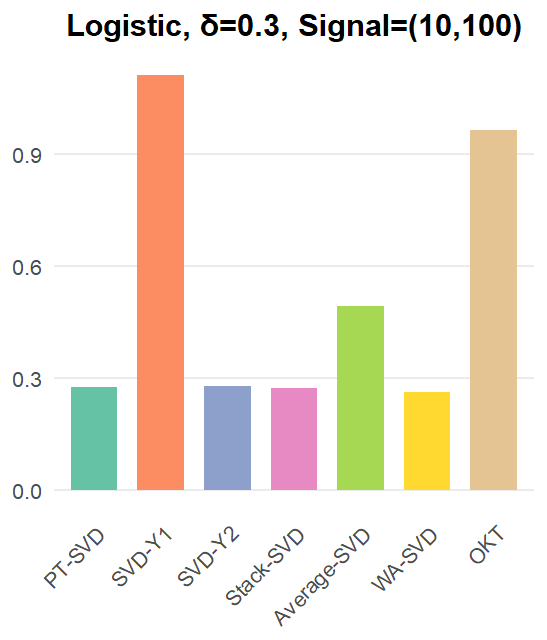}
  \end{subfigure}\hfill
  \begin{subfigure}[t]{0.2\textwidth}
    \centering
    \includegraphics[width=\linewidth]{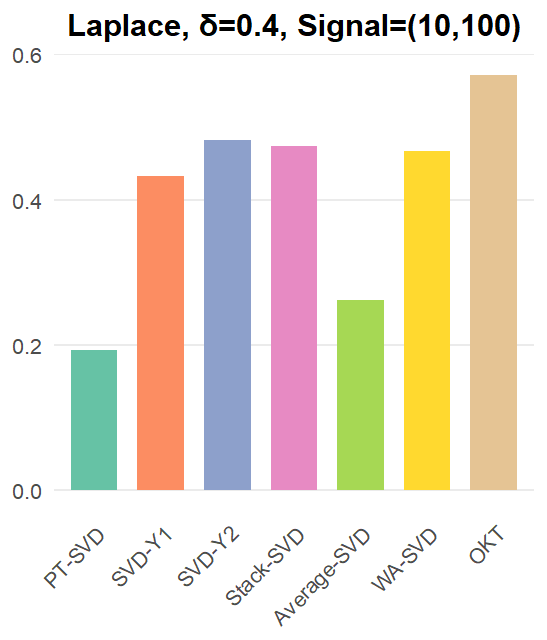}
  \end{subfigure}

  \begin{subfigure}[t]{0.2\textwidth}
    \centering
    \includegraphics[width=\linewidth]{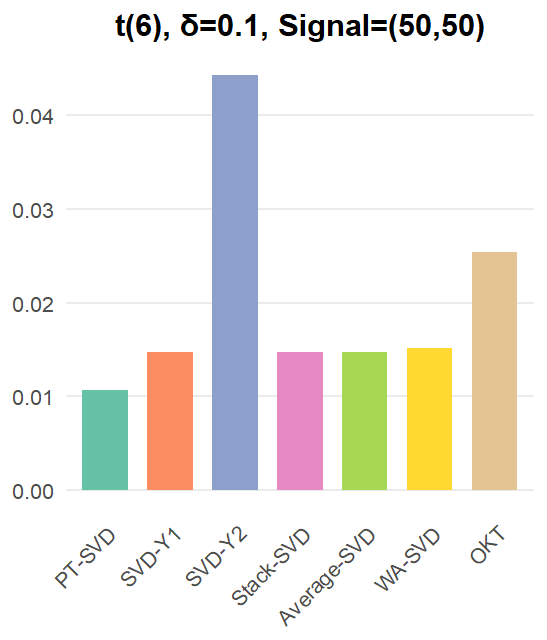}
  \end{subfigure}\hfill
  \begin{subfigure}[t]{0.2\textwidth}
    \centering
    \includegraphics[width=\linewidth]{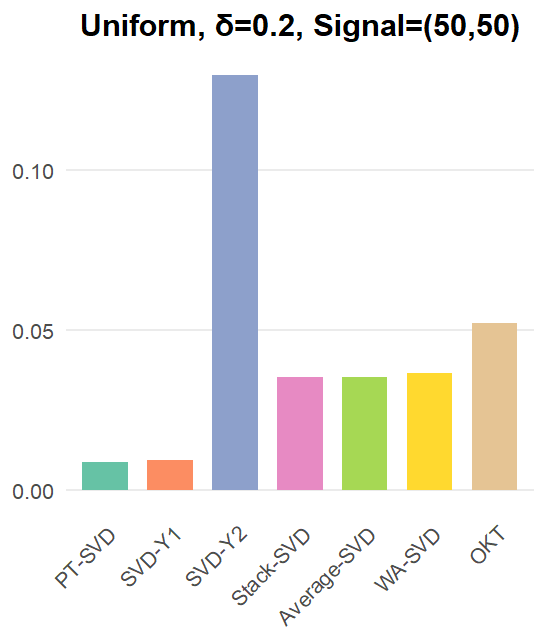}
  \end{subfigure}\hfill
  \begin{subfigure}[t]{0.2\textwidth}
    \centering
    \includegraphics[width=\linewidth]{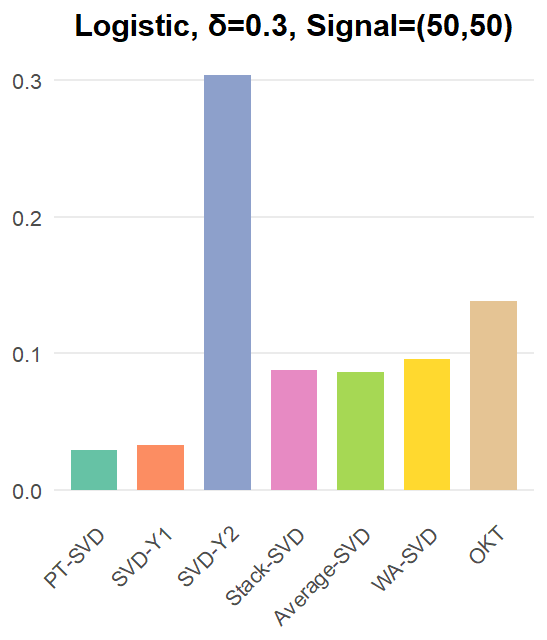}
  \end{subfigure}\hfill
  \begin{subfigure}[t]{0.2\textwidth}
    \centering
    \includegraphics[width=\linewidth]{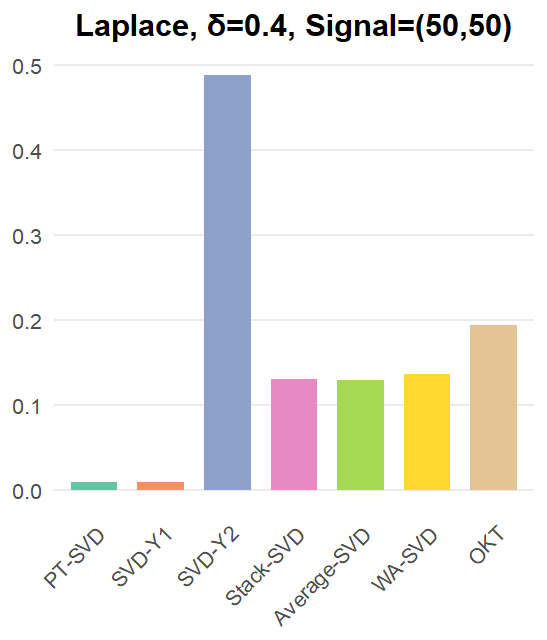}
  \end{subfigure}

  \caption{Estimation error under four noise distributions (t(6), Uniform, Logistic, and Laplace) across varying subspace misalignment levels ($\delta=0.1,~0.2,~0.3,~0.4$). Top: a weak target with a strong source signal. Bottom: comparable target and source signal strengths.}
  \label{nongaussianplot}
\end{figure*}

Non-Gaussian experiments are conducted to demonstrate the robustness of PT-SVD. We still generate the same model as in Table \ref{simulation1}, and we consider two regimes: a weak target with a strong source signal $(\alpha,\beta)=(10,100)$ and a balanced regime $(\alpha,\beta)=(50,50)$. We observe $Y_i=X_i+Z_i$ with i.i.d. non-Gaussian noise entries from $t(6)$, Uniform$[-\sqrt{3},\sqrt{3}]$, Logistic(0,1), and Laplace$(0,1/\sqrt{2})$, respectively, using $\delta\in\{0.1,0.2,0.3,0.4\}$ across settings. Results are averaged over 200 replications, and the PT-SVD tuning parameter is selected via 5-fold column bi-cross-validation.
Figure~\ref{nongaussianplot} shows that the main conclusions are unchanged: PT-SVD remains consistently strong and outperforms competing methods under non-Gaussian noise.

\begin{figure}
    \centering
    \includegraphics[width=0.6\linewidth]{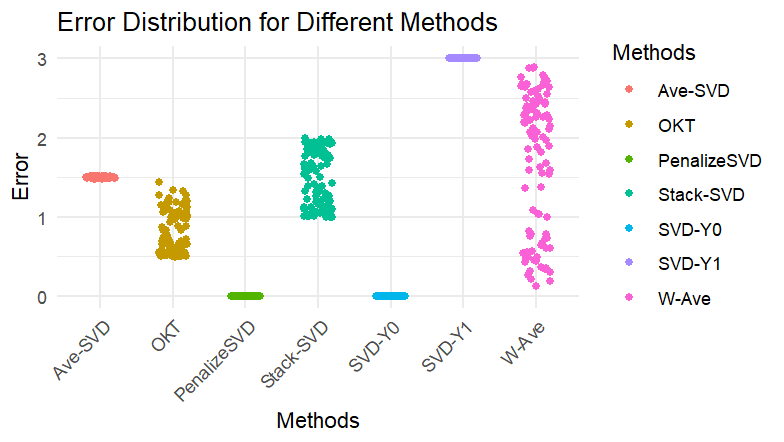}
    \caption{The estimation error distribution when $Y_1$ is completely non-informative.}  
    \label{fig:noninformative}
\end{figure}

We also consider a completely non-informative source case, as shown in Figure \ref{fig:noninformative}, with parameters set as \((n,p_0,p_1,r)=(20,100,100,3)\), \(\Sigma_0=\Sigma_1=\operatorname{diag}(300,200,100)\), and independent standard Gaussian noise. We set \(\delta=1\), so that the source and target signal subspaces are orthogonal. The PT-SVD tuning parameter is selected over a grid in \([0,1]\). Across $100$ replications, we compare the subspace estimation errors of PT-SVD and the competing methods.
Figure \ref{fig:noninformative} shows that PT-SVD maintains estimation errors comparable to target-only SVD when the source is non-informative. In contrast, methods that incorporate source information without sufficient protection exhibit larger errors and variability.

\begin{figure}[t]
    \centering

  \begin{subfigure}[t]{0.3\textwidth}
    \centering
    \includegraphics[width=\linewidth]{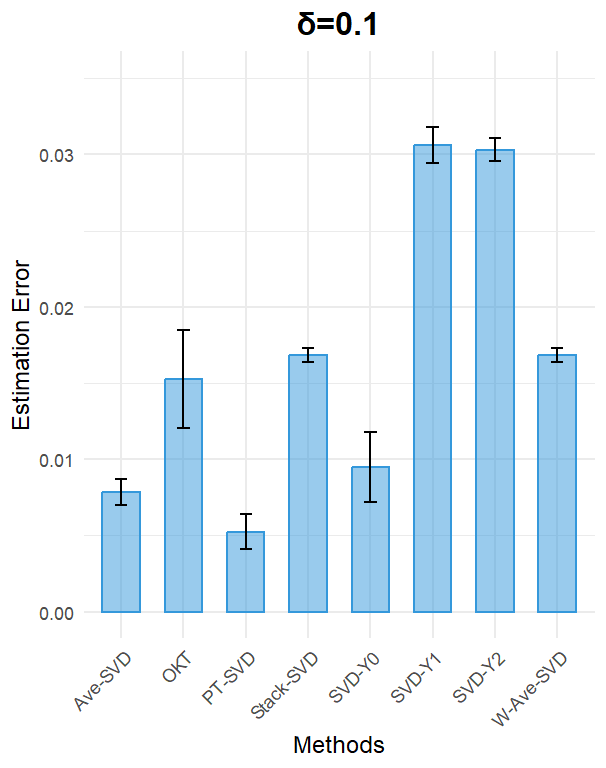}
  \end{subfigure}
  \begin{subfigure}[t]{0.3\textwidth}
    \centering
    \includegraphics[width=\linewidth]{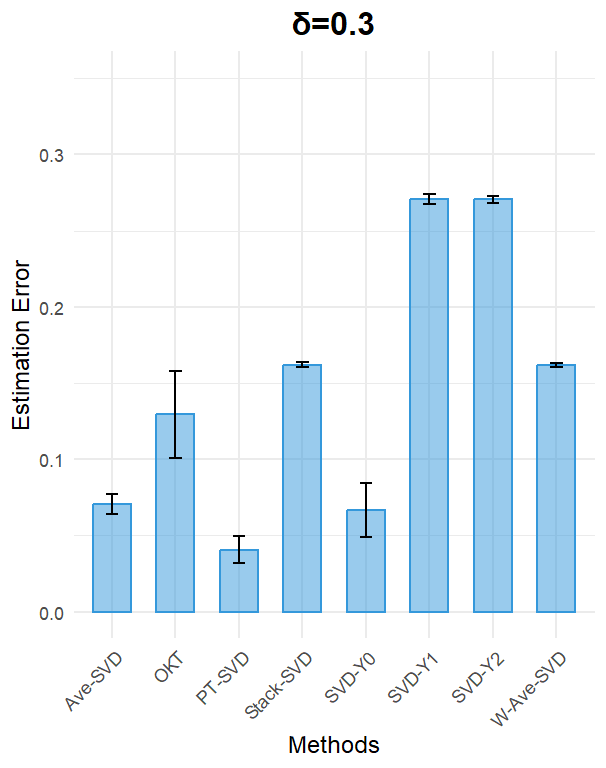}
  \end{subfigure}
    \caption{Mean estimation error with standard-deviation error bars across 200 simulation runs for multiple-source settings. The left panel corresponds to a small subspace misalignment ($\delta=0.1$), and the right panel to a larger subspace distance ($\delta=0.3$).} 
    \label{fig:multisource}
\end{figure}

To evaluate the performance of PT-SVD with multiple sources, we consider one target and two source matrices with \((n,p_0,p_1,p_2,r)=(20,100,200,150,3)\) and independent standard Gaussian noise. The signal matrices have singular values \(\Sigma_k=\operatorname{diag}(3\alpha_k,2\alpha_k,\alpha_k)\), for \(k=0,1,2\), and the source subspaces satisfy \(U_i=\sqrt{1-\delta^2}U_0+\delta U_{\mathrm{mid},i}\), for \(i=1,2\), with orthogonal complements \(U_{\mathrm{mid},i}\). We evaluate PT-SVD and the competing methods over 200 replications. The two configurations are \((\delta,\alpha_0,\alpha_1,\alpha_2)=(0.1,50,200,300)\) and \((0.3,20,200,300)\). Figure \ref{fig:multisource} reports mean estimation errors and standard deviations.
Figure~\ref{fig:multisource} shows that PT-SVD achieves the lowest mean estimation error in both configurations, outperforming the competing integration methods under different levels of source–target mismatch and target signal strength.

We conducted additional simulation studies to examine the performance of PT-SVD under non-Gaussian noise, in the presence of completely non-informative sources, and with multiple source datasets; these results are reported in Appendix \ref{sec:additionalnumerical}. Overall, PT-SVD demonstrates robust performance across a range of non-Gaussian distributions, effectively mitigates negative transfer, and successfully borrows information from multiple sources.

\subsection{Application to Learning EHR Concept Embeddings Across Age Groups}
We apply PT-SVD to data from the All of Us Research Program \citep{all2019all}, a large and diverse U.S. cohort containing electronic health record (EHR) data from nearly half a million participants. Associations among EHR concepts can be inferred from their co-occurrence within patient records. In particular, low-dimensional concept embeddings learned from co-occurrence matrices provide quantitative representations of these associations. Such embeddings can be used to construct knowledge graphs and support downstream tasks, including feature screening and electronic phenotyping \citep{gan2025arch}.

The relationships among EHR concepts may vary across age groups \citep{gracy2012content}. Embeddings learned from adults may therefore not transfer directly to younger individuals because of age-related differences in treatment practices, comorbidity patterns and developmental physiology \citep{li2024multi}. At the same time, shared disease mechanisms and biological pathways may produce common structure across populations. This combination of shared and age-specific structure provides a natural setting for evaluating whether transfer learning can improve estimation of concept embeddings in a target age group.

The analysis includes 77,513 participants with at least one EHR diagnosis related to a mental disorder. We classify 73,697 participants aged over 21 years as adults and 3,816 participants aged 21 years or younger as young individuals. We consider 118 diagnosis and procedure codes related to mental disorders or other prevalent conditions, each observed in more than 5\% of participants. For each age group, we construct a co-occurrence count matrix using codes recorded during the five years following each participant’s first mental disorder-related diagnosis.

We evaluate transfer learning in both directions. First, we designate the young population as the target and randomly select 25\% of its participants to form the observed target dataset. The complete adult population serves as the source dataset, and the embedding learned from the complete young population serves as the silver standard. This setting evaluates whether information from the much larger adult population improves estimation of the embedding structure among young individuals.

We then reverse the source and target populations. The adult population becomes the target, with a random sample of 25\% used as the observed target dataset, while the complete young population serves as the source dataset. The embedding learned from the complete adult population provides the corresponding silver standard. This second setting assesses whether information from a smaller and potentially more heterogeneous source population remains useful when the target population is substantially larger.

\begin{figure}[t]
    \centering
    \includegraphics[width=0.8\textwidth]{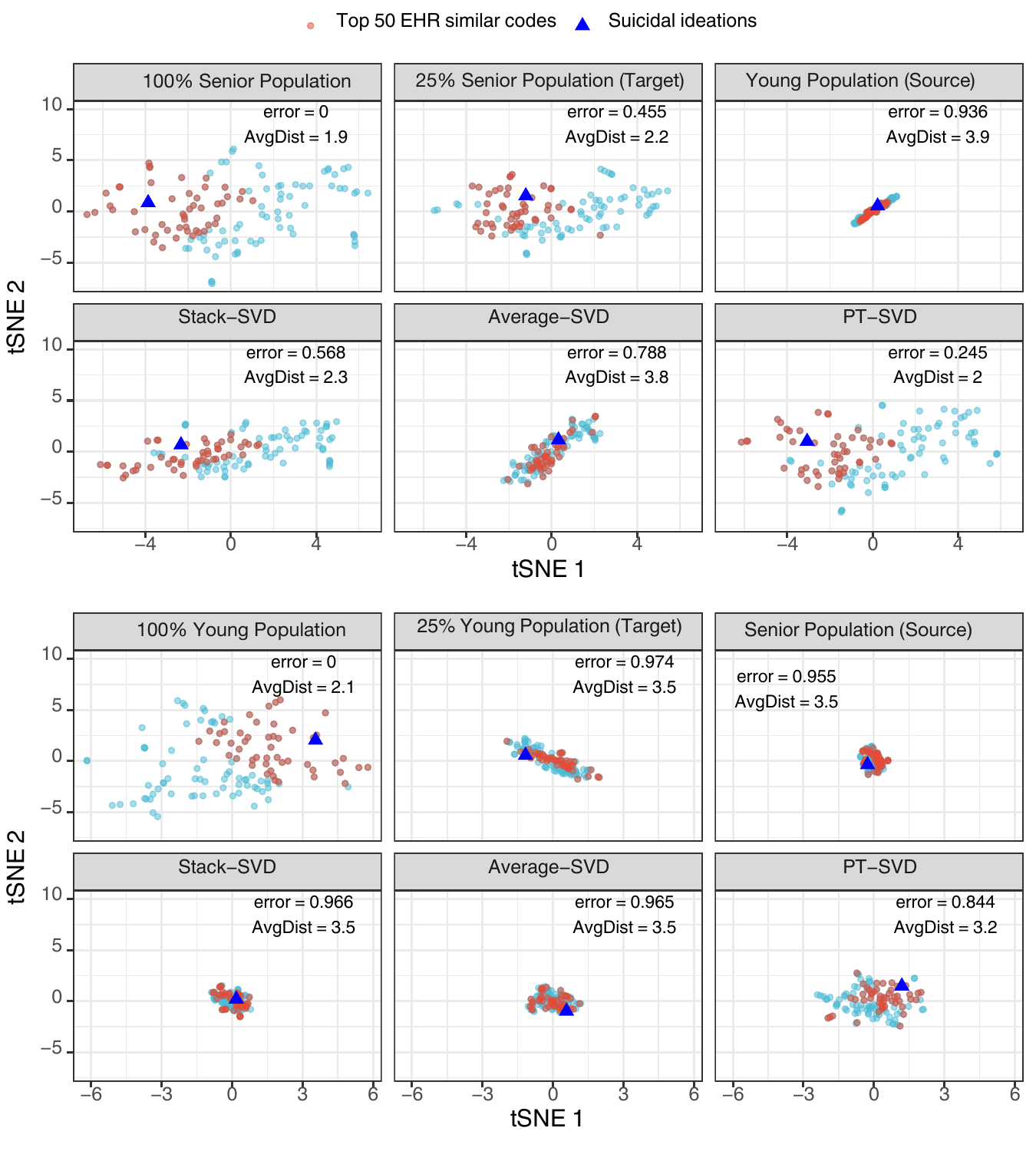}
    \caption{Comparison of the t-SNE plots of code embeddings.}
    \label{fig:real_data}
\end{figure}

The results are summarized in Figure~\ref{fig:real_data}. We use \(t\)-distributed stochastic neighbor embedding (t-SNE) to visualize the high-dimensional code embeddings in two dimensions \citep{van2008visualizing}. For each method, estimation error is defined as the Frobenius norm of the difference between the projection matrices corresponding to the estimated embedding and the silver-standard embedding learned from the full target population. PT-SVD yields lower estimation error than the target-only and source-only estimators, as well as the competing transfer learning methods, indicating more accurate recovery of the target embedding space.

We further examine whether the estimated embeddings preserve relationships among EHR codes relevant to suicidal ideation or attempts, which may inform the development of suicide risk prediction models \citep{sheu2023efficient}. We first use the silver-standard target embedding to identify the 50 codes closest to the suicidal ideation code. We then locate these same codes in the embedding space estimated by each method and calculate their average distance from the suicidal ideation code, denoted by AvgDist. PT-SVD produces a smaller AvgDist than the competing methods, indicating that it more effectively preserves the relationships between suicidal ideation and closely associated clinical concepts. Overall, the results suggest that PT-SVD can use information from a heterogeneous source population to improve estimation of target-population code embeddings while retaining clinically relevant structure.

\section{Discussion}\label{sec:discussion}

This paper developed a statistical theory for principal-angle penalized transfer learning in singular subspace estimation, a simple framework that has been adopted, explicitly or implicitly, in transfer and multi-task PCA, multi-view and evolutionary spectral clustering, and spectral data integration. Our results characterize when and by how much penalizing toward a source subspace improves upon target-only estimation, establish the fundamental limits of subspace transfer through a minimax lower bound, and explain why fixed-weight integration strategies such as Average-SVD and Stack-SVD can fail under source--target mismatch, whereas a properly tuned penalty adapts to the relative quality of the source and target. The proposed bi-cross-validation procedure provides a data-driven way to select the penalty level with theoretical guarantees. We hope that these results provide theoretical support and practical guidance for the many existing methods that build on this framework.

For the minimax lower bound in Theorem \ref{lower}, we assume a sufficiently strong combined signal, $\alpha^2+(1-\delta^2)\beta^2 \gtrsim p_0$, ensuring that at least one domain, typically the source, contributes meaningful information. This strong-signal regime is natural in transfer learning, since little can be gained when the source signal is weak. The weak-signal regime, though less central to our setting, may exhibit more intricate behavior. Characterizing minimax rates in that regime is an interesting direction for future work and may reveal new phase transitions and further clarify when transfer is beneficial.

Several extensions of this work are promising. First, one could develop fully data-driven schemes for weighting sources in the aggregation step, guided by similarity or predictive relevance to the target. Second, exploring richer penalty structures within PT-SVD, including nonconvex penalties, structured sparsity, or manifold constraints, may better encode domain knowledge. Third, the framework could be generalized beyond matrices to tensor data, multi-view settings, or generalized linear models. Fourth, integrating PT-SVD with downstream supervised tasks and deriving end-to-end guarantees that link unsupervised transfer to prediction error remains an open problem. Finally, several methods built on this framework, such as co-regularized multi-view spectral clustering \citep{kumar2011co} and evolutionary spectral clustering \citep{chi2007evolutionary}, apply the penalization iteratively, with the reference subspace itself updated across views or over time. Extending our analysis to such alternating or sequential schemes is an interesting direction for future research.

\bibliography{ref}
\bibliographystyle{IEEEtran}

\appendices
\section{Closed-Form Expression for Errors}
Substituting the optimal tuning parameters derived in Section \ref{sec:2.3} into the upper bounds of Theorems \ref{U2penalupper} and \ref{U2hatpenalupper} yields the following closed-form expressions for the oracle and empirical-source estimators.
For the oracle source case, the upper bound with optimal tuning parameter satisfies
\begin{equation}\label{closedexpression1}
\mathop{\sup}\limits_{X_0,X_1\in \mathscr{F}}\mathbb{E}\left\|\tilde{U}_0\tilde{U}_0^T-U_0U_0^T\right\|_F\lesssim \frac{\sqrt{r^2\delta^2(\alpha^2+p_0)(\alpha^4nr\delta^2+n^2(\alpha^2+p_0))}}{\alpha^4r\delta^2+n(\alpha^2+p_0)},
\end{equation}
while in the empirical source case, the upper bound satisfies
\begin{align}\label{closedexpression2}
\nonumber \mathop{\sup}\limits_{X_0,X_1\in \mathscr{F}}&\mathbb{E}\left\|\hat{U}_0\hat{U}_0^T-U_0U_0^T\right\|_F\\
&\lesssim \frac{\sqrt{r^2\left(\delta^2+\frac{n(\beta^2+p_1)}{\beta^4}\right)(\alpha^2+p_0)\left(\alpha^4nr\left(\delta^2+\frac{n(\beta^2+p_1)}{\beta^4}\right)+n^2(\alpha^2+p_0)
\right)}}{\alpha^4r\left(\delta^2+\frac{n(\beta^2+p_1)}{\beta^4}\right)+n(\alpha^2+p_0)}.
\end{align}

\section{Oracle Weighted Average Integration for Multiple Sources}\label{sec:supporacleweighted}
The following proposition establishes the effectiveness of the oracle weighted average aggregation approach defined in Section \ref{multiplesources}. It shows that the distance between the oracle-weighted source subspace estimator $\hat U_{\text{agg}}^{O}$ and the target subspace $U_0$ is well controlled, with this distance primarily governed by $\delta$, the true separation between the target subspace and the source subspaces.

\begin{proposition}\label{OracleWeightedAVE}
    Under the assumptions of Theorem \ref{weightedAVE}, the oracle-weighted source subspace estimator $\hat U_{\textup{agg}}^{O}$ satisfies, for some constant $c>0$,
    \begin{equation}
    \mathbb{E}\left\|\hat U_{\textup{agg}}^{O}(\hat U_{\textup{agg}}^{O})^T-U_0U_0^T\right\|\lesssim \frac{\sqrt{n(\sum_{i=1}^{s}\sigma_r^2(X_i)+\sum_{i=1}^{s}p_i)}}{\sum_{i=1}^{s}\sigma_r^2(X_i)}+\delta.
    \end{equation}
\end{proposition}

Proposition \ref{OracleWeightedAVE}  highlights that after aggregating across multiple source datasets, the expected distance between the oracle-weighted source subspace estimator $\hat U_{\textup{agg}}^{O}$ and the true target subspace $U_0$ is primarily influenced by two critical factors. The first is $\delta$, which quantifies the approximation error, reflecting the inherent discrepancy or heterogeneity among the individual data sources. The second is the aggregation error, representing the uncertainty introduced by integrating multiple sources, which decreases monotonically with the collective signal strength $\sum_{i=1}^{s}\sigma_r^2(X_i)$. Notably, the form of this aggregation error resembles the minimax optimal rate for estimating a shared singular subspace from multiple noisy matrices, as established in \cite{yang2025estimating}. When $\delta = 0$, the problem reduces to estimating a common subspace across multiple matrices, where our upper bound is rate-optimal.

\section{Stack Integration Approach for Multiple Sources}\label{sec:stackintegration}

In this section, we analyze an alternative integration method for multiple source datasets, Stack Integration, which shares similar properties with the weighted subspace aggregation approach. In this approach, the integrated intermediate subspace is estimated by forming a concatenated matrix from the individual source data matrices. Specifically, the Stack Integration estimator, denoted as $\check{U}_0$, is defined as the top $r$ singular subspace of the concatenated matrix,  \(\begin{pmatrix}
    Y_1~Y_2~\cdots Y_s
\end{pmatrix}\), where $Y_i$ corresponds to the $i$-th source.

The theoretical performance of the Stack Integration method is rigorously analyzed in the subsequent theorem. This proposition establishes that Stack Integration can achieve a competitive performance, comparable to that of Weighted Average Integration, albeit often contingent upon certain additional assumptions regarding the data structures.
\begin{proposition}\label{Stack-SVD}
     Suppose the assumptions of Theorem \ref{U2penalupper} hold. If we assume that $\sigma_r(X_i)\gtrsim \sqrt{n}+\sqrt{p_i}$, $\sigma_k(X_i)$ are of the same order for $k=1,...,r$,  also $r=O(1)$, $s=O(1)$, the vector-wise alignment \(\sum_{j=1}^r
\left\|
u_{ij}u_{ij}^T-u_{0j}u_{0j}^T
\right\|_F
\leq \delta\) for
\(i=1,\ldots,s,\) and a large eigengap $\sigma_k^2(X_i)-\sigma_{k+1}^2(X_i)\gtrsim \sigma_k^2(X_i)$, for $1\leq k\leq r-1$, the Stack-SVD estimator $\check{U}_0$ satisfies for some constant $c_0$
    \begin{equation}\label{Stack-integration-rate}
    \mathbb{E}\left\|\check{U}_0\check{U}_0^T-U_0U_0^T\right\|\lesssim \frac{\sqrt{n(\sum_{i=1}^{s}\sigma_r^2(X_i)+\sum_{i=1}^{s}p_i)}}{\sum_{i=1}^{s}\sigma_r^2(X_i)}+\sum_{i=1}^{s}\exp\{-c_0\sigma_r^2(X_i)\}+\delta.
    \end{equation}
     If we further assume the difference between the signals of different matrices
    \[
    \sigma_r(X_i)\lesssim \exp\{c_0\sigma_r^2(X_j)\} \quad for~any~i,j,
    \]
    we have
    \[
    \mathbb{E}\left\|\check{U}_0\check{U}_0^T-U_0U_0^T\right\|\lesssim \frac{\sqrt{n(\sum_{i=1}^{s}\sigma^2_r(X_i)+\sum_{i=1}^{s}p_i)}}{\sum_{j=1}^{s}\sigma_r^2(X_j)}+\delta.
    \]
\end{proposition}

To estimate the target subspace $U_0$, we retain the definition provided in equation (\ref{multisourcedef}), but we leverage the Stack Integration method to obtain the estimate for $\hat{U}_{\text{agg}}$. The efficacy of this estimator is subsequently guaranteed by the following corollary:
\begin{corollary}\label{stacksvdpenalize}
    Under the assumptions of Theorem \ref{U2hatpenalupper} and Proposition \ref{Stack-SVD},  the error bound in Corollary \ref{weightaveragesvdpenalize} still holds for the Stack Integration method.
    \end{corollary}

\section{Simulation Design of Figure~\ref{fig:BCV}}\label{sec:additionalnumerical}
For Figure \ref{fig:BCV}, we consider the single-source rank-three model from Section \ref{sec:simulations}, with \((n,p_0,p_1)=(20,100,200)\), independent standard Gaussian noise, and singular-value matrices \(\Sigma_0=\operatorname{diag}(3\alpha,2\alpha,\alpha)\) and \(\Sigma_1=\operatorname{diag}(3\beta,2\beta,\beta)\). Source–target misalignment is controlled by \(U_1=\sqrt{1-\delta^2}U_0+\delta U_{\mathrm{mid}}\), where \(U_{\mathrm{mid}}^\top U_0=0\). We use five-fold column hold-out BCV over a grid \(\lambda\in[0,5000]\) and average the results over 100 replications. The three settings are \((\alpha,\beta,\delta)=(50,50,0.1)\), \((10,100,0.1)\), and \((100,100,1)\), respectively.

\section{Proofs}

\begin{proof}[Proof of Theorem \ref{U2penalupper}]
    We denote $\text{tr}(A^TB)=\langle A,B \rangle$ throughout the proof for brevity. Denote
    \(\Sigma^2=\Sigma_0^2+\lambda I_r.
    \)
    By Lemma 22 in \cite{structuredPCASVD}, we have
\[     \left\|\tilde{U}_0\tilde{U}_0^T-U_0U_0^T\right\|_F^2\leq \frac{2}{\alpha_r^2+\lambda}\langle U_0\Sigma_0^2U_0^T+\lambda U_0U_0^T,U_0U_0^T-\tilde{U}_0\tilde{U}_0^T \rangle.     \]
By the fact that
\(
\text{tr}(\tilde{U}_0^T(Y_0Y_0^T+\lambda U_1U_1^T)\tilde{U}_0)\geq \text{tr}(U_0^T(Y_0Y_0^T+\lambda U_1U_1^T)U_0),
\)
which can also be written as
\begin{equation}\label{subtracttermu2}
\langle Y_0Y_0^T+\lambda U_1U_1^T, U_0U_0^T-\tilde{U}_0\tilde{U}_0^T\rangle\leq 0.
\end{equation}
Therefore, subtracting the inequality (\ref{subtracttermu2}), we have
\begin{align*}
    &\left\|\tilde{U}_0\tilde{U}_0^T-U_0U_0^T\right\|_F^2\leq \frac{2}{\alpha_r^2+\lambda}\langle U_0\Sigma_0^2U_0^T-Y_0Y_0^T+\lambda U_0U_0^T-\lambda U_1U_1^T,U_0U_0^T-\tilde{U}_0\tilde{U}_0^T \rangle. 
\end{align*}
Note that 
\(
Y_0Y_0^T=U_0\Sigma_0^2U_0^T+U_0\Sigma_0 V_0^TZ_0^T+Z_0V_0\Sigma_0U_0^T+Z_0Z_0^T,
\)
it holds that
\begin{align}\label{errordecomposition}
     \nonumber&\left\|\tilde{U}_0\tilde{U}_0^T-U_0U_0^T\right\|_F^2 \leq \frac{2}{\alpha_r^2+\lambda}\bigg[ \langle U_0\Sigma_0V_0^TZ_0^T,\tilde{U}_0\tilde{U}_0^T-U_0U_0^T \rangle + \langle Z_0V_0\Sigma_0U_0^T,\tilde{U}_0\tilde{U}_0^T-U_0U_0^T \rangle \\
     &\qquad \qquad\qquad  + \langle Z_0Z_0^T,\tilde{U}_0\tilde{U}_0^T-U_0U_0^T \rangle\bigg] +\frac{2\lambda}{\alpha_r^2+\lambda}\langle U_0U_0^T-U_1U_1^T,U_0U_0^T-\tilde{U}_0\tilde{U}_0^T \rangle.
\end{align}
If $\left\|\tilde{U}_0\tilde{U}_0^T-U_0U_0^T\right\|_F=0$, the desired bound holds trivially. Hence, in what follows, we assume $\left\|\tilde{U}_0\tilde{U}_0^T-U_0U_0^T\right\|_F>0$. For the first term, we may transform it as
\begin{align*}
&\langle U_0\Sigma_0V_0^TZ_0^T,\tilde{U}_0\tilde{U}_0^T-U_0U_0^T \rangle=\left\|\tilde{U}_0\tilde{U}_0^T-U_0U_0^T\right\|_F \left\langle U_0\Sigma_0V_0^TZ_0^T,\frac{\tilde{U}_0\tilde{U}_0^T-U_0U_0^T}{\left\|\tilde{U}_0\tilde{U}_0^T-U_0U_0^T\right\|_F} \right\rangle\\
& \leq \left\|\tilde{U}_0\tilde{U}_0^T-U_0U_0^T\right\|_F \mathop{\sup}\limits_{W\in \mathbb{O}(n,r)}\text{tr}\left(Z_0V_0\Sigma_0U_0^T\frac{WW^T-U_0U_0^T}{\left\|WW^T-U_0U_0^T\right\|_F}\right) :=\left\|\tilde{U}_0\tilde{U}_0^T-U_0U_0^T\right\|_FT_1,
\end{align*}
Here $W$ is also constrained such that $WW^T\neq U_0U_0^T$.
Similarly for the second and third terms, we have
\begin{align*}
    &\langle Z_0V_0\Sigma_0U_0^T,\tilde{U}_0\tilde{U}_0^T-U_0U_0^T \rangle\\
    &\leq \left\|\tilde{U}_0\tilde{U}_0^T-U_0U_0^T\right\|_F \mathop{\sup}\limits_{W\in \mathbb{O}(n,r)} \text{tr}\left(U_0\Sigma_0V_0^TZ_0^T\frac{WW^T-U_0U_0^T}{\left\|WW^T-U_0U_0^T\right\|_F}\right):=\left\|\tilde{U}_0\tilde{U}_0^T-U_0U_0^T\right\|_FT_2,\\
    &\langle Z_0Z_0^T,\tilde{U}_0\tilde{U}_0^T-U_0U_0^T \rangle\\
    & \leq \left\|\tilde{U}_0\tilde{U}_0^T-U_0U_0^T\right\|_F \mathop{\sup}\limits_{W\in \mathbb{O}(n,r)}\text{tr}\left(Z_0^T\frac{WW^T-U_0U_0^T}{\left\|WW^T-U_0U_0^T\right\|_F}Z_0\right):=\left\|\tilde{U}_0\tilde{U}_0^T-U_0U_0^T\right\|_FT_3.
\end{align*}
After these steps, the three terms are bounded by something that does not depend on the estimator $\hat{U}_1$. We then introduce the following Lemma.
\begin{lemma}\label{3termsbound}
Define the set
\[
\mathcal T
=
\left\{
H(W)
=
\frac{WW^\top-U_0U_0^\top}
{\|WW^\top-U_0U_0^\top\|_F}
:
W\in \mathbb O(n,r),\ WW^\top\neq U_0U_0^\top
\right\}.
\]
There exists a constant \(C_\kappa>0\), depending only on \(\kappa\) and fixed signal constants, such that
\begin{gather*}
\mathbb E\sup_{H\in\mathcal T}
\left|
\left\langle X_0Z_0^\top,H\right\rangle
\right|
\le
C_\kappa\sigma\alpha\sqrt{nr},
\qquad
\mathbb E\sup_{H\in\mathcal T}
\left|
\left\langle Z_0X_0^\top,H\right\rangle
\right|
\le
C_\kappa\sigma\alpha\sqrt{nr},\\
\mathbb E\sup_{H\in\mathcal T}
\left|
\left\langle Z_0Z_0^\top-\sigma^2p_0I_n,H\right\rangle
\right|
\le
C_\kappa\sigma^2
\left(\sqrt{nrp_0}+nr\right).
\end{gather*}
Consequently, under \(nr\lesssim p_0\),
\begin{equation}\label{3termsboundcalculate}
\mathbb E(T_1+T_2+T_3)
\le
C_\kappa
\sqrt{nr(\sigma^2\alpha^2+\sigma^4p_0)}.
\end{equation}
\end{lemma}
For the last term in (\ref{errordecomposition}), since $U_0U_0^\top$ and
$U_1U_1^\top$ are rank-$r$ orthogonal projection matrices,
we have
\(
\operatorname{rank}(U_0U_0^\top-U_1U_1^\top)\leq 2r.
\)
Therefore, by norm duality,
\[
\begin{aligned}
&\left|
\left\langle
U_0U_0^\top-U_1U_1^\top,\,
\frac{U_0U_0^\top-\widetilde U_0\widetilde U_0^\top}
{\|U_0U_0^\top-\widetilde U_0\widetilde U_0^\top\|_F}
\right\rangle
\right|\leq
\|U_0U_0^\top-U_1U_1^\top\|_*\leq
2r\|U_0U_0^\top-U_1U_1^\top\|
\leq 2r\delta.
\end{aligned}
\]
Here we used $\|A\|_*\leq\operatorname{rank}(A)\|A\|$
and $\|A\|\leq\|A\|_F$.
Recalling that $\alpha_r\asymp\alpha$,
combining the preceding bound with (\ref{errordecomposition}) yields
\begin{align}\label{samearguto0}
&\left\|\tilde{U}_0\tilde{U}_0^T-U_0U_0^T\right\|_F^2\lesssim \left\|\tilde{U}_0\tilde{U}_0^T-U_0U_0^T\right\|_F\left(\frac{T_1+T_2+T_3+\lambda r\left\|U_0U_0^T-U_1U_1^T\right\|}{\alpha^2+\lambda}\right).
\end{align}
Taking expectation and combining with equation (\ref{3termsboundcalculate}), we finish the proof.
\end{proof}

\begin{proof}[Proof of Theorem \ref{U2hatpenalupper}]
By similar argument with the steps deriving equation (\ref{samearguto0}) in the proof of Theorem \ref{U2penalupper}, we have
\begin{align}\label{u2hatdecomposition}
&\left\|\hat{U}_0\hat{U}_0^T-U_0U_0^T\right\|_F^2\lesssim \left\|\hat{U}_0\hat{U}_0^T-U_0U_0^T\right\|_F\left(\frac{T_1+T_2+T_3+\lambda r\left\|U_0U_0^T-\hat{U}_1\hat{U}_1^T\right\|}{\alpha^2+\lambda}\right).
\end{align}
Note that when using the top $r$ SVD on $Y_1$ to estimate $\hat{U}_1$, we have by Theorem 3 in \cite{caizhang2018} that
{\small \begin{align}\label{u2hatbound}
  \mathbb{E}\left\|U_0U_0^T-\hat{U}_1\hat{U}_1^T\right\|^2\lesssim   \mathbb{E}\left\|U_0U_0^T-U_1U_1^T\right\|^2+\mathbb{E}\left\|\hat{U}_1\hat{U}_1^T-U_1U_1^T\right\|^2
  \lesssim \delta^2+\frac{n(\beta^2+p_1)}{\beta^4}.
\end{align}}
Taking expectation and combining inequalities (\ref{3termsboundcalculate}), (\ref{u2hatdecomposition}) and (\ref{u2hatbound}), we finish the proof.
\end{proof}

\begin{proof}[Proof of Theorem \ref{thm:BCV-consistency}]
We first study the fold-wise conditional expansion of the held-out BCV score.
Fix \(k\in\{1,\ldots,K\}\) and \(\lambda\in\Lambda_n\). Define
\(
Q_{k,\lambda}
=
I-\widehat P_{0,-k}(\lambda).
\)
Conditional on \(Y_{0,-k}\), \(Y_1\), and the fold split, \(Q_{k,\lambda}\) is fixed. Since \(Q_{k,\lambda}\) is computed without using the held-out target columns \(Y_{0,k}\), it is independent of the held-out target noise \(Z_{0,k}\).
Since \(Y_{0,k}=X_{0,k}+Z_{0,k}\), we have
\(
Q_{k,\lambda}Y_{0,k}
=
Q_{k,\lambda}X_{0,k}+Q_{k,\lambda}Z_{0,k}.
\)
Therefore, by the definition of the Frobenius norm and the Frobenius inner product,
\[
\begin{aligned}
\left\|Q_{k,\lambda}Y_{0,k}\right\|_F^2
=
\left\|Q_{k,\lambda}X_{0,k}\right\|_F^2
+
2\left\langle
Q_{k,\lambda}X_{0,k},
Q_{k,\lambda}Z_{0,k}
\right\rangle
+
\left\|Q_{k,\lambda}Z_{0,k}\right\|_F^2 .
\end{aligned}
\]
Here \(\langle C,D\rangle=\operatorname{tr}(C^\top D)\) denotes the Frobenius inner product.
Taking conditional expectation with respect to \(Y_{0,-k}\) and \(Y_1\), we have
\(
\mathbb E\left[
\langle Q_{k,\lambda}X_{0,k},Q_{k,\lambda}Z_{0,k}\rangle
\mid
Y_{0,-k},Y_1
\right]
=0,
\)
because the held-out noise has mean zero and is independent of \(Q_{k,\lambda}\).
Conditional on \(Y_{0,-k}\) and \(Y_1\), the matrix \(Q_{k,\lambda}\) is fixed. Write the held-out noise matrix as
\(
Z_{0,k}=(z_1,\ldots,z_{m_k}),
\) for \(z_j\in\mathbb R^n.
\)
Then
\(
\left\|Q_{k,\lambda}Z_{0,k}\right\|_F^2
=
\sum_{j=1}^{m_k}
\left\|Q_{k,\lambda}z_j\right\|_2^2 .
\)
Since the held-out noise is independent of \((Y_{0,-k},Y_1)\) and has covariance \(\sigma^2 I_n\), we have
\(
\mathbb E\left(z_jz_j^\top\mid Y_{0,-k},Y_1\right)
=
\sigma^2 I_n .
\)
Therefore,
\[
\begin{aligned}
\mathbb E\left[
\left\|Q_{k,\lambda}z_j\right\|_2^2
\mid Y_{0,-k},Y_1
\right]
&=
\mathbb E\left[
z_j^\top Q_{k,\lambda}^\top Q_{k,\lambda}z_j
\mid Y_{0,-k},Y_1
\right]=
\sigma^2
\operatorname{tr}\left(Q_{k,\lambda}^\top Q_{k,\lambda}\right).
\end{aligned}
\]
Moreover, \(Q_{k,\lambda}=I-\widehat P_{0,-k}(\lambda)\) is an orthogonal projector onto the orthogonal complement of an \(r\)-dimensional subspace. Hence
\(
Q_{k,\lambda}^\top Q_{k,\lambda}
=
Q_{k,\lambda}^2
=
Q_{k,\lambda},
\) \(
\operatorname{tr}(Q_{k,\lambda})
=
\operatorname{rank}(Q_{k,\lambda})
=
n-r.
\)
It follows that
\(
\mathbb E\left[
\left\|Q_{k,\lambda}z_j\right\|_2^2
\mid Y_{0,-k},Y_1
\right]
=
\sigma^2(n-r).
\)
Summing over the \(m_k\) held-out columns,
\begin{equation}\label{eq:QZ-expectation}
\mathbb E\left[
\left\|Q_{k,\lambda}Z_{0,k}\right\|_F^2
\mid Y_{0,-k},Y_1
\right]
=
\sigma^2 m_k(n-r).
\end{equation}
Therefore, for each fixed fold \(k\),
\(
\mathbb E\left[
\|Q_{k,\lambda}Y_{0,k}\|_F^2
\mid
Y_{0,-k},Y_1
\right]
=
\|Q_{k,\lambda}X_{0,k}\|_F^2
+
\sigma^2m_k(n-r).
\)
Define the centered and normalized BCV criterion
\[
\widetilde{\rm CV}_n(\lambda)
=
\frac1{\alpha^2}
\left[
\sum_{k=1}^K
\|Q_{k,\lambda}Y_{0,k}\|_F^2
-
\sigma^2p_0(n-r)
\right].
\]
Because
\(
{\rm Err}_{\rm BCV}(\lambda)
=
\frac1K
\sum_{k=1}^K
\|Q_{k,\lambda}Y_{0,k}\|_F^2,
\)
the minimizer of \({\rm Err}_{\rm BCV}(\lambda)\) is also the minimizer of \(\widetilde{\rm CV}_n(\lambda)\). Hence
\(
\widehat\lambda
=
\arg\min_{\lambda\in\Lambda_n}
\widetilde{\rm CV}_n(\lambda).
\)
The centering constant \(\sigma^2p_0(n-r)\) is not used in practice. It is independent of \(\lambda\) and appears only in the proof.
By the preceding expansion and the definition of $\mathcal L_n(\lambda)$, we have the deterministic decomposition
\begin{equation}\label{eq:CV-Ln-representation}
\begin{aligned}
\widetilde{\rm CV}_n(\lambda)-\mathcal L_n(\lambda)
&=
\frac1{\alpha^2}
\sum_{k=1}^K
\bigg[
2\left\langle
Q_{k,\lambda}X_{0,k},
Q_{k,\lambda}Z_{0,k}
\right\rangle
+
\left\|Q_{k,\lambda}Z_{0,k}\right\|_F^2
-
\sigma^2m_k(n-r)
\bigg].
\end{aligned}
\end{equation}
We then study the uniform concentration of the BCV curve.
For each \(k\) and \(\lambda\), define
\[
\xi_{k,\lambda}
=
2\left\langle
Q_{k,\lambda}X_{0,k},
Q_{k,\lambda}Z_{0,k}
\right\rangle
+
\left[
\left\|Q_{k,\lambda}Z_{0,k}\right\|_F^2
-
\sigma^2m_k(n-r)
\right].
\]
Then
\(
\widetilde{\rm CV}_n(\lambda)-\mathcal L_n(\lambda)
=
\frac1{\alpha^2}
\sum_{k=1}^K
\xi_{k,\lambda}.
\)
Conditional on \(Y_{0,-k}\) and \(Y_1\), the matrix \(Q_{k,\lambda}\) is fixed and the only randomness in the first term comes from the held-out noise \(Z_{0,k}\). Since \(Q_{k,\lambda}\) is an orthogonal projector,
\(
Q_{k,\lambda}^{\top}Q_{k,\lambda}=Q_{k,\lambda}.
\)
Thus,
\(
\left\langle Q_{k,\lambda}X_{0,k},Q_{k,\lambda}Z_{0,k}\right\rangle
 =
\left\langle Q_{k,\lambda}X_{0,k},Z_{0,k}\right\rangle .
\)
Therefore,
\[
2\left\langle Q_{k,\lambda}X_{0,k},Q_{k,\lambda}Z_{0,k}\right\rangle
=
2\sum_{i=1}^{n}\sum_{j=1}^{m_k}
\left(Q_{k,\lambda}X_{0,k}\right)_{ij}
\left(Z_{0,k}\right)_{ij}.
\]
We now apply the standard concentration inequality for weighted sums of independent sub-Gaussian random variables. Conditional on \(Y_{0,-k}\) and \(Y_1\), define
\(
a_{ij}=2\left(Q_{k,\lambda}X_{0,k}\right)_{ij},
\) \(
W_{ij}=\left(Z_{0,k}\right)_{ij}.
\)
Then \(\{W_{ij}:1\le i\le n,1\le j\le m_k\}\) are independent, mean-zero, sub-Gaussian random variables satisfying
\(
\max_{i,j}\|W_{ij}\|_{\psi_2}\le \kappa\sigma.
\)
By Theorem 2.6.3 of \cite{vershynin2018high}, for any \(u>0\),
\[
\mathbb P\left(
\left|
\sum_{i=1}^{n}\sum_{j=1}^{m_k}a_{ij}W_{ij}
\right|
\ge u
\,\middle|\,
Y_{0,-k},Y_1
\right)
\le
2\exp\left\{
-\frac{c u^2}
{\kappa^2\sigma^2\sum_{i=1}^{n}\sum_{j=1}^{m_k}a_{ij}^2}
\right\},
\]
where \(c>0\) is a universal constant. Since
\(
\sum_{i=1}^{n}\sum_{j=1}^{m_k}a_{ij}^2
=
4\left\|Q_{k,\lambda}X_{0,k}\right\|_F^2,
\)
taking
\(
u=C\sigma
\left\|Q_{k,\lambda}X_{0,k}\right\|_F\sqrt t
\)
with \(C>0\) sufficiently large gives
\[
\mathbb P\left(
\left|
2\left\langle Q_{k,\lambda}X_{0,k},Q_{k,\lambda}Z_{0,k}\right\rangle
\right|
\ge
C\sigma
\left\|Q_{k,\lambda}X_{0,k}\right\|_F\sqrt t
\,\middle|\,
Y_{0,-k},Y_1
\right)
\le
2e^{-t}.
\]
Equivalently, with conditional probability at least \(1-2e^{-t}\),
\[
\left|
2\left\langle Q_{k,\lambda}X_{0,k},Q_{k,\lambda}Z_{0,k}\right\rangle
\right|
\le
C\sigma
\left\|Q_{k,\lambda}X_{0,k}\right\|_F
\sqrt t .
\]
The second term is a centered quadratic form in independent sub-Gaussian variables. 
Conditional on \(\mathcal F_k=\sigma(Y_{0,-k},Y_1)\), the matrix
\(Q_{k,\lambda}\) is fixed and the held-out noise \(Z_{0,k}\) remains
independent of \(\mathcal F_k\). Let
\(
z_k=\operatorname{vec}(Z_{0,k})\in\mathbb R^{nm_k}.
\)
Then
\(
\left\|Q_{k,\lambda}Z_{0,k}\right\|_F^2
=
z_k^\top A_{k,\lambda}z_k,
\) \(
A_{k,\lambda}
=
I_{m_k}\otimes Q_{k,\lambda}^{\top}Q_{k,\lambda}.
\)
Since \(Q_{k,\lambda}\) is an orthogonal projector,
\[
Q_{k,\lambda}^{\top}Q_{k,\lambda}
=
Q_{k,\lambda},
\qquad
\|Q_{k,\lambda}\|=1,
\qquad
\|Q_{k,\lambda}\|_F^2
=
\operatorname{tr}(Q_{k,\lambda})
=
n-r.
\]
Thus
\(
\|A_{k,\lambda}\|
=
\|I_{m_k}\otimes Q_{k,\lambda}\|
=
1,
\)
and
\(
\|A_{k,\lambda}\|_F^2
=
\|I_{m_k}\otimes Q_{k,\lambda}\|_F^2
=
m_k\|Q_{k,\lambda}\|_F^2
=
m_k(n-r)
\le nm_k.
\)
By the sub-Gaussian noise assumption, conditional on \(\mathcal F_k\), the entries of
\(z_k\) are independent, mean-zero, sub-Gaussian random variables satisfying
\(
K_{\rm sg}
:=
\max_{\ell}\|(z_k)_\ell\|_{\psi_2}
\le
\kappa\sigma .
\)
Applying the Hanson--Wright inequality, for example Theorem 6.2.1 of \cite{vershynin2018high}, conditional on \(\mathcal F_k\), for any \(u>0\),
{\small \[
\mathbb P\left(
\left|
z_k^\top A_{k,\lambda}z_k
-
\mathbb E\left(z_k^\top A_{k,\lambda}z_k\mid \mathcal F_k\right)
\right|
\ge u
\,\middle|\,
\mathcal F_k
\right)
\le
2\exp\left[
-c\min\left\{
\frac{u^2}{K_{\rm sg}^4\|A_{k,\lambda}\|_F^2},
\frac{u}{K_{\rm sg}^2\|A_{k,\lambda}\|}
\right\}
\right].
\]}
Using \(K_{\rm sg}\le \kappa\sigma\), \(\|A_{k,\lambda}\|=1\), and
\(\|A_{k,\lambda}\|_F^2\le nm_k\), we have
\[
\mathbb P\left(
\left|
z_k^\top A_{k,\lambda}z_k
-
\mathbb E\left(z_k^\top A_{k,\lambda}z_k\mid \mathcal F_k\right)
\right|
\ge u
\,\middle|\,
\mathcal F_k
\right)
\le
2\exp\left[
-c'\min\left\{
\frac{u^2}{\sigma^4 nm_k},
\frac{u}{\sigma^2}
\right\}
\right],
\]
where \(c'>0\) depends only on \(\kappa\).
Taking
\(
u
=
C\sigma^2\left(\sqrt{nm_kt}+t\right)
\)
with \(C>0\) sufficiently large gives
\(
\min\left\{
\frac{u^2}{\sigma^4 nm_k},
\frac{u}{\sigma^2}
\right\}
\ge t.
\)
Therefore, with conditional probability at least \(1-2e^{-t}\),
\[
\left|
z_k^\top A_{k,\lambda}z_k
-
\mathbb E\left(z_k^\top A_{k,\lambda}z_k\mid \mathcal F_k\right)
\right|
\le
C\sigma^2\left(\sqrt{nm_kt}+t\right).
\]
Since
\(
z_k^\top A_{k,\lambda}z_k
=
\left\|Q_{k,\lambda}Z_{0,k}\right\|_F^2,
\)
and by equation (\ref{eq:QZ-expectation}),
\(
\mathbb E\left[
\left\|Q_{k,\lambda}Z_{0,k}\right\|_F^2
\mid \mathcal F_k
\right]
=
\sigma^2m_k(n-r),
\)
we obtain with conditional probability at least \(1-2e^{-t}\),
\[
\left|
\left\|Q_{k,\lambda}Z_{0,k}\right\|_F^2
-
\sigma^2m_k(n-r)
\right|
\le
C\sigma^2\left(\sqrt{nm_kt}+t\right).
\]
For fixed \(k\) and \(\lambda\), conditional on \(\mathcal F_k\), the matrix
\(Q_{k,\lambda}=I-\widehat P_{0,-k}(\lambda)\) is fixed and is independent of the held-out noise \(Z_{0,k}\). Hence the preceding sub-Gaussian linear-form bound and Hanson--Wright bound imply an unconditional bound. Taking expectations yields, for every \(t>0\),
\[
\mathbb P\left(
|\xi_{k,\lambda}|
>
C\left\{
\sigma^2\sqrt{nm_kt}
+
\sigma^2t
+
\sigma\|X_{0,k}\|_F\sqrt t
\right\}
\right)
\le
C e^{-t}.
\]
Now take
\(
t_n=A\log(KM_n),
\)
where \(A>0\) is a sufficiently large fixed constant. 
By the union bound over all \(k=1,\ldots,K\) and all
\(\lambda\in\Lambda_n\),
\[
\begin{aligned}
&\mathbb P\Bigg(
\exists\, k\in\{1,\ldots,K\},\ \lambda\in\Lambda_n
\ \text{such that} \ 
|\xi_{k,\lambda}|
>
C\left\{
\sigma^2\sqrt{nm_kt_n}
+
\sigma^2t_n
+
\sigma\|X_{0,k}\|_F\sqrt{t_n}
\right\}
\Bigg)  \\
&\qquad\le
\sum_{k=1}^K
\sum_{\lambda\in\Lambda_n}
\mathbb P\left(
|\xi_{k,\lambda}|
>
C\left\{
\sigma^2\sqrt{nm_kt_n}
+
\sigma^2t_n
+
\sigma\|X_{0,k}\|_F\sqrt{t_n}
\right\}
\right) \le
C K M_n e^{-t_n}.
\end{aligned}
\]
The large enough $A$ yields
\(
C K M_n e^{-t_n}
=
C K M_n e^{-A\log(KM_n)}
=
C(KM_n)^{1-A}
=
o(1).
\)
Hence, with probability tending to one, the bound
\[
|\xi_{k,\lambda}|
\le
C\left\{
\sigma^2\sqrt{nm_kt_n}
+
\sigma^2t_n
+
\sigma\|X_{0,k}\|_F\sqrt{t_n}
\right\}
\]
holds simultaneously for every \(k=1,\ldots,K\) and every
\(\lambda\in\Lambda_n\).
On this simultaneous event,
\[
\begin{aligned}
\sup_{\lambda\in\Lambda_n}
\left|
\sum_{k=1}^K \xi_{k,\lambda}
\right|
&\le
\sup_{\lambda\in\Lambda_n}
\sum_{k=1}^K |\xi_{k,\lambda}| \le
C\sum_{k=1}^K
\left\{
\sigma^2\sqrt{nm_kt_n}
+
\sigma^2t_n
+
\sigma\|X_{0,k}\|_F\sqrt{t_n}
\right\} \\
&=
C\left\{
\sigma^2\sqrt{nt_n}\sum_{k=1}^K\sqrt{m_k}
+
\sigma^2Kt_n
+
\sigma\sqrt{t_n}\sum_{k=1}^K\|X_{0,k}\|_F
\right\}.
\end{aligned}
\]
Now use deterministic inequalities. Since
\(
\sum_{k=1}^K m_k=p_0,
\)
Cauchy--Schwarz inequality gives
\(
\sum_{k=1}^K\sqrt{m_k}
\le
\sqrt{Kp_0}.
\)
Also,
\(
\sum_{k=1}^K\|X_{0,k}\|_F
\le
\sqrt K
\left(
\sum_{k=1}^K\|X_{0,k}\|_F^2
\right)^{1/2}
=
\sqrt K\|X_0\|_F.
\)
Because \(X_0\) has rank \(r\) and its nonzero singular values are of order \(\alpha\),
\(
\|X_0\|_F\asymp \alpha\sqrt r.
\)
Therefore,
\(
\sum_{k=1}^K\|X_{0,k}\|_F
\lesssim
\alpha\sqrt{Kr}.
\)
Recalling the representation equation (\ref{eq:CV-Ln-representation}), it follows that
\[
\sup_{\lambda\in\Lambda_n}
\left|
\widetilde{\rm CV}_n(\lambda)
-
\mathcal L_n(\lambda)
\right|
=
O_p
\left(
\frac{\sigma^2\sqrt{Knp_0t_n}}{\alpha^2}
+
\frac{\sigma^2Kt_n}{\alpha^2}
+
\frac{\sigma\sqrt{Krt_n}}{\alpha}
\right).
\]
By definition of \(b_n\),
\(
\sup_{\lambda\in\Lambda_n}
\left|
\widetilde{\rm CV}_n(\lambda)
-
\mathcal L_n(\lambda)
\right|
=
O_p(b_n)=o_p(1).
\)

Next, we prove the oracle risk consistency.
Recall the definition,
\(
\lambda_n^\star\in\Lambda_n^\star
=
\arg\min_{\lambda\in\Lambda_n}\mathcal L_n(\lambda).
\)
Since \(\widehat\lambda\) minimizes \(\widetilde{\rm CV}_n(\lambda)\),
\(
\widetilde{\rm CV}_n(\widehat\lambda)
\le
\widetilde{\rm CV}_n(\lambda_n^\star).
\)
Therefore,
\[
\begin{aligned}
\mathcal L_n(\widehat\lambda)
&\le
\widetilde{\rm CV}_n(\widehat\lambda)
+
\sup_{\lambda\in\Lambda_n}
|\widetilde{\rm CV}_n(\lambda)-\mathcal L_n(\lambda)| \le
\mathcal L_n(\lambda_n^\star)
+
2\sup_{\lambda\in\Lambda_n}
|\widetilde{\rm CV}_n(\lambda)-\mathcal L_n(\lambda)|.
\end{aligned}
\]
Therefore, combining the bound we derived,
\(
\mathcal L_n(\widehat\lambda)
-
\mathcal L_n(\lambda_n^\star)
=
O_p(b_n).
\)
Since \(\lambda_n^\star\) is a minimizer,
\(
\mathcal L_n(\lambda_n^\star)
=
\inf_{\lambda\in\Lambda_n}
\mathcal L_n(\lambda).
\)
Thus,
\(
\mathcal L_n(\widehat\lambda)
-
\inf_{\lambda\in\Lambda_n}
\mathcal L_n(\lambda)
=
O_p(b_n)=o_P(1).
\)
This proves the first part.
We can then derive the parameter consistency under \(\Delta_n\).
Fix \(\epsilon>0\), and define
\(
\mathcal A_{n,\epsilon}
=
\left\{
\lambda\in\Lambda_n:
\Delta_n(\lambda,\Lambda_n^\star)\ge\epsilon
\right\}.
\)
By assumption,
\(
\inf_{\lambda\in\mathcal A_{n,\epsilon}}
\left\{
\mathcal L_n(\lambda)
-
\inf_{\lambda'\in\Lambda_n}
\mathcal L_n(\lambda')
\right\}
=
\omega_n(\epsilon).
\)
If
\(
\Delta_n(\widehat\lambda,\Lambda_n^\star)\ge\epsilon,
\)
then \(\widehat\lambda\in\mathcal A_{n,\epsilon}\), and hence
\(
\mathcal L_n(\widehat\lambda)
-
\inf_{\lambda'\in\Lambda_n}
\mathcal L_n(\lambda')
\ge
\omega_n(\epsilon).
\)
Thus,
\[
\begin{aligned}
\mathbb P\left\{
\Delta_n(\widehat\lambda,\Lambda_n^\star)\ge\epsilon
\right\}
&\le
\mathbb P\left\{
\mathcal L_n(\widehat\lambda)
-
\inf_{\lambda'\in\Lambda_n}
\mathcal L_n(\lambda')
\ge
\omega_n(\epsilon)
\right\}.
\end{aligned}
\]
Recall that we have derived
\(
\mathcal L_n(\widehat\lambda)
-
\inf_{\lambda'\in\Lambda_n}
\mathcal L_n(\lambda')
=
O_p(b_n).
\)
Since
\(
\frac{b_n}{\omega_n(\epsilon)}
\overset{p}{\longrightarrow}0,
\)
we obtain
{\small \begin{align*}
    \mathbb P\left\{
\Delta_n(\widehat\lambda,\Lambda_n^\star)\ge\epsilon
\right\}
&\le
\mathbb P\left\{
\mathcal L_n(\widehat\lambda)
-
\inf_{\lambda'\in\Lambda_n}
\mathcal L_n(\lambda')
\ge
\omega_n(\epsilon)
\right\}\leq \mathbb P\left\{
\frac{\mathcal L_n(\widehat\lambda)
-
\inf_{\lambda'\in\Lambda_n}
\mathcal L_n(\lambda')
}{
\omega_n(\epsilon)}\geq 1
\right\}\to 0
\end{align*}}
Therefore,
\(
\Delta_n(\widehat\lambda,\Lambda_n^\star)
\overset{p}{\longrightarrow}0.
\)
If \(\Lambda_n^\star=\{\lambda_n^\star\}\), then
\(
\frac{|\widehat\lambda-\lambda_n^\star|}
{\lambda_{\rm ref}+\lambda_n^\star}
\overset{p}{\longrightarrow}0.
\)
This proves parameter consistency.

We finally give the order of the oracle minimizer.
Now impose the last assumption.
Let \(\lambda_n^\dagger\in\Lambda_n\) satisfy
\(
\lambda_n^\dagger\asymp\lambda_n^\circ,
\) where $\lambda_n^\circ=\frac{n(\alpha^2+p_0)}
{\alpha^2r\left(\delta^2+
\frac{n(\beta^2+p_1)}{\beta^4}\right)}$ is the theoretical scale.
Let \(\lambda_n^\star\in\Lambda_n^\star\) be any oracle minimizer. By definition,
\(
\mathcal L_n(\lambda_n^\star)
\le
\mathcal L_n(\lambda_n^\dagger).
\)
Suppose, for contradiction, that
\(
\lambda_n^\star<c_0\lambda_n^\circ
\) or \(
\lambda_n^\star>C_0\lambda_n^\circ.
\)
Then \(\lambda_n^\star\) belongs to the outside-basin region. By assumption, with probability tending to one,
\(
\mathcal L_n(\lambda_n^\star)
-
\mathcal L_n(\lambda_n^\dagger)
\ge
\eta_n>0.
\)
Thus,
\(
\mathcal L_n(\lambda_n^\star)
>
\mathcal L_n(\lambda_n^\dagger),
\)
which contradicts the minimizer property of \(\lambda_n^\star\).

Therefore, with probability tending to one,
\(
c_0\lambda_n^\circ
\le
\lambda_n^\star
\le
C_0\lambda_n^\circ.
\)
Hence
\(
\lambda_n^\star\asymp\lambda_n^\circ.
\)
Substituting the definition of \(\lambda_n^\circ\),
\(
\lambda_n^\star
\asymp
\frac{n(\alpha^2+p_0)}
{\alpha^2r
\left\{
\delta^2+n(\beta^2+p_1)/\beta^4
\right\}}.
\)
Since this is the same order as the theoretical \(\lambda_{\rm opt}\), we obtain
\(
\lambda_n^\star\asymp\lambda_{\rm opt}.
\)
\end{proof}

\begin{proof}[Proof of Theorem \ref{lower}]
  We first consider a parameter space with extra constraints on the singular subspace
  \begin{align}\label{paramterspace1}
\Tilde{\mathscr{F}} = \left\{\begin{array}{c}X_0 \in \mathbb{R}^{n \times p_0}\\X_1 \in \mathbb{R}^{n \times p_1}\end{array} \begin{array}{c} :\end{array}\begin{array}{c}
       X_0=(U_0^T~0_{r\times r})^T\Sigma_0V_0^T, ~U_0\in \mathbb{O}(n-r,r),\\X_1=U_1\Sigma_1V_1^T, ~U_1\in \mathbb{O}(n,r),\\ V_i\in \mathbb{O}(p_i,r),i=0,1,~
      \Sigma_0=\text{diag}(\alpha_1,...,\alpha_r),\\
      \Sigma_1=\text{diag}(\beta_1,...,\beta_r),~\left\|\sin\Theta(U_0,U_1)\right\|=\delta, \\L_1\alpha\geq \alpha_1 \geq \cdots \geq \alpha_r \geq L_2\alpha>0,\\ L_3\beta \geq \beta_1 \geq \cdots \geq \beta_r \geq L_4\beta>0
\end{array} \right\}.
    \end{align}
Without ambiguity, we sometimes use $U_0$ to denote $(U_0^T~0_{r\times r})^T$ for notational clarity. Recall the relationship between matrix norms, the condition  implies $\|U_0U_0^T-U_1U_1^T\|\leq \delta$. 
By setting limitations on the singular subspace, we have the relationship for the two parameter spaces that
\(
\Tilde{\mathscr{F}} \subset \mathscr{F}.
\)
It is also important to note that by the properties of Sin $\Theta$ distance (for example Lemma 1 in \cite{caizhang2018}), the distance between singular subspaces can be written as
\(
\left\|\sin\Theta\left(\begin{pmatrix}
    U_i\\0_{r\times r}
\end{pmatrix},\begin{pmatrix}
    U_j\\0_{r\times r}
\end{pmatrix}\right)\right\|_F=\left\|\sin\Theta(U_i,U_j)\right\|_F.
\)
Consider the estimation within the parameter space $\Tilde{\mathscr{F}}$. Suppose
\[
V_0=\begin{pmatrix}
    I_r\\ 0_{(p_0-r) \times r}
\end{pmatrix}, \quad V_1=\begin{pmatrix}
    I_r\\ 0_{(p_1-r) \times r}
\end{pmatrix}.
\]
Since $L_1,L_2,L_3,L_4$ are fixed positive constants, we may choose the singular values in this submodel to be fixed admissible multiples of $\alpha$ and $\beta$. With a slight abuse of notation, we continue to denote these multiples by $\alpha$ and $\beta$. For \(U\in \mathbb{O}(n-r,r)\),
\[
X_{0U}=\alpha \begin{pmatrix}
    U\\0_{r\times r}
\end{pmatrix}V_0^T \quad X_{1U}=\beta \left(\sqrt{1-\delta^2}\begin{pmatrix}
    U\\0_{r\times r}
\end{pmatrix}+\delta \begin{pmatrix}
    0_{(n-r)\times r}\\ I_r
\end{pmatrix}\right)V_1^T.
\]
For notational simplicity, whenever $U\in O(n-r,r)$ appears in a subspace
distance or projection matrix below, we identify it with its padded version
$(U^\top,0_{r\times r})^\top\in O(n,r)$.
Note 
\[
\begin{pmatrix}
    U\\0_{r\times r}
\end{pmatrix}^T\left(\sqrt{1-\delta^2}\begin{pmatrix}
    U\\0_{r\times r}
\end{pmatrix}+\delta \begin{pmatrix}
    0_{(n-r)\times r}\\ I_r
\end{pmatrix}\right)=\sqrt{1-\delta^2} I_r,
\]
we have the \(\sin\) \(\Theta\) distance 
\[
\left\|\sin\Theta\left(\begin{pmatrix}
    U\\0_{r\times r}
\end{pmatrix},\left(\sqrt{1-\delta^2}\begin{pmatrix}
    U\\0_{r\times r}
\end{pmatrix}+\delta \begin{pmatrix}
    0_{(n-r)\times r}\\ I_r
\end{pmatrix}\right)\right)\right\|=\delta.
\]
Thus, it is easy to verify that $X_{0U}, X_{1U}$ can be included in the parameter space \(\Tilde{\mathscr{F}}\).

It suffices to establish the lower bound on the Gaussian submodel, which is contained in the assumed sub-Gaussian model class. Therefore, we assume the elements of $Z_i$ have independent standard Gaussian distribution.
By the independence of $Z_0$ and $Z_1$, denote $P_U=P_{0U}P_{1U}$ as the joint probability measure of $Y_0$ and $Y_1$, where $P_{0U}$ and $P_{1U}$ are the probability measures of $Y_0, Y_1$, respectively. Then, we have
\(D(P_U||P_{U'})=D(P_{0U}||P_{0U'})+D(P_{1U}||P_{1U'}).
\)
By the KL-divergence between two $p$-dimensional multivariate Gaussians:
    \begin{align}\label{gaussianKL}
    &\nonumber D(N(\mu_0,\Sigma_0)||N(\mu_1,\Sigma_1))=\frac{1}{2}(tr(\Sigma_1^{-1}\Sigma_0)+(\mu_1-\mu_0)^T\Sigma_1^{-1}(\mu_1-\mu_0)-p+\log\left(\frac{\det\Sigma_1}{\det\Sigma_0}\right),
    \end{align}
we have 
\(
    D(P_{0U}||P_{0U'})=\frac{\alpha^2}{2}\left\|U-U'\right\|_F^2\), and \(
D(P_{1U}||P_{1U'})=\frac{\beta^2(1-\delta^2)}{2}\left\|U-U'\right\|_F^2.
\)
Therefore, for the KL divergence, we have
\(
D(P_U||P_{U'})=\frac{\alpha^2+\beta^2(1-\delta^2)}{2}\left\|U-U'\right\|_F^2.
\)
Consider a ball centered at \(U'_0\in\mathbb{O}(n-r,r)\) with radius $0<\epsilon<\sqrt{2r}$,\[
B(U'_0,\epsilon)=\{U'\in\mathbb{O}(n-r,r):\left\|\sin\Theta(U',U'_0)\right\|_F\leq \epsilon\}.
\]
Note that \(r\leq n/3\), \(\left\|\sin\Theta(U,U')\right\|_F=\frac{1}{\sqrt{2}}\left\|UU^T-U'U'^T\right\|_F\), based on Lemma 1 in \cite{cai2013packing}, it holds that for any $a \in (0,1)$, $\epsilon \in (0,\sqrt{2r})$, there exists $U_1',\cdots, U_m'\subset B(U'_0,\epsilon)$ such that
\[
m\geq \left(\frac{c}{a}\right)^{r(n-2r)}, \quad \mathop{\min}\limits_{1\leq i\neq j\leq m}\left\|\sin\Theta(U_i',U_j')\right\|\geq a\epsilon.
\]
By basic property of sin \(\Theta\) distances (Lemma 1 in \cite{caizhang2018}), we can find $O_i\in \mathbb{O}(r,r)$ such that
\[
\left\|U'_0-U_i'O_i\right\|_F\leq \sqrt{2}\left\|\sin\Theta(U'_0,U_i')\right\|_F\leq \sqrt{2}\epsilon.
\]
Denote $U_i=U_i'O_i\in\mathbb{O}(n-r,r)$, then
\begin{align*}
    &\mathop{\max}\limits_{1\leq i\neq j\leq m}D(P_{U_i}||P_{U_j})=\mathop{\max}\limits_{1\leq i\neq j\leq m}\frac{\alpha^2+\beta^2(1-\delta^2)}{2}\left\|U_i-U_j\right\|_F^2\\
    &\leq \frac{\alpha^2+\beta^2(1-\delta^2)}{2}\mathop{\max}\limits_{1\leq i\neq j\leq m}2(\left\|U'_0-U_i\right\|_F^2+\left\|U'_0-U_j\right\|_F^2)\leq 4\epsilon^2(\alpha^2+\beta^2(1-\delta^2)).
\end{align*}
Therefore, by Fano's lemma (Lemma 3 in \cite{yu1997fano}), applied to the
metric
\(
d(U,\hat U)
=
\left\|\sin\Theta(U,\hat U)\right\|_F\geq \left\|\sin\Theta(U,\hat U)\right\|,
\)
we have
\[
\inf_{\hat U}
\sup_{U\in\mathbb O(n-r,r)}
\mathbb{E}
\left\|\sin\Theta(U,\hat U)\right\|_F
\ge
\frac{a\epsilon}{2}
\left(
1-
\frac{
4\{\alpha^2+(1-\delta^2)\beta^2\}\epsilon^2+\log 2
}{
r(n-2r)\log(c/a)
}
\right),
\]
for any $a\in(0,1)$ and $\epsilon<\sqrt{2r}$.
By selecting
\(
a=\frac{c}{16},
\) \(
\epsilon
=
\sqrt{
\frac{r(n-2r)}
{2\{\alpha^2+(1-\delta^2)\beta^2\}}
}
\wedge \sqrt{r},
\)
we obtain
\[
\inf_{\hat U}
\sup_{U\in\mathbb O(n-r,r)}
\mathbb{E}
\left\|\sin\Theta(U,\hat U)\right\|_F
\gtrsim
\sqrt{
\frac{nr}
{\alpha^2+(1-\delta^2)\beta^2}
}.
\]
Under the assumption that
\(
\alpha^2+(1-\delta^2)\beta^2 \gtrsim p_0,
\)
we have
\(
\sqrt{
\frac{nr}
{\alpha^2+(1-\delta^2)\beta^2}
}
\gtrsim
\frac{
\left\{
nr\left[
\alpha^2+(1-\delta^2)\beta^2+p_0
\right]
\right\}^{1/2}
}{
\alpha^2+(1-\delta^2)\beta^2
}.
\)
Thus, by Lemma 6 in \cite{caizhang2018}, we have
\[
\mathop{\inf}\limits_{\hat{U}}\mathop{\sup}\limits_{(X_0,X_1)\in \Tilde{\mathscr{F}}}\mathbb{E}\left\|\sin\Theta(\hat{U},U)\right\|_F\gtrsim \frac{
\left\{
nr\left[
\alpha^2+(1-\delta^2)\beta^2+p_0
\right]
\right\}^{1/2}
}{
\alpha^2+(1-\delta^2)\beta^2
}.
\]
Finally, using
\(
\left\|
UU^\top-\hat U\hat U^\top
\right\|_F
=
\sqrt{2}
\left\|
\sin\Theta(U,\hat U)
\right\|_F
\)
and $\widetilde{\mathscr F}\subset\mathscr F$, we finish the proof.
\end{proof}

\begin{proof}[Proof of Proposition \ref{improve-to-consistent}]
    The inconsistency of the target-only estimator follows from the risk characterization in equation \eqref{svd.rate}, which is established in Theorem 3 and 4 of \cite{caizhang2018}. In fact, under condition (\ref{cond1}) and $nr\lesssim p_0$, 
    \[
    \mathop{\sup}\limits_{X_0,X_1\in \mathscr{F}}\mathbb{E}\left\|\check U_0\check U_0^T-U_0U_0^T\right\|_F\asymp \frac{\left\{nr(\alpha^2+p_0)\right\}^{1/2}}{\alpha^2}\wedge r^{1/2}\gtrsim \sqrt{\frac{p_0}{nr+p_0}}\wedge r^{1/2}
\gtrsim 1.
    \]
    Hence, the target-only estimator is inconsistent. The proof of this proposition follows by choosing the optimal $\lambda_{\text{opt}}$ or a large enough $\lambda$ in the upper bound provided in Theorem \ref{U2hatpenalupper}. The upper bound satisfies that
    \[
    \mathop{\sup}\limits_{X_0,X_1\in \mathscr{F}}\mathbb{E}\left\|\hat{U}_0\hat{U}_0^T-U_0U_0^T\right\|_F\lesssim 
        \frac{\sqrt{nr(\alpha^2+p_0)}}{\alpha^2+\lambda}+\frac{\lambda r(\delta^2+\frac{n(\beta^2+p_1)}{\beta^4})^{\frac{1}{2}}}{\alpha^2+\lambda}.
    \]
    For the second term, it always converges to $0$ whatever $\lambda$ we choose considering $r<c$. 
\begin{align}\label{secondtermconverge}
      \frac{\lambda r(\delta^2+\frac{n(\beta^2+p_1)}{\beta^4})^{\frac{1}{2}}}{\alpha^2+\lambda}\leq c\left(\delta^2+\frac{n(\beta^2+p_1)}{\beta^4}\right)^{\frac{1}{2}}\to 0.
    \end{align}
For the first term, when choosing the optimal \(\lambda_{\text{opt}} \asymp \frac{n(\alpha^2+p_0)}{\alpha^2r(\delta^2+\frac{n(\beta^2+p_1)}{\beta^4})},\) combining $r<c$, 
\begin{align}\label{firsttermoptimalconverge}
    \frac{\sqrt{nr(\alpha^2+p_0)}}{\alpha^2+\lambda_{\text{opt}}}
\lesssim \left(\delta^2+\frac{n(\beta^2+p_1)}{\beta^4}\right)\to 0.
\end{align}
Still for the first term, if the tuning parameter $\lambda$ is not optimal but a large enough one such that $\lambda \gg \sqrt{nr(nr+p_0)}$, we have 
\begin{equation}\label{firsttermlargeconverge}
\frac{\sqrt{nr(\alpha^2+p_0)}}{\alpha^2+\lambda}\lesssim \frac{\sqrt{nr(\lambda+p_0)}}{\lambda}\to 0. 
\end{equation}
Then, combining equations (\ref{secondtermconverge}), (\ref{firsttermoptimalconverge}) and (\ref{firsttermlargeconverge}) finishes the proof for convergence. 

Finally, we prove that the optimal $\lambda_{\text{opt}}$ indeed satisfies the threshold $\lambda_{\text{opt}}\gg\sqrt{nr(nr+p_0)}$. By condition (\ref{cond1}), we denote $\beta^2\asymp s \sqrt{nr(nr+p_1)},$ where $s\to \infty$, for simplicity. Considering the finite rank $r$ and the assumption $n\lesssim p_0$, the optimal parameter satisfies
\begin{align*}
    \lambda_{\text{opt}}&\asymp\frac{n(\alpha^2+p_0)}{\alpha^2\left(\delta^2+\frac{n(\beta^2+p_1)}{\beta^4}\right)}
    \gtrsim \sqrt{n(n+p_0)}\left(\delta^2+\frac{\sqrt{n}}{s\sqrt{n+p_1}}+\frac{p_1}{s^2(n+p_1)}\right)^{-1},
\end{align*}
Therefore we finish the proof by noting the term $\left(\delta^2+\frac{\sqrt{n}}{s\sqrt{n+p_1}}+\frac{p_1}{s^2(n+p_1)}\right)^{-1}\to\infty$.
\end{proof}

\begin{proof}[Proof of Proposition \ref{imrpove-to-optimalrate}]
By Theorem \ref{U2hatpenalupper}, we have 
\[
\mathop{\sup}\limits_{X_0,X_1\in \mathscr{F}}\mathbb{E}\left\|\hat{U}_0\hat{U}_0^T-U_0U_0^T\right\|_F\lesssim 
        \frac{\sqrt{nr(\alpha^2+p_0)+\lambda_{\text{opt}}^2r^2(\delta^2+\frac{n(\beta^2+p_1)}{\beta^4})}}{\alpha^2+\lambda_{\text{opt}}}.
\]
We then separately check the numerator and denominator. For the squared numerator, 
\begin{align}\label{numeratorbound}
    \nonumber&nr(\alpha^2+p_0)+\lambda_{\text{opt}}^2r^2\left(\delta^2+\frac{n(\beta^2+p_1)}{\beta^4}\right)\asymp nr(\alpha^2+p_0)+\frac{n^2(\alpha^2+p_0)^2}{\alpha^4\left(\delta^2+\frac{n(\beta^2+p_1)}{\beta^4}\right)}\\
    &\lesssim  nr(\alpha^2+p_0)+\frac{n^2(\alpha^2+p_0)^2}{\alpha^4}\frac{\beta^4}{n(\beta^2+p_1)}\lesssim nr(\alpha^2+p_0)+n\beta^2\lesssim nr(\alpha^2+\beta^2+p_0).
\end{align}
For the denominator, we have
\begin{align}\label{denominator1}
    \frac{1}{\alpha^2+\lambda_{\text{opt}}}\asymp \frac{1}{\alpha^2+\frac{n(\alpha^2+p_0)}{\alpha^2r\left(\delta^2+\frac{n(\beta^2+p_1)}{\beta^4}\right)}}\lesssim \frac{1}{\alpha^2+\frac{n}{r\left(\delta^2+\frac{n(\beta^2+p_1)}{\beta^4}\right)}}.
\end{align}
Considering the assumptions $\delta\lesssim \frac{\sqrt{n}}{\beta}$ and $\beta^2\gtrsim p_1$, we have the bound
\begin{equation}\label{denominator2}
    \frac{n}{r\left(\delta^2+\frac{n(\beta^2+p_1)}{\beta^4}\right)}\gtrsim   \frac{n}{\frac{n}{\beta^2}+\frac{n\beta^2}{\beta^4}}\gtrsim \beta^2.
\end{equation}
Therefore, combining equations (\ref{denominator1}) and (\ref{denominator2}), we have for the denominator that
\begin{equation}\label{denominatorbound}
    \frac{1}{\alpha^2+\lambda_{\text{opt}}}\lesssim \frac{1}{\alpha^2+\beta^2}.
\end{equation}
Finally, we finish the proof by combining equations (\ref{numeratorbound}) and (\ref{denominatorbound}).
\end{proof}

\begin{proof}[Proof of Theorem \ref{averagesvd}]
    Denote the first left singular vectors of $Y_0$ and $Y_1$ as
$\hat u_0$ and $\hat u_1$, respectively. Since singular vectors are
defined only up to sign, and the Average-SVD estimator depends only on the
corresponding projection matrices, without loss of generality we choose the
signs of $\hat u_0$ and $\hat u_1$ such that
$\hat u_0^\top \hat u_1 \ge 0$. Let
\(
\eta=\hat u_0^\top \hat u_1\in[0,1].
\)
For $0\leq \eta<1$, the SVD of the stacked matrix
$(\widehat u_0,\widehat u_1)$ takes the form
    \begin{align*}
    \begin{pmatrix}
        \frac{\hat{u}_0}{\sqrt{2(1+\eta)}}+\frac{\hat{u}_1}{\sqrt{2(1+\eta)}} & \frac{\hat{u}_0}{\sqrt{2(1-\eta)}}-\frac{\hat{u}_1}{\sqrt{2(1-\eta)}}
    \end{pmatrix}\begin{pmatrix}
            \sqrt{1+\eta} & 0\\0&\sqrt{1-\eta}
        \end{pmatrix}\begin{pmatrix}
            \frac{1}{\sqrt{2}} & \frac{1}{\sqrt{2}}\\\frac{1}{\sqrt{2}}& -\frac{1}{\sqrt{2}}
        \end{pmatrix}.\end{align*}
        When $\eta=1$, we have $\hat u_0=\hat u_1$, and hence the leading
left singular vector is simply $\widehat u_0$. When $\eta=0$, we take
$(\hat u_0+\hat u_1)/\sqrt{2}$ as the leading left singular vector.
Therefore, in all cases,
\(
\bar u_0
=
\frac{\hat u_0+\hat u_1}{\sqrt{2(1+\eta)}}.
\)
        We then have
        \begin{equation}\label{Ave-split}
            \left\|\bar{u}_0\bar{u}_0^T-u_0u_0^T\right\|\geq \left\|\bar{u}_0\bar{u}_0^T-\hat{u}_0\hat{u}_0^T\right\|-\left\|\hat{u}_0\hat{u}_0^T-u_0u_0^T\right\|.
        \end{equation}
        For the second term in (\ref{Ave-split}), noting the relationship that
        \begin{equation}\label{distrelation}
        \left\|\sin\Theta(\hat{u}_0,u_0)\right\|\leq \left\|\hat{u}_0\hat{u}_0^T-u_0u_0^T\right\| \leq 2\left\|\sin\Theta(\hat{u}_0,u_0)\right\|,
        \end{equation}
        by Theorem 3 in \cite{caizhang2018}, it is easy  to bound it. That is, there exists a constant $c>0$ such that
\begin{equation}\label{caizhangupperu1}
            \mathbb{E}\left\|\hat{u}_0\hat{u}_0^T-u_0u_0^T\right\|\leq \sqrt{\mathbb{E}\left\|\hat{u}_0\hat{u}_0^T-u_0u_0^T\right\|^2}\leq c\sqrt{\frac{n(\alpha^2+p_0)}{\alpha^4}}.
        \end{equation}
        For the first term in (\ref{Ave-split}), we have
        \begin{align}\label{avefirstterm}
            &\left\|\bar{u}_0\bar{u}_0^T-\hat{u}_0\hat{u}_0^T\right\|\geq \left\|\sin\Theta(\bar{u}_0,\hat{u}_0)\right\|=\sqrt{1-\left(\frac{1+\eta}{\sqrt{2(1+\eta)}}\right)^2}\geq \frac{\sqrt{1-\eta^2}}{2}.
        \end{align}
        We also note that
        \begin{equation}\label{individualu1-2relation}
            \frac{1}{2}\left\|\hat{u}_0\hat{u}_0^T-\hat{u}_1\hat{u}_1^T\right\|\leq \left\|\sin\Theta(\hat{u}_0,\hat{u}_1)\right\|=\sqrt{1-(\hat{u}_0^T\hat{u}_1)^2}=\sqrt{1-\eta^2}.
        \end{equation}
        Combining inequalities (\ref{avefirstterm}) and (\ref{individualu1-2relation}), we have
        \(
        \left\|\bar{u}_0\bar{u}_0^T-\hat{u}_0\hat{u}_0^T\right\|\geq \frac{\left\|\hat{u}_0\hat{u}_0^T-\hat{u}_1\hat{u}_1^T\right\|}{4}.
        \)
        Further,
        \begin{align*}
            \left\|\hat{u}_0\hat{u}_0^T-\hat{u}_1\hat{u}_1^T\right\|
            &\geq \left\|u_0u_0^T-u_1u_1^T\right\|-\left\|\hat{u}_0\hat{u}_0^T-u_0u_0^T\right\|-\left\|u_1u_1^T-\hat{u}_1\hat{u}_1^T\right\|.
        \end{align*}
        We know by assumption that
        \(
        \left\|u_0u_0^T-u_1u_1^T\right\|=\delta.
        \)
        Also, similar to inequality (\ref{caizhangupperu1}), we have by Theorem 3 in \cite{caizhang2018} that there exists a constant $c>0$ such that
        \(
        \mathbb{E}\left\|\hat{u}_0\hat{u}_0^T-u_0u_0^T\right\|\leq c\sqrt{\frac{n(\alpha^2+p_0)}{\alpha^4}},
        \) and
        \(\mathbb{E}\left\|\hat{u}_1\hat{u}_1^T-u_1u_1^T\right\|\leq c\sqrt{\frac{n(\beta^2+p_1)}{\beta^4}}.
        \)
        Thus, we have for the first term in (\ref{Ave-split}) that: 
        \begin{align}\label{firstterm}
            \nonumber \mathbb{E}\left\|\bar{u}_0\bar{u}_0^T-\hat{u}_0\hat{u}_0^T\right\|&\geq \frac{1}{4}\left(\mathbb{E}\left\|u_0u_0^T-u_1u_1^T\right\|-\mathbb{E}\left\|\hat{u}_0\hat{u}_0^T-u_0u_0^T\right\|-\mathbb{E}\left\|u_1u_1^T-\hat{u}_1\hat{u}_1^T\right\|\right)\\
            &\geq \frac{\delta}{4}-c\left(\sqrt{\frac{n(\alpha^2+p_0)}{\alpha^4}}+\sqrt{\frac{n(\beta^2+p_1)}{\beta^4}}\right).
        \end{align}
        Thus, combining inequalities (\ref{Ave-split}), (\ref{caizhangupperu1}) and (\ref{firstterm}), we complete the proof.
        \end{proof}

\begin{proof}[Proof of Theorem \ref{stacksvd}]
    We first study the SVD of the stacked matrix $(X_0~X_1)$. We  take the decomposition
    \(
    \begin{pmatrix}
        X_0~X_1
    \end{pmatrix}
    =\begin{pmatrix}
        u_0 & u
    \end{pmatrix}\begin{pmatrix}
        \alpha & \sqrt{1-\delta^2}\beta\\ 0 & \delta\beta
    \end{pmatrix}\begin{pmatrix}
        v_0^T & 0\\ 0 & v_1^T
    \end{pmatrix}.
    \)
    We only need to study the SVD of the middle matrix considering orthogonality. Equivalently, we can also study the eigen-decomposition of the following product matrix:
    \[
    \begin{pmatrix}
        \alpha & \sqrt{1-\delta^2}\beta\\ 0 & \delta\beta
    \end{pmatrix}\begin{pmatrix}
        \alpha & 0\\ \sqrt{1-\delta^2}\beta & \delta\beta
    \end{pmatrix}=\begin{pmatrix}
        \alpha^2+(1-\delta^2)\beta^2 & \delta\sqrt{1-\delta^2}\beta^2 \\ \delta\sqrt{1-\delta^2}\beta^2 & \delta^2\beta^2
    \end{pmatrix}.
    \]
    Through direct calculation, we have the singular values of the product matrix being
    \[\lambda_1=\frac{\alpha^2+\beta^2+\sqrt{(\alpha^2+\beta^2)^2-4\delta^2\alpha^2\beta^2}}{2},
    \qquad\lambda_2=\frac{\alpha^2+\beta^2-\sqrt{(\alpha^2+\beta^2)^2-4\delta^2\alpha^2\beta^2}}{2}.
    \]
    and the first eigenvector of the product matrix being
    \[
    \begin{pmatrix}
        \sqrt{\frac{\delta^2(1-\delta^2)\beta^4}{(\alpha^2+(1-\delta^2)\beta^2-\lambda_1)^2+\delta^2(1-\delta^2)\beta^4}} & \sqrt{\frac{(\alpha^2+(1-\delta^2)\beta^2-\lambda_1)^2}{(\alpha^2+(1-\delta^2)\beta^2-\lambda_1)^2+\delta^2(1-\delta^2)\beta^4}}
    \end{pmatrix}^T, 
    \]which could be simply denoted as $(a~b)^T$ for later analysis. For the boundary cases, $(a,b)^T$ is understood by continuous
extension; in particular, $(a,b)=(1,0)$ when $\delta=0$, while for
$\delta=1$, $(a,b)=(1,0)$ if $\alpha>\beta$ and $(a,b)=(0,1)$ if
$\beta>\alpha$. The case $\delta=1$ and $\alpha=\beta$ is excluded by
the eigengap assumption.
    Thus, we have the SVD of the stacked $(X_0~X_1)$
    \begin{equation}\label{svdofstackmatrix}
    \begin{pmatrix}
        X_0~X_1
    \end{pmatrix}=\begin{pmatrix}
        u_0 & u
    \end{pmatrix}\begin{pmatrix}
        \begin{pmatrix}
            a\\b
        \end{pmatrix} & l
    \end{pmatrix}\begin{pmatrix}
        \sqrt{\lambda_1} &0 \\ 0 & \sqrt{\lambda_2}
    \end{pmatrix}V^T,
    \end{equation}
    where $V\in \mathbb{O}(p_0+p_1,2)$ and $l\in \mathbb{O}(2,1)$ satisfying $(a~b)l=0$. Here the product of the left two matrices in (\ref{svdofstackmatrix}) is still an orthonormal matrix. The first left singular vector for the stacked signal matrix is $au_0+bu$. By definition, the Stack-SVD estimator $\hat{u}_s$ is the first singular vector of $(Y_0~Y_1)$, the noisy version of (\ref{svdofstackmatrix}). 
    By the preceding calculation, $a u_0+b u$ is the leading eigenvector of
\(
(X_0\;\;X_1)(X_0\;\;X_1)^\top,
\)
whose two nonzero eigenvalues are $\lambda_1$ and $\lambda_2$.
Moreover,
\begin{align*}
(Y_0\;\;Y_1)(Y_0\;\;Y_1)^\top-(p_0+p_1)I_n
=
(X_0\;\;X_1)(X_0\;\;X_1)^\top
+(X_0\;\;X_1)(Z_0\;\;Z_1)^\top
\\+(Z_0\;\;Z_1)(X_0\;\;X_1)^\top
+\Big\{(Z_0\;\;Z_1)(Z_0\;\;Z_1)^\top-(p_0+p_1)I_n\Big\}.
\end{align*}
Applying Corollary~1 of \cite{perturbation6} to
\(
\widehat{\Sigma}
=
(Y_0\;\;Y_1)(Y_0\;\;Y_1)^\top
\) and \(
\Sigma
=
(X_0\;\;X_1)(X_0\;\;X_1)^\top
+
(p_0+p_1)I_n,
\)
whose leading eigenvectors are $\hat u_s$ and $a u_0+b u$,
respectively, and whose population eigengap is
$\lambda_1-\lambda_2$, we have
\(
\|\sin\Theta(\hat u_s,a u_0+b u)\|
\le
\frac{
2\|\widehat{\Sigma}-\Sigma\|
}{
\lambda_1-\lambda_2
}.
\)
Moreover,
\[
\widehat{\Sigma}-\Sigma
=
(X_0\;\;X_1)(Z_0\;\;Z_1)^\top
+
(Z_0\;\;Z_1)(X_0\;\;X_1)^\top
+
(Z_0\;\;Z_1)(Z_0\;\;Z_1)^\top
-
(p_0+p_1)I_n.
\]
By Theorem~5.39 of \cite{vershyninrmt}, since
$(Z_0\;\;Z_1)V$ is an $n\times 2$ matrix with independent
isotropic sub-Gaussian rows,
\(
\|(Z_0\;\;Z_1)V\|
\le \sqrt{n}+C\sqrt{2}+t
\)
with probability at least $1-2\exp(-ct^2)$. By (\ref{svdofstackmatrix}),
\(
\|(X_0\;\;X_1)(Z_0\;\;Z_1)^\top\|
\le
\sqrt{\lambda_1}\,
\|(Z_0\;\;Z_1)V\|.
\)
Integrating the above tail bound therefore yields
\(
\mathbb{E}
\|(X_0\;\;X_1)(Z_0\;\;Z_1)^\top\|
\lesssim
\sqrt{n\lambda_1}.
\)
Similarly, applying Theorem~5.39 of \cite{vershyninrmt} to
$(Z_0\;\;Z_1)^\top$ gives
\[
\sqrt{p_0+p_1}-C\sqrt n-t
\le
s_{\min}\bigl((Z_0\;\;Z_1)^\top\bigr)
\le
s_{\max}\bigl((Z_0\;\;Z_1)^\top\bigr)
\le
\sqrt{p_0+p_1}+C\sqrt n+t
\]
with probability at least $1-2\exp(-ct^2)$. Consequently,
\[
\begin{aligned}
&
\left\|
(Z_0\;\;Z_1)(Z_0\;\;Z_1)^\top
-(p_0+p_1)I_n
\right\|\lesssim
\sqrt{n(p_0+p_1)}
+n
+\sqrt{p_0+p_1}\,t
+\sqrt n\,t+t^2.
\end{aligned}
\]
Integrating this tail bound yields
\(
\mathbb{E}
\left\|
(Z_0\;\;Z_1)(Z_0\;\;Z_1)^\top
-(p_0+p_1)I_n
\right\|
\lesssim
\sqrt{n(p_0+p_1)}+n.
\)
Since $n\lesssim p_0$ under the rank-one setup and by the assumptions, it follows that
\(
\mathbb{E}\|\widehat{\Sigma}-\Sigma\|
\lesssim
\sqrt{n\{\lambda_1+(p_0+p_1)\}}.
\)
Therefore, together with the trivial bound
$\|\sin\Theta(\hat u_s,a u_0+b u)\|\le 1$, and the eigengap assumption,
\(
\lambda_1-\lambda_2
=
\sqrt{
(\alpha^2+\beta^2)^2
-4\delta^2\alpha^2\beta^2
}
\gtrsim
\lambda_1.
\)
\[
\mathbb{E}
\|\sin\Theta(\hat u_s,a u_0+b u)\|
\lesssim
\left\{
\frac{
n\{\lambda_1+(p_0+p_1)\}
}{
(\lambda_1-\lambda_2)^2
}
\right\}^{1/2}
\wedge 1\lesssim
\left\{
\frac{
n\{\lambda_1+(p_0+p_1)\}
}{
\lambda_1^2
}
\right\}^{1/2}.
\]
Since
\(
2\lambda_1
=
\alpha^2+\beta^2+
\sqrt{
(\alpha^2+\beta^2)^2
-4\delta^2\alpha^2\beta^2
},
\)
substituting the expression for $\lambda_1$ and absorbing fixed
constants into $c$ yields
    \begin{equation}\label{part1}
        \mathbb{E}\left\|\sin\Theta(\hat{u}_s,au_0+bu )\right\|\lesssim \sqrt{\frac{n(\alpha^2+\beta^2+\sqrt{(\alpha^2+\beta^2)^2-4\delta^2\alpha^2\beta^2}+(p_0+p_1))}{(\alpha^2+\beta^2+\sqrt{(\alpha^2+\beta^2)^2-4\delta^2\alpha^2\beta^2})^2}}.
    \end{equation}
    Also, we can calculate that
    \begin{equation}\label{part2}
        \left\|\sin\Theta(u_0,au_0+bu )\right\|=\sqrt{1-(u_0^T(au_0+bu))^2}=\sqrt{1-a^2}=b.
    \end{equation}
Finally, we have
\[\left\|\sin\Theta(\hat{u}_s,u_0)\right\|\leq \left\|\sin\Theta(\hat{u}_s,au_0+bu )\right\|+\left\|\sin\Theta(au_0+bu,u_0)\right\|,\] and also
\[\left\|\sin\Theta(\hat{u}_s,u_0)\right\|\geq \left\|\sin\Theta(au_0+bu,u_0)\right\|-\left\|\sin\Theta(\hat{u}_s,au_0+bu )\right\|.\]
Combining the above two inequalities with (\ref{part1}), (\ref{part2}), and explicitly expanding the simplified notations $a,~b,~\lambda_1$ gives the final result of the theorem.
\end{proof}

\begin{proof}[Proof of Proposition \ref{OracleWeightedAVE}]
    The weighted average matrix could be written as
    \begin{align*}
        \Tilde{\Sigma}^{OR}=\sum_{i=1}^{s}\sigma_r^2(X_i)U_0U_0^T+\sum_{i=1}^{s}\sigma_r^2(X_i)(\hat{U}_i\hat{U}_i^T-U_iU_i^T)+\sum_{i=1}^{s}\sigma_r^2(X_i)(U_iU_i^T-U_0U_0^T).
    \end{align*}
    Denote 
    \(
    \Tilde{\Sigma}_0=\sum_{i=1}^{s}\sigma_r^2(X_i)U_0U_0^T,
    \)
    we have
\begin{equation}\label{Oracleperturbation}
\Tilde{\Sigma}^{OR}-\Tilde{\Sigma}_0=\sum_{i=1}^{s}\sigma_r^2(X_i)(\hat{U}_i\hat{U}_i^T-U_iU_i^T)+\sum_{i=1}^{s}\sigma_r^2(X_i)(U_iU_i^T-U_0U_0^T).
\end{equation}
It is important to note that the top $r$ eigenspaces of $\Tilde{\Sigma}^{OR}$ and $\Tilde{\Sigma}_0$ are $\Tilde{U}_0^{OR}$ and $U_0$, respectively. 
Thus, by the Davis--Kahan theorem \citep{daviskahantheorem}, we have
\begin{equation}\label{oracledaviskahan}
\left\|
\tilde U_0^{OR}(\tilde U_0^{OR})^\top
-
U_0U_0^\top
\right\|_F
\lesssim
\frac{
\left\|\tilde\Sigma^{OR}-\tilde\Sigma_0\right\|_F
}{
\lambda_r(\tilde\Sigma_0)-\lambda_{r+1}(\tilde\Sigma_0)
}
=
\frac{
\left\|\tilde\Sigma^{OR}-\tilde\Sigma_0\right\|_F
}{
\sum_{i=1}^s \sigma_r^2(X_i)
}.
\end{equation}
Consequently, we only need to control the Frobenius norm of the matrix perturbation.
By equation (\ref{Oracleperturbation}) and the triangle inequality of norms, we have
\begin{align}\label{perturbationnorm}
\nonumber \left\|\Tilde{\Sigma}^{OR}-\Tilde{\Sigma}_0\right\|_F&\leq\sum_{i=1}^{s}\sigma_r^2(X_i)\left\|\hat{U}_i\hat{U}_i^T-U_iU_i^T\right\|_F+\sum_{i=1}^{s}\sigma_r^2(X_i)\left\|U_iU_i^T-U_0U_0^T\right\|_F\\
&\lesssim \sum_{i=1}^{s}\sigma_r^2(X_i)\left\|\hat{U}_i\hat{U}_i^T-U_iU_i^T\right\|_F+\left(\sum_{i=1}^{s}\sigma_r^2(X_i)\right)\delta.
\end{align}
By Theorem 3 in \cite{caizhang2018}, it holds that
\(
\mathbb{E}\left\|\hat{U}_i\hat{U}_i^T-U_iU_i^T\right\|_F\leq c\frac{\sqrt{nr(\sigma^2_r(X_i)+p_i)}}{\sigma^2_r(X_i)}.
\)
Thus, taking expectations on both sides of equation (\ref{perturbationnorm}) yields
\begin{equation}\label{perturbationexpectation}
\mathbb{E}\left\|\Tilde{\Sigma}^{OR}-\Tilde{\Sigma}_0\right\|_F\lesssim \sum_{i=1}^{s}c\sqrt{nr(\sigma^2_r(X_i)+p_i)}+\left(\sum_{i=1}^{s}\sigma_r^2(X_i)\right)\delta.
\end{equation}
Combining equation (\ref{oracledaviskahan}) and (\ref{perturbationexpectation}), we finish the proof.
\end{proof}

\begin{proof}[Proof of Theorem \ref{weightedAVE}]
    The weighted average matrix could be written as
    \begin{align*}
        \Tilde{\Sigma}=\sum_{i=1}^{s}\hat{\sigma}_r^2(X_i)U_0U_0^T+\sum_{i=1}^{s}\hat{\sigma}_r^2(X_i)(\hat{U}_i\hat{U}_i^T-U_iU_i^T)+\sum_{i=1}^{s}\hat{\sigma}_r^2(X_i)(U_iU_i^T-U_0U_0^T).
    \end{align*}
    Denote 
    \(
    \Tilde{\Sigma}_0=\sum_{i=1}^{s}\hat{\sigma}_r^2(X_i)U_0U_0^T,
    \)
    we have
\begin{equation}\label{estperturbation}
\Tilde{\Sigma}-\Tilde{\Sigma}_0=\sum_{i=1}^{s}\hat{\sigma}_r^2(X_i)(\hat{U}_i\hat{U}_i^T-U_iU_i^T)+\sum_{i=1}^{s}\hat{\sigma}_r^2(X_i)(U_iU_i^T-U_0U_0^T).
\end{equation}
It is important to note that the top $r$ eigenspaces of
$\tilde{\Sigma}$ and $\tilde{\Sigma}_0$ are
$\tilde{U}_0$ and $U_0$, respectively. Whenever $\sum_{i=1}^s\widehat{\sigma}_r^2(X_i)>0$
(in particular, on the event $\mathscr E$ defined below),
the Davis--Kahan theorem \citep{daviskahantheorem} gives
\begin{equation}\label{estdaviskahan}
\left\|
\tilde{U}_0\tilde{U}_0^\top
-
U_0U_0^\top
\right\|_F
\lesssim
\frac{
\left\|
\tilde{\Sigma}-\tilde{\Sigma}_0
\right\|_F
}{
\lambda_r(\tilde{\Sigma}_0)
-
\lambda_{r+1}(\tilde{\Sigma}_0)
}
=
\frac{
\left\|
\tilde{\Sigma}-\tilde{\Sigma}_0
\right\|_F
}{
\sum_{i=1}^s \hat{\sigma}_r^2(X_i)
}.
\end{equation}
By equation (\ref{estperturbation}) and the triangle inequality for norms, we have
\begin{align}\label{perturbationsignalratio}
\frac{\left\|\Tilde{\Sigma}-\Tilde{\Sigma}_0\right\|_F}{\sum_{i=1}^{s}\hat{\sigma}_r^2(X_i)}\lesssim\sum_{i=1}^{s}\frac{\hat{\sigma}_r^2(X_i)}{\sum_{j=1}^{s}\hat{\sigma}_r^2(X_j)}\left\|\hat{U}_i\hat{U}_i^T-U_iU_i^T\right\|_F+\delta,
\end{align}
where the last inequality is because of $r=O(1)$.
We then only need to control the expectation of the first term in inequality (\ref{perturbationsignalratio}). For the matrix norm in that term, by Theorem 3 in \cite{caizhang2018}, it holds that
\[
\mathbb{E}\left\|\hat{U}_i\hat{U}_i^T-U_iU_i^T\right\|_F\leq c\frac{\sqrt{nr(\sigma^2_r(X_i)+p_i)}}{\sigma^2_r(X_i)}.
\]
For the estimated singular values, by Weyl's inequality, we have
\(
|\sigma_r(Y_i)-\sigma_r(X_i)|\leq \sigma_1(Z_i).
\)
By Theorem 4.4.5 in \cite{vershynin2018high}, since the entries of $Z_i$
are independent mean-zero sub-Gaussian random variables satisfying
\(
\max_{a,b}\|(Z_i)_{ab}\|_{\psi_2}\leq \kappa,
\)
for any $t>0$, we have
\[
P\left\{
\|Z_i\|
\leq
C_{\rm V}\kappa
\left(
\sqrt{n}+\sqrt{p_i}+t
\right)
\right\}
\geq
1-2\exp\{-t^2\},
\]
where $C_{\rm V}>0$ is an absolute constant. Taking
\(
t=
\frac{\sigma_r(X_i)}
{2C_{\rm V}\kappa},
\)
we construct the event
\[
\mathscr{E}_i
=
\left\{
\sigma_1(Z_i)
\leq
C_{\rm V}\kappa
\left(
\sqrt{n}+\sqrt{p_i}
\right)
+
\frac{\sigma_r(X_i)}{2}
\right\}.
\]
Then
\(
P(\mathscr{E}_i)
\geq
1-2\exp\left\{
-c_0\sigma_r^2(X_i)
\right\},
\) where \(
c_0=
\frac{1}{4C_{\rm V}^2\kappa^2}>0.
\)
Further, for the intersection of events
$\mathscr{E}=\bigcap_{i=1}^s\mathscr{E}_i$, we have
\(
P(\mathscr{E})
\geq
1-2\sum_{i=1}^s
\exp\left\{
-c_0\sigma_r^2(X_i)
\right\}.
\)
This further gives, for a generic constant $c>0$,
\[
P(\mathscr{E}^C)
\leq
c\sum_{i=1}^s
\exp\left\{
-c_0\sigma_r^2(X_i)
\right\}.
\]
By the assumption
\(
\sigma_r(X_i)
\geq
C\left(\sqrt{n}+\sqrt{p_i}\right),
\)
we have
\(
C_{\rm V}\kappa
\left(\sqrt{n}+\sqrt{p_i}\right)
\leq
\frac{C_{\rm V}\kappa}{C}\sigma_r(X_i).
\)
Therefore, under event $\mathscr{E}_i$,
\(
\sigma_1(Z_i)
\leq
\left(
\frac{1}{2}
+
\frac{C_{\rm V}\kappa}{C}
\right)
\sigma_r(X_i).
\)
By Weyl's inequality,
\[
\left(
\frac{1}{2}
-
\frac{C_{\rm V}\kappa}{C}
\right)
\sigma_r(X_i)
\leq
\sigma_r(Y_i)
\leq
\left(
\frac{3}{2}
+
\frac{C_{\rm V}\kappa}{C}
\right)
\sigma_r(X_i).
\]
Since $C$ is sufficiently large such that
$C>2C_{\rm V}\kappa$, it follows that, on $\mathscr{E}$,
\(
\sigma_r(Y_i)\asymp\sigma_r(X_i),
\) for \(
i=1,\ldots,s.
\)
Then it holds that 
\(
\frac{\hat{\sigma}_r^2(X_i)}{\sum_{j=1}^{s}\hat{\sigma}_r^2(X_j)}\leq c\frac{\sigma_r^2(X_i)}{\sum_{j=1}^{s}\sigma_r^2(X_j)}.
\)
Combining the analysis above, we take the expectation for the first term in
equation (\ref{perturbationsignalratio}) under the event $\mathscr E$. 
Then
\[
\begin{aligned}
&\mathbb E_{\mathscr E}
\sum_{i=1}^s
\frac{\hat{\sigma}_r^2(X_i)}
{\sum_{j=1}^s \hat{\sigma}_r^2(X_j)}
\left\|
\hat U_i\hat U_i^T-U_iU_i^T
\right\|_F \le
\sum_{i=1}^s
c\frac{\sigma_r^2(X_i)}
{\sum_{j=1}^s \sigma_r^2(X_j)}
\mathbb E_{\mathscr E}
\left\|
\hat U_i\hat U_i^T-U_iU_i^T
\right\|_F \\
&\le
\sum_{i=1}^s
c\frac{\sigma_r^2(X_i)}
{\sum_{j=1}^s \sigma_r^2(X_j)}
\mathbb E
\left\|
\hat U_i\hat U_i^T-U_iU_i^T
\right\|_F \le
c\frac{
\sqrt{
nr\left\{
\sum_{i=1}^s \sigma_r^2(X_i)
+
\sum_{i=1}^s p_i
\right\}
}
}{
\sum_{j=1}^s \sigma_r^2(X_j)
},
\end{aligned}
\]
where the last inequality uses that $s$ is fixed.
Thus, taking expectation on both sides of equation (\ref{perturbationsignalratio}), splitting $\mathscr{E}$, $\mathscr{E}^C$ and combining equation (\ref{estdaviskahan}) yields
\begin{align*}
&\mathbb{E}\left\|\Tilde{U}_0\Tilde{U}_0^T-U_0U_0^T\right\|_F\leq c\frac{\sqrt{nr(\sum_{i=1}^{s}\sigma^2_r(X_i)+\sum_{i=1}^{s}p_i)}}{\sum_{j=1}^{s}\sigma_r^2(X_j)}+c\sum_{i=1}^{s}\exp\{-c_0\sigma_r^2(X_i)\}+\delta.
\end{align*}
After the further assumption on the signal difference between matrices $\sigma_r(X_i)\lesssim \exp\{c_0\sigma_r^2(X_j)\}$, we have for finite $s$,
\(
   \exp\{c_0\sigma_r^2(X_i)\}\gtrsim \sum_{i=1}^s \sigma_r(X_i)\gtrsim \sqrt{\sum_{i=1}^s \sigma_r^2(X_i)}.
\)
Therefore, 
\[
\sum_{i=1}^{s}\exp\{-c_0\sigma_r^2(X_i)\}\lesssim \max_{1\leq i\leq s}\exp\{-c_0\sigma_r^2(X_i)\}\lesssim \frac{1}{\sqrt{\sum_{i=1}^s \sigma_r^2(X_i)}}\lesssim \frac{\sqrt{\sum_{i=1}^s \sigma_r^2(X_i)}}{\sum_{i=1}^s \sigma_r^2(X_i)}.
\]
Then we obtain the final result by combining the above equations.
\end{proof}

\begin{proof}[Proof of Proposition \ref{Stack-SVD}]
    By splitting at the top $r$ singular subspaces, the SVD of $Y_i$ could be written as 
    \[
    Y_i=\begin{pmatrix}
        \hat{U}_i & \hat{U}_{i*}
    \end{pmatrix}\begin{pmatrix}
        \hat{\Sigma}_i & \\ & \hat{\Sigma}_{i*}
    \end{pmatrix}\begin{pmatrix}
        \hat{V}_i^T \\ \hat{V}_{i*}^T
    \end{pmatrix},
    \]
    and the product could be written as 
    \(
    Y_iY_i^T=\hat{U}_i\hat{\Sigma}_i^2\hat{U}_i^T+\hat{U}_{i*}\hat{\Sigma}_{i*}^2\hat{U}_{i*}^T.
    \)
    It is important to note that taking the top $r$ left singular subspace of the stacked matrix $(Y_1~Y_2~\cdots ~Y_s)$ is equivalent to taking the top $r$ eigenspace of the product matrix
    \begin{align*}
    \Tilde{\Sigma}:=\begin{pmatrix}
        Y_1&\cdots&Y_s
    \end{pmatrix}\begin{pmatrix}
        Y_1^T\\\vdots \\Y_s^T
    \end{pmatrix}=\sum_{i=1}^sY_iY_i^T=\sum_{i=1}^s\hat{U}_i\hat{\Sigma}_i^2\hat{U}_i^T+\sum_{i=1}^s\hat{U}_{i*}\hat{\Sigma}_{i*}^2\hat{U}_{i*}^T.
    \end{align*}
    Denote the projection matrix of $U_i$ and $\hat{U}_i$ as $P_i=U_iU_i^T$ and $\hat{P}_i=\hat{U}_i\hat{U}_i^T$ respectively. 
    Denote 
    \[
    \Tilde{\Sigma}_0=\sum_{i=1}^sU_0\hat{\Sigma}_i^2U_0^T+(I-P_0)\sum_{i=1}^s\hat{U}_{i*}\hat{\Sigma}_{i*}^2\hat{U}_{i*}^T(I-P_0).
    \]
    We have
\begin{align}\label{stackperturbation}
\nonumber \Tilde{\Sigma}-\Tilde{\Sigma}_0&=\sum_{i=1}^s\left(\hat{U}_i\hat{\Sigma}_i^2\hat{U}_i^T-U_i\hat{\Sigma}_i^2U_i^T\right)+\sum_{i=1}^s\left(U_i\hat{\Sigma}_i^2U_i^T-U_0\hat{\Sigma}_i^2U_0^T\right)\\
&+P_0\sum_{i=1}^s\hat{U}_{i*}\hat{\Sigma}_{i*}^2\hat{U}_{i*}^T+\sum_{i=1}^s\hat{U}_{i*}\hat{\Sigma}_{i*}^2\hat{U}_{i*}^TP_0-P_0\sum_{i=1}^s\hat{U}_{i*}\hat{\Sigma}_{i*}^2\hat{U}_{i*}^TP_0.
\end{align}
By Weyl's inequality, we have
\(
|\sigma_r(Y_i)-\sigma_r(X_i)|\leq \sigma_1(Z_i).
\)
By Theorem 4.4.5 in \cite{vershynin2018high}, for an $n\times p_i$
matrix with independent mean-zero sub-Gaussian entries satisfying
$\max_{a,b}\|(Z_i)_{ab}\|_{\psi_2}\leq\kappa$, for any $t>0$,
\[
P\left\{
\|Z_i\|
\leq
C_{\rm V}\kappa
\left(
\sqrt{n}+\sqrt{p_i}+t
\right)
\right\}
\geq
1-2\exp\{-t^2\},
\]
where $C_{\rm V}>0$ is an absolute constant. Taking
\(
t=
\frac{\sigma_r(X_i)}
{C C_{\rm V}\kappa},
\)
we can construct the event
\[
\mathscr{E}_i
=
\left\{
\sigma_1(Z_i)
\leq
C_{\rm V}\kappa
\left(
\sqrt{n}+\sqrt{p_i}
\right)
+
\frac{\sigma_r(X_i)}{C}
\right\},
\]
which satisfies
\(
P(\mathscr{E}_i)
\geq
1-2\exp\left\{
-c_0\sigma_r^2(X_i)
\right\},
\)
where
\(
c_0=
\frac{1}
{C^2C_{\rm V}^2\kappa^2}>0.
\)
Further, for the intersection of events
$\mathscr{E}=\bigcap_{i=1}^s\mathscr{E}_i$, we have
\[
P(\mathscr{E})
\geq
1-2\sum_{i=1}^s
\exp\left\{
-c_0\sigma_r^2(X_i)
\right\}.
\]
It is important to note that the top $r$ eigenspace of $\Tilde{\Sigma}$ is $\check{U}_0$. By definition of  $\Tilde{\Sigma}_0$, the eigenspace of the first term of $\Tilde{\Sigma}_0$ is $U_0$ with minimum eigenvalue being $\sum_{i=1}^s\hat{\sigma}_r^2(X_i)$. The second term of $\Tilde{\Sigma}_0$ is orthogonal to $U_0$ with maximum eigenvalue being less than or equal to $\sum_{i=1}^s\hat{\sigma}_{r+1}^2(X_i)$. 
By the above analysis, under event $\mathscr{E}$, Weyl's inequality gives
\[
\frac{C+1}{C}\sigma_r(X_i)+C_{\rm V}\kappa(\sqrt{n}+\sqrt{p_i})\ge \hat{\sigma}_r(X_i)
\geq \frac{C-1}{C}\sigma_r(X_i)-C_{\rm V}\kappa(\sqrt{n}+\sqrt{p_i}).
\]
Therefore, combining the assumption
$\sigma_r(X_i)\gtrsim \sqrt{n}+\sqrt{p_i}$ with a sufficiently
large constant, 
\(
\sum_{i=1}^s \hat{\sigma}_r^2(X_i)
\lesssim
\sum_{i=1}^s \sigma_r^2(X_i),
\)
and
\(
\sum_{i=1}^s \hat{\sigma}_r^2(X_i)
-
\sum_{i=1}^s \hat{\sigma}_{r+1}^2(X_i)\).
That is, the top $r$ eigenspace of $\tilde{\Sigma}_0$ is $U_0$
and the $r$-th eigengap satisfies
\(
\sum_{i=1}^s \hat{\sigma}_r^2(X_i)
-
\sum_{i=1}^s \hat{\sigma}_{r+1}^2(X_i)
\asymp
\sum_{i=1}^s \sigma_r^2(X_i).
\)
Thus, by Davis-Kahan theorem \citep{daviskahantheorem}, we have
\begin{equation}\label{stackdaviskahan}
\left\|\check{U}_0\check{U}_0^T-U_0U_0^T\right\|_F\lesssim \frac{\left\|\Tilde{\Sigma}-\Tilde{\Sigma}_0\right\|_F}{\sum_{i=1}^{s}\sigma_r^2(X_i)}.
\end{equation}
Therefore, we need to control the expectation of the matrix norm for the perturbation $\left\|\Tilde{\Sigma}-\Tilde{\Sigma}_0\right\|_F$ under event $\mathscr{E}$.
By equation (\ref{stackperturbation}) and the triangle inequality of norms, also noting that $\hat{P}_i\hat{U}_{i*}=0$, we have
\begin{align}\label{perturbationnormstack}
\nonumber \left\|\Tilde{\Sigma}-\Tilde{\Sigma}_0\right\|_F&\leq \sum_{i=1}^s\left\|\hat{U}_i\hat{\Sigma}_i^2\hat{U}_i^T-U_i\hat{\Sigma}_i^2U_i^T\right\|_F+\sum_{i=1}^s\left\|U_i\hat{\Sigma}_i^2U_i^T-U_0\hat{\Sigma}_i^2U_0^T\right\|_F\\
&+2\sum_{i=1}^s\left\|\hat{U}_{i*}\hat{\Sigma}_{i*}^2\hat{U}_{i*}^T(P_0-\hat{P}_i)\right\|_F+\sum_{i=1}^s\left\|(P_0-\hat{P}_i)\hat{U}_{i*}\hat{\Sigma}_{i*}^2\hat{U}_{i*}^T(P_0-\hat{P}_i)\right\|_F.
\end{align}
For the last two terms, we have
\begin{align}\label{term3-1}
    \left\|\hat{U}_{i*}\hat{\Sigma}_{i*}^2\hat{U}_{i*}^T(P_0-\hat{P}_i)\right\|_F&\leq \left\|\hat{U}_{i*}\hat{\Sigma}_{i*}^2\hat{U}_{i*}^T\right\|\left\|P_0-P_i+P_i-\hat{P}_i\right\|_F.
\end{align}
Additionally, under event $\mathscr{E}$, \begin{equation}\label{term3-2}
\left\|
\hat{U}_{i*}\hat{\Sigma}_{i*}^2\hat{U}_{i*}^T
\right\|
=
\hat{\sigma}_{r+1}^2(X_i)
\leq
\|Z_i\|^2 \leq
\left\{
\frac{1}{C}\sigma_r(X_i)
+C_{\rm V}\kappa(\sqrt{n}+\sqrt{p_i})
\right\}^2
\lesssim
\sigma_r^2(X_i).\end{equation}
Also, by Theorem 3 in \cite{caizhang2018}, it holds that
\begin{equation}\label{term3-3}
\mathbb{E}\left\|\hat{P}_i-P_i\right\|_F=\mathbb{E}\left\|\hat{U}_i\hat{U}_i^T-U_iU_i^T\right\|_F\leq c\frac{\sqrt{nr(\sigma^2_r(X_i)+p_i)}}{\sigma^2_r(X_i)}.
\end{equation}
and by assumption we have
\(
\left\|P_0-P_i\right\|_F\lesssim \delta.
\) 
Combining inequalities (\ref{term3-1}), (\ref{term3-2}) and (\ref{term3-3}), under event $\mathscr{E}$, we have
\begin{align}\label{stackterm3}
    \mathbb{E}_{\mathscr{E}}\left\|\hat{U}_{i*}\hat{\Sigma}_{i*}^2\hat{U}_{i*}^T(P_0-\hat{P}_i)\right\|_F&\lesssim \sigma_r^2(X_i)\left(\frac{\sqrt{nr(\sigma^2_r(X_i)+p_i)}}{\sigma^2_r(X_i)}+\delta\right).
\end{align}
Since $P_0$ and $\hat{P}_i$ are both rank-$r$ orthogonal
projection matrices, we have
\(
\|P_0-\hat{P}_i\|_F\leq \sqrt{2r},
\)
and hence
\(
\|P_0-\hat{P}_i\|_F^2
\leq
\sqrt{2r}\|P_0-\hat{P}_i\|_F.
\)
Therefore, similarly for the last term in equation (\ref{perturbationnormstack}), under
event $\mathscr{E}$, by (\ref{term3-2}) we have
\begin{align}\label{stackterm4}
\nonumber&\mathbb{E}_{\mathscr{E}}
\left\|
(P_0-\hat{P}_i)
\hat{U}_{i*}\hat{\Sigma}_{i*}^2\hat{U}_{i*}^T
(P_0-\hat{P}_i)
\right\|_F
\leq
\mathbb{E}_{\mathscr{E}}
\left\{
\left\|
\hat{U}_{i*}\hat{\Sigma}_{i*}^2\hat{U}_{i*}^T
\right\|
\|P_0-\hat{P}_i\|_F^2
\right\}\\
&\quad\leq
\sigma_r^2(X_i)
\left\{
\|P_0-P_i\|_F
+
\mathbb{E}_{\mathscr{E}}
\|P_i-\hat{P}_i\|_F
\right\}\lesssim
\sigma_r^2(X_i)
\left(
\frac{
\sqrt{nr\{\sigma_r^2(X_i)+p_i\}}
}{
\sigma_r^2(X_i)
}
+\delta
\right).
\end{align}

Next we analyze the first two terms in equation (\ref{perturbationnormstack}). With the corresponding lowercase letters with subscript i denoting the i-th singular vector of a singular subspace, we can decompose the first term as
\begin{align}\label{stacknormfirstterm}
\left\|\hat{U}_i\hat{\Sigma}_i^2\hat{U}_i^T-U_i\hat{\Sigma}_i^2U_i^T\right\|_F=\left\|\sum_{j=1}^r\hat{\sigma}_j^2(X_i)\left(\hat{u}_{ij}\hat{u}_{ij}^T-u_{ij}u_{ij}^T\right)\right\|_F
    \leq \sum_{j=1}^r\hat{\sigma}_1^2(X_i)\left\|\hat{u}_{ij}\hat{u}_{ij}^T-u_{ij}u_{ij}^T\right\|_F.
\end{align}
Under event $\mathscr{E}$, combining the assumption that
$\sigma_j(X_i)$ are in the same order for $1\leq j\leq r$, we have
\(
\hat{\sigma}_1^2(X_i)
\lesssim
\sigma_1^2(X_i)
\lesssim
\sigma_r^2(X_i).
\)
Also, recall the assumption on the eigengap that
\(
\sigma_j^2(X_i)-\sigma_{j+1}^2(X_i)
\gtrsim \sigma_j^2(X_i).
\)
Together with the assumption that $\sigma_j(X_i)$, $j=1,\ldots,r$,
are in the same order, the adjacent squared singular-value gaps for
the $j$-th singular vector are of order $\sigma_j^2(X_i)$, with the
natural one-sided interpretation for $j=1$ and
$\sigma_{r+1}(X_i)=0$ for $j=r$.
Since $u_{ij}$ and $\hat{u}_{ij}$ are the $j$-th eigenvectors of
$X_iX_i^T+p_iI_n$ and $Y_iY_i^T$, respectively, by Corollary 1 of
\cite{perturbation6}, and noting that
$\mathbb{E}_{\mathscr{E}}L\leq\mathbb{E}L$ for any nonnegative
random variable $L$, we have
\[
\mathbb{E}_{\mathscr{E}}
\left\|
\hat{u}_{ij}\hat{u}_{ij}^T-u_{ij}u_{ij}^T
\right\|_F
\lesssim
\frac{
\mathbb{E}
\left\|
Y_iY_i^T-\left(X_iX_i^T+p_iI_n\right)
\right\|
}{
\sigma_j^2(X_i)
}.
\]
Moreover,
\(
Y_iY_i^T-\left(X_iX_i^T+p_iI_n\right)
=
X_iZ_i^T+Z_iX_i^T+
\left(Z_iZ_i^T-p_iI_n\right).
\)
Since $V_i^TV_i=I_r$ and the entries of $Z_i$ have unit variance,
\[
\begin{aligned}
\mathbb{E}\|Z_iV_i\|_F
&\leq
\left\{
\mathbb{E}\|Z_iV_i\|_F^2
\right\}^{1/2} =
\left\{
\operatorname{tr}
\left(
V_i^T\mathbb{E}[Z_i^TZ_i]V_i
\right)
\right\}^{1/2} =
\left\{
n\operatorname{tr}(V_i^TV_i)
\right\}^{1/2}
=
\sqrt{nr}.
\end{aligned}
\]
and, by Theorem 4.7.1 of \cite{vershynin2018high},
\(
\mathbb{E}
\left\|
Z_iZ_i^T-p_iI_n
\right\|
\lesssim
\sqrt{np_i}+n,
\)
we therefore have
\[
\mathbb{E}
\left\|
Y_iY_i^T-\left(X_iX_i^T+p_iI_n\right)
\right\| \lesssim
\sqrt{nr\{\sigma_j^2(X_i)+p_i\}}.
\]
Therefore,
\(
\mathbb{E}_{\mathscr{E}}
\left\|
\hat{u}_{ij}\hat{u}_{ij}^T-u_{ij}u_{ij}^T
\right\|_F
\lesssim
\frac{
\sqrt{nr\{\sigma_r^2(X_i)+p_i\}}
}{
\sigma_r^2(X_i)
}.
\)
Combining equations (\ref{stacknormfirstterm}), we have 
\begin{align}\label{stackterm1}
\mathbb{E}_{\mathscr{E}}\left\|\hat{U}_i\hat{\Sigma}_i^2\hat{U}_i^T-U_i\hat{\Sigma}_i^2U_i^T\right\|_F \lesssim \sum_{j=1}^r \sqrt{nr(\sigma_r^2(X_i)+p_i)}\lesssim \sqrt{nr(\sigma_r^2(X_i)+p_i)},
\end{align}
considering $r$ is finite. 
Similarly for the second term in equation (\ref{perturbationnormstack}), we have
\begin{align}\label{stackterm2}
    \mathbb{E}_{\mathscr{E}}\left\|U_i\hat{\Sigma}_i^2U_i^T-U_0\hat{\Sigma}_i^2U_0^T\right\|_F\lesssim \sum_{j=1}^r\sigma_r^2(X_i)\left\|u_{ij}u_{ij}^T-u_{0j}u_{0j}^T\right\|_F\leq \sigma_r^2(X_i)\delta,
\end{align}
where $u_{ij},~u_{0j}$ denote the j-th column vector of $U_i$ and $U_0$ respectively.
Therefore, combining equations (\ref{perturbationnormstack}, \ref{stackterm3}, \ref{stackterm4}, \ref{stackterm1}, \ref{stackterm2}), we have the bound
\[
\mathbb{E}_{\mathscr{E}}\left\|\Tilde{\Sigma}-\Tilde{\Sigma}_0\right\|_F\lesssim \sum_{i=1}^s\sqrt{nr(\sigma_r^2(X_i)+p_i)}+\sum_{i=1}^s\sigma_r^2(X_i)\delta.
\]
Combining with the Davis-Kahan theorem (\ref{stackdaviskahan}), it holds that
\begin{align*}
    \mathbb{E}_{\mathscr{E}}\left\|\check{U}_0\check{U}_0^T-U_0U_0^T\right\|_F\lesssim \mathbb{E}_{\mathscr{E}}\frac{\left\|\Tilde{\Sigma}-\Tilde{\Sigma}_0\right\|_F}{\sum_{i=1}^{s}\sigma_r^2(X_i)}\lesssim \frac{\sqrt{nr(\sum_{i=1}^s\sigma_r^2(X_i)+\sum_{i=1}^sp_i)}}{\sum_{i=1}^{s}\sigma_r^2(X_i)}+\delta.
\end{align*}
Splitting $\mathscr{E}$ and $\mathscr{E}^C$, the expectation satisfies
\begin{align*}
    &\mathbb{E}\left\|\check{U}_0\check{U}_0^T-U_0U_0^T\right\|_F\lesssim \frac{\sqrt{nr(\sum_{i=1}^s\sigma_r^2(X_i)+\sum_{i=1}^sp_i)}}{\sum_{i=1}^{s}\sigma_r^2(X_i)}+\sum_{i=1}^s\exp\left\{-c_0\sigma_r^2(X_i)\right\}+\delta.
\end{align*}
After the further assumption on the signal difference between matrices $\sigma_r(X_i)\lesssim \exp\{c_0\sigma_r^2(X_j)\}$, we have for finite $s$,
\[
   \exp\{c_0\sigma_r^2(X_i)\}\gtrsim \sum_{i=1}^s \sigma_r(X_i)\gtrsim \sqrt{\sum_{i=1}^s \sigma_r^2(X_i)}.
\]
Therefore, 
\[
\sum_{i=1}^{s}\exp\{-c_0\sigma_r^2(X_i)\}\lesssim \max_{1\leq i\leq s}\exp\{-c_0\sigma_r^2(X_i)\}\lesssim \frac{1}{\sqrt{\sum_{i=1}^s \sigma_r^2(X_i)}}\lesssim \frac{\sqrt{\sum_{i=1}^s \sigma_r^2(X_i)}}{\sum_{i=1}^s \sigma_r^2(X_i)}.
\]
Then we obtain the final result by combining the above equations.
\end{proof}

\begin{proof}[Proof of Corollaries \ref{weightaveragesvdpenalize} and \ref{stacksvdpenalize}]
    The results of the two corollaries are direct consequences of the bound of PT-SVD estimator and the bound of integrated subspace.
    Under the assumption of each corollary, taking expectations and combining inequalities (\ref{3termsboundcalculate}), (\ref{u2hatdecomposition}) and Theorem \ref{weightedAVE} finishes the proof of Corollary \ref{weightaveragesvdpenalize}.
    Similarly, taking expectations and combining inequalities (\ref{3termsboundcalculate}), (\ref{u2hatdecomposition}) and Proposition \ref{Stack-SVD} finishes the proof of Corollary \ref{stacksvdpenalize}.
\end{proof}

\begin{proof}[Proof of Lemma \ref{3termsbound}]
    We first record three elementary properties of the class \(\mathcal T\).
For every \(H\in\mathcal T\), there exists \(W\in \mathbb O(n,r)\) such that
\(
H=
\frac{WW^\top-U_0U_0^\top}
{\|WW^\top-U_0U_0^\top\|_F}.
\)
Since both \(WW^\top\) and \(U_0U_0^\top\) are rank-\(r\) projection matrices,
\(
\operatorname{rank}(WW^\top-U_0U_0^\top)\le 2r.
\)
Therefore,
\(
\operatorname{rank}(H)\le 2r.
\)
Also, by definition,
\(
\|H\|_F=1.
\)
Hence, by the inequality
\(
\|A\|_*\le \sqrt{\operatorname{rank}(A)}\|A\|_F,
\)
we have
\(
\|H\|_*
\le
\sqrt{2r}\|H\|_F
=
\sqrt{2r}.
\)
Finally,
\(
\operatorname{tr}(H)
=
\frac{
\operatorname{tr}(WW^\top)-\operatorname{tr}(U_0U_0^\top)
}
{\|WW^\top-U_0U_0^\top\|_F}
=0.
\)
These three properties will be used repeatedly.

We consider the first linear term.
We first bound
\(
\mathbb E\sup_{H\in\mathcal T}
\left|
\left\langle X_0Z_0^\top,H\right\rangle
\right|.
\)
Let the singular value decomposition of \(H\) be
\(
H=\sum_{j=1}^{\operatorname{rank}(H)} s_j u_j v_j^\top,
\)
where \(s_j=\sigma_j(H)\ge 0\), and \(u_j,v_j\in\mathbb R^n\) are unit vectors. Then, by linearity of the Frobenius inner product,
\(
\left\langle X_0Z_0^\top,H\right\rangle
=
\sum_{j=1}^{\operatorname{rank}(H)}
s_j
\left\langle X_0Z_0^\top,u_jv_j^\top\right\rangle .
\)
Moreover,
\[
\left\langle X_0Z_0^\top,u_jv_j^\top\right\rangle
=
\operatorname{tr}\left\{(X_0Z_0^\top)^\top u_jv_j^\top\right\}
=
\operatorname{tr}\left\{Z_0X_0^\top u_jv_j^\top\right\}
=
v_j^\top Z_0X_0^\top u_j
=
u_j^\top X_0Z_0^\top v_j .
\]
Therefore,
\(
\left|
\left\langle X_0Z_0^\top,H\right\rangle
\right|
\le
\sum_{j=1}^{\operatorname{rank}(H)}
s_j
\left|
u_j^\top X_0Z_0^\top v_j
\right|.
\)
Since \(u_j\) and \(v_j\) are unit vectors, the definition of the spectral norm gives
\(
\left|
u_j^\top X_0Z_0^\top v_j
\right|
\le
\left\|X_0Z_0^\top\right\|.
\)
It follows that
\(
\left|
\left\langle X_0Z_0^\top,H\right\rangle
\right|
\le
\left\|X_0Z_0^\top\right\|\|H\|_* .
\)
Since \(\|H\|_*\le \sqrt{2r}\), it follows that
\(
\sup_{H\in\mathcal T}
\left|
\left\langle X_0Z_0^\top,H\right\rangle
\right|
\le
\sqrt{2r}\|X_0Z_0^\top\|.
\)
Using the SVD \(X_0=U_0\Sigma_0V_0^\top\),
\(
X_0Z_0^\top
=
U_0\Sigma_0V_0^\top Z_0^\top.
\)
Therefore,
\(
\|X_0Z_0^\top\|
\le
\|\Sigma_0\|\|V_0^\top Z_0^\top\|
=
\sigma_1(X_0)\|Z_0V_0\|.
\)
By the signal strength assumption,
\(
\sigma_1(X_0)\le L_1\alpha.
\)
Thus,
\begin{equation}\label{eq:xzh-sup-bound}
\sup_{H\in\mathcal T}
\left|
\left\langle X_0Z_0^\top,H\right\rangle
\right|
\le
C\alpha\sqrt r\,\|Z_0V_0\|.
\end{equation}
It remains to bound \(\mathbb E\|Z_0V_0\|\).
Since \(V_0\in \mathbb O(p_0,r)\), for any fixed \(a\in S^{n-1}\) and \(b\in S^{r-1}\),
\[
a^\top Z_0V_0b
=
\sum_{i=1}^n\sum_{j=1}^{p_0}
a_i Z_{0,ij}(V_0b)_j.
\]
The coefficient vector has squared Euclidean norm
\(
\sum_{i=1}^n\sum_{j=1}^{p_0}
a_i^2 (V_0b)_j^2
=
1.
\)
Let \(c_{ij}=a_i(V_0b)_j\). Then
\(
a^\top Z_0V_0b
=
\sum_{i=1}^n\sum_{j=1}^{p_0}c_{ij}Z_{0,ij}.
\)
By Proposition 2.6.1 of \cite{vershynin2018high}, applied to the independent
mean-zero sub-Gaussian variables
\(
Y_{ij}=c_{ij}Z_{0,ij},
\)
we have
\[
\left\|
\sum_{i=1}^n\sum_{j=1}^{p_0}c_{ij}Z_{0,ij}
\right\|_{\psi_2}^2
\le
C
\sum_{i=1}^n\sum_{j=1}^{p_0}
\|c_{ij}Z_{0,ij}\|_{\psi_2}^2 .
\]
Using the homogeneity of the \(\psi_2\)-norm,
\(
\|c_{ij}Z_{0,ij}\|_{\psi_2}
=
|c_{ij}|\,\|Z_{0,ij}\|_{\psi_2},
\)
and the assumption \(\|Z_{0,ij}\|_{\psi_2}\le \kappa\sigma\), we obtain
\[
\left\|
a^\top Z_0V_0b
\right\|_{\psi_2}^2
\le
C\kappa^2\sigma^2
\sum_{i=1}^n\sum_{j=1}^{p_0}c_{ij}^2 .
\]
Since
\(
\sum_{i=1}^n\sum_{j=1}^{p_0}c_{ij}^2=\sum_{i=1}^n\sum_{j=1}^{p_0}
a_i^2 (V_0b)_j^2=1,
\)
it follows that
\(
\left\|
a^\top Z_0V_0b
\right\|_{\psi_2}
\le
C_\kappa\sigma .
\)
It remains to bound \(\mathbb E\|Z_0V_0\|\). For \(\varepsilon>0\), a subset \(\mathcal N\subset S^{d-1}\) is called
an \(\varepsilon\)-net of \(S^{d-1}\) under the Euclidean norm if, for
every \(x\in S^{d-1}\), there exists \(\bar x\in\mathcal N\) such that
\(
\|x-\bar x\|_2\le \varepsilon .
\) Let
\(\mathcal N_n\subset S^{n-1}\) and \(\mathcal N_r\subset S^{r-1}\)
be \(1/4\)-nets of \(S^{n-1}\) and \(S^{r-1}\), respectively. By Corollary 4.2.11 of \cite{vershynin2018high}, for every \(\varepsilon>0\),
the covering number of the Euclidean unit sphere satisfies
\(
\mathcal N(S^{d-1},\varepsilon)
\le
\left(\frac{2}{\varepsilon}+1\right)^d .
\)
Taking \(\varepsilon=1/4\), we obtain
\[
\mathcal N(S^{d-1},1/4)
\le
\left(\frac{2}{1/4}+1\right)^d
=
9^d .
\]
Therefore, we may choose \(1/4\)-nets
\(\mathcal N_n\subset S^{n-1}\) and
\(\mathcal N_r\subset S^{r-1}\) satisfying
\(
|\mathcal N_n|\le 9^n,
\) and \(
|\mathcal N_r|\le 9^r .
\)
For any matrix \(M\in\mathbb R^{n\times r}\), we claim that
\(
\|M\|
\le
2\max_{a\in\mathcal N_n,\;b\in\mathcal N_r}
|a^\top Mb|.
\)
Indeed, for any \(a\in S^{n-1}\) and \(b\in S^{r-1}\), choose
\(\bar a\in\mathcal N_n\) and \(\bar b\in\mathcal N_r\) such that
\(
\|a-\bar a\|_2\le \frac14,
\) and \(
\|b-\bar b\|_2\le \frac14.
\)
Then
\(
a^\top Mb
=
\bar a^\top M\bar b
+
(a-\bar a)^\top M\bar b
+
a^\top M(b-\bar b).
\)
Hence
\[
|a^\top Mb|
\le
|\bar a^\top M\bar b|
+
\|a-\bar a\|_2\|M\|\|\bar b\|_2
+
\|a\|_2\|M\|\|b-\bar b\|_2 .
\]
Since \(\|a-\bar a\|_2\le 1/4\), \(\|b-\bar b\|_2\le 1/4\), and
\(\|a\|_2=\|\bar b\|_2=1\), we obtain
\(
|a^\top Mb|
\le
\max_{\bar a\in\mathcal N_n,\;\bar b\in\mathcal N_r}
|\bar a^\top M\bar b|
+
\frac12\|M\|.
\)
By the property of spectral norm, taking the supremum over \(a\in S^{n-1}\) and \(b\in S^{r-1}\) gives
\[
\|M\|
\le
\max_{\bar a\in\mathcal N_n,\;\bar b\in\mathcal N_r}
|\bar a^\top M\bar b|
+
\frac12\|M\|,
\]
and therefore
\(
\|M\|
\le
2\max_{\bar a\in\mathcal N_n,\;\bar b\in\mathcal N_r}
|\bar a^\top M\bar b|.
\)
Applying this with \(M=Z_0V_0\), we have
\[
\|Z_0V_0\|
\le
2\max_{a\in\mathcal N_n,\;b\in\mathcal N_r}
|a^\top Z_0V_0b|.
\]
For fixed \(a\in\mathcal N_n\) and \(b\in\mathcal N_r\), the previous argument shows that
\(
\|a^\top Z_0V_0b\|_{\psi_2}
\le
C\kappa\sigma.
\)
For fixed \(a\in\mathcal N_n\) and \(b\in\mathcal N_r\), we have shown that
\(
\|a^\top Z_0V_0b\|_{\psi_2}\le C_0\kappa\sigma
\)
for some absolute constant \(C_0>0\). Let \(X=a^\top Z_0V_0b\). By the
definition of the \(\psi_2\)-norm,
\(
\mathbb E\exp\left(
\frac{X^2}{C_0^2\kappa^2\sigma^2}
\right)
\le 2 .
\)
Therefore, by Markov's inequality, for any \(t>0\),
\[
\begin{aligned}
\mathbb P(|X|>t)
&=
\mathbb P\left\{
\exp\left(\frac{X^2}{C_0^2\kappa^2\sigma^2}\right)
>
\exp\left(\frac{t^2}{C_0^2\kappa^2\sigma^2}\right)
\right\} \le
2\exp\left(-\frac{t^2}{C_0^2\kappa^2\sigma^2}\right).
\end{aligned}
\]
Equivalently, for \(c=1/C_0^2\),
\(
\mathbb P\left(
|a^\top Z_0V_0b|>t
\right)
\le
2\exp\left(
-\frac{ct^2}{\kappa^2\sigma^2}
\right).
\)
By the union bound,
{\small \[
\begin{aligned}
\mathbb P\left(
\max_{a\in\mathcal N_n,\;b\in\mathcal N_r}
|a^\top Z_0V_0b|>t
\right) &=
\mathbb P\left(
\bigcup_{a\in\mathcal N_n}
\bigcup_{b\in\mathcal N_r}
\left\{
|a^\top Z_0V_0b|>t
\right\}
\right) \le
\sum_{a\in\mathcal N_n}
\sum_{b\in\mathcal N_r}
\mathbb P\left(
|a^\top Z_0V_0b|>t
\right).
\end{aligned}
\]}
For each fixed pair \((a,b)\), we have
\(
\mathbb P\left(
|a^\top Z_0V_0b|>t
\right)
\le
2\exp\left(
-\frac{ct^2}{\kappa^2\sigma^2}
\right).
\)
Since \(|\mathcal N_n|\le 9^n\) and \(|\mathcal N_r|\le 9^r\),
\(
|\mathcal N_n||\mathcal N_r|
\le
9^{n+r}
=
\exp\{(n+r)\log 9\}.
\)
We have
\[
\mathbb P\left(
\max_{a\in\mathcal N_n,\;b\in\mathcal N_r}
|a^\top Z_0V_0b|>t
\right)
\le
2\exp\left(
(n+r)\log 9
-
\frac{ct^2}{\kappa^2\sigma^2}
\right).
\]
Let
\(
Y=
\max_{a\in\mathcal N_n,\;b\in\mathcal N_r}
|a^\top Z_0V_0b|.
\)
From the preceding union bound, for all \(t>0\),
\[
\mathbb P(Y>t)
\le
2\exp\left(
(n+r)\log 9-\frac{ct^2}{\kappa^2\sigma^2}
\right).
\]
Write \(d=n+r\) and \(K=\kappa\sigma\). Then
\(
\mathbb P(Y>t)
\le
2\exp\left(
d\log 9-\frac{ct^2}{K^2}
\right).
\)
Let
\(
t_0=
K\sqrt{\frac{2d\log 9}{c}}.
\)
For \(t\ge t_0\), we have
\(
d\log 9
\le
\frac{ct^2}{2K^2},
\)
and hence
\(
d\log 9-\frac{ct^2}{K^2}
\le
-\frac{ct^2}{2K^2}.
\)
Therefore, for \(t\ge t_0\),
\(
\mathbb P(Y>t)
\le
2\exp\left(-\frac{ct^2}{2K^2}\right).
\)
Using the identity
\(
\mathbb E Y=\int_0^\infty \mathbb P(Y>t)\,dt,
\)
we obtain
\[
\begin{aligned}
\mathbb E Y
&=
\int_0^{t_0}\mathbb P(Y>t)\,dt
+
\int_{t_0}^{\infty}\mathbb P(Y>t)\,dt \le
t_0
+
2\int_0^{\infty}
\exp\left(-\frac{ct^2}{2K^2}\right)\,dt \le
C K\sqrt d .
\end{aligned}
\]
Since \(K=\kappa\sigma\) and \(d=n+r\), this gives
\(
\mathbb E
\max_{a\in\mathcal N_n,\;b\in\mathcal N_r}
|a^\top Z_0V_0b|
\le
C\kappa\sigma\sqrt{n+r}.
\)
Consequently,
\[
\mathbb E\|Z_0V_0\|
\le
C\kappa\sigma\sqrt{n+r}
\le
C\kappa\sigma(\sqrt n+\sqrt r).
\]
Recall equation (\ref{eq:xzh-sup-bound}).  \(r\le n\),
\(
\sqrt r(\sqrt n+\sqrt r)
\le
2\sqrt{nr}.
\)
Therefore,
\[
\mathbb E\sup_{H\in\mathcal T}
\left|
\left\langle X_0Z_0^\top,H\right\rangle
\right|
\le
C_\kappa\sigma\alpha\sqrt{nr}.
\]
This proves the first claimed bound.

Then we analyze the second linear term. We bound
\(
\mathbb E\sup_{H\in\mathcal T}
\left|
\left\langle Z_0X_0^\top,H\right\rangle
\right|.
\)
For every \(H\in\mathcal T\), \(H\) is symmetric. Hence
\(
\left\langle Z_0X_0^\top,H\right\rangle
=
\left\langle X_0Z_0^\top,H\right\rangle.
\)
Therefore,
\[
\sup_{H\in\mathcal T}
\left|
\left\langle Z_0X_0^\top,H\right\rangle
\right|
=
\sup_{H\in\mathcal T}
\left|
\left\langle X_0Z_0^\top,H\right\rangle
\right|.
\]
Thus,
\(
\mathbb E\sup_{H\in\mathcal T}
\left|
\left\langle Z_0X_0^\top,H\right\rangle
\right|
\le
C_\kappa\sigma\alpha\sqrt{nr}.
\)

Next, we analyze the quadratic term. We now bound
\(
\mathbb E\sup_{H\in\mathcal T}
\left|
\left\langle Z_0Z_0^\top-\sigma^2p_0I_n,H\right\rangle
\right|.
\)
Since both \(Z_0Z_0^\top-\sigma^2p_0I_n\) and \(H\) are symmetric, write the spectral decomposition of \(H\) as
\(
H=\sum_{\ell=1}^{\operatorname{rank}(H)}\mu_\ell q_\ell q_\ell^\top,
\)
where \(\mu_\ell\in\mathbb R\) are the nonzero eigenvalues of \(H\), and
\(\{q_\ell\}\) are orthonormal vectors. For symmetric \(H\),
\(
\|H\|_*=\sum_{\ell=1}^{\operatorname{rank}(H)}|\mu_\ell|.
\)
Then
\[
\begin{aligned}
\left|
\left\langle Z_0Z_0^\top-\sigma^2p_0I_n,H\right\rangle
\right|
&\le
\sum_{\ell=1}^{\operatorname{rank}(H)}
|\mu_\ell|
\left\|Z_0Z_0^\top-\sigma^2p_0I_n\right\| =
\left\|Z_0Z_0^\top-\sigma^2p_0I_n\right\|
\|H\|_* .
\end{aligned}
\]
Since \(\|H\|_*\le \sqrt{2r}\),
\(
\sup_{H\in\mathcal T}
\left|
\left\langle Z_0Z_0^\top-\sigma^2p_0I_n,H\right\rangle
\right|
\le
\sqrt{2r}
\|Z_0Z_0^\top-\sigma^2p_0I_n\|.
\)
Thus it suffices to bound the expected spectral norm of the centered sample covariance matrix.
Let
\(
A=Z_0Z_0^\top-\sigma^2p_0I_n.
\)
For fixed \(u\in S^{n-1}\),
\begin{equation}\label{eq:uAu-summation}
u^\top A u
=
\|Z_0^\top u\|_2^2-\sigma^2p_0
=
\sum_{j=1}^{p_0}
\left\{(u^\top z_j)^2-\sigma^2\right\},
\end{equation}
where \(z_j\in\mathbb R^n\) is the \(j\)-th column of \(Z_0\).
For fixed \(u\), \(u^\top z_j\) is mean-zero sub-Gaussian with
\(
\|u^\top z_j\|_{\psi_2}
\le
C_\kappa\sigma.
\)
Furthermore,\[\begin{aligned}\mathbb E(u^\top z_j)^2&=\mathbb E\left(\sum_{i=1}^n u_iZ_{0,ij}\right)^2  =\sum_{i=1}^n u_i^2\mathbb E Z_{0,ij}^2+2\sum_{1\le i<\ell\le n}u_i u_\ell \mathbb E[Z_{0,ij}Z_{0,\ell j}].\end{aligned}\]Since the entries are independent and mean-zero, \(\mathbb E[Z_{0,ij}Z_{0,\ell j}]=0\) for \( i\neq \ell.\) Also, \(\mathbb E Z_{0,ij}^2=\sigma^2\). Hence \(\mathbb E(u^\top z_j)^2=\sum_{i=1}^n u_i^2\sigma^2=\sigma^2\|u\|_2^2=\sigma^2.\)
Therefore,
\(
(u^\top z_j)^2-\sigma^2
\)
is centered sub-exponential with
\(
\|(u^\top z_j)^2-\sigma^2\|_{\psi_1}
\le
C_\kappa\sigma^2.
\) 
Define
\(
X_j=(u^\top z_j)^2-\sigma^2,\) for \( j=1,\ldots,p_0.
\)
From the preceding argument,
\(
\mathbb E X_j=0,
\) and \(
\|X_j\|_{\psi_1}\le C_\kappa\sigma^2 .
\)
Moreover, since the columns \(z_1,\ldots,z_{p_0}\) of \(Z_0\) are
independent, the random variables \(X_1,\ldots,X_{p_0}\) are independent.
Applying Bernstein's inequality (e.g. Theorem 2.8.2 of \cite{vershynin2018high}) for independent centered sub-exponential
random variables, namely
\[
\mathbb P\left\{
\left|\sum_{j=1}^{p_0}X_j\right|\ge x
\right\}
\le
2\exp\left[
-c\min\left(
\frac{x^2}{\sum_{j=1}^{p_0}\|X_j\|_{\psi_1}^2},
\frac{x}{\max_{1\le j\le p_0}\|X_j\|_{\psi_1}}
\right)
\right].
\]
Also, recalling equation (\ref{eq:uAu-summation}), we obtain, for every \(x\ge 0\),
\[
\mathbb P\left(
|u^\top A u|\ge x
\right)
\le
2\exp\left[
-c\min\left(
\frac{x^2}{p_0 C_\kappa^2\sigma^4},
\frac{x}{C_\kappa\sigma^2}
\right)
\right].
\]
Now set
\(
x=L C_\kappa\sigma^2\left(\sqrt{p_0t}+t\right),
\)
where \(L>0\) is a sufficiently large absolute constant. Then
\[
\frac{x^2}{p_0C_\kappa^2\sigma^4}
=
L^2\frac{\left(\sqrt{p_0t}+t\right)^2}{p_0}
\ge
L^2\frac{p_0t}{p_0}
=
L^2t.
\]
Therefore,
\(
\min\left(
\frac{x^2}{p_0 C_\kappa^2\sigma^4},
\frac{x}{C_\kappa\sigma^2}
\right)
\ge
\min(L^2,L)t .
\)
Choosing \(L\) large enough so that
\(
c\min(L^2,L)\ge 1,
\)
we get
\[
\mathbb P\left(
|u^\top A u|
\ge
L C_\kappa\sigma^2\left(\sqrt{p_0t}+t\right)
\right)
\le
2e^{-t}.
\]
Absorbing the absolute constant \(L\) into \(C_\kappa\), we conclude that
for every \(t>0\),
\[
\mathbb P\left(
|u^\top A u|
\ge
C_\kappa\sigma^2\left(\sqrt{p_0t}+t\right)
\right)
\le
2e^{-t}.
\]
We still consider the \(1/4\)-net argument. Let \(\mathcal N\) be a \(1/4\)-net of \(S^{n-1}\), with
\(
|\mathcal N|\le 9^n.
\)
For a symmetric matrix \(A\), we have
\(
\|A\|
=
\sup_{x\in S^{n-1}} |x^\top A x|.
\)
Let \(\mathcal N\subset S^{n-1}\) be a \(1/4\)-net. For any
\(x\in S^{n-1}\), choose \(u\in\mathcal N\) such that
\(
\|x-u\|_2\le \frac14.
\)
Then
\(
x^\top A x-u^\top A u
=
(x-u)^\top A x+u^\top A(x-u).
\)
Therefore,
\[
\begin{aligned}
|x^\top A x-u^\top A u|
&\le
|(x-u)^\top A x|
+
|u^\top A(x-u)|\le
\frac14\|A\|+\frac14\|A\|
=
\frac12\|A\|.
\end{aligned}
\]
Thus,
\(
|x^\top A x|
\le
\sup_{u\in\mathcal N}|u^\top A u|
+
\frac12\|A\|.
\)
Taking the supremum over \(x\in S^{n-1}\) and using
\(
\|A\|=\sup_{x\in S^{n-1}}|x^\top A x|,
\)
we obtain
\(
\|A\|
\le
\sup_{u\in\mathcal N}|u^\top A u|
+
\frac12\|A\|.
\)
Rearranging gives
\(
\|A\|
\le
2\sup_{u\in\mathcal N}|u^\top A u|.
\)
Let
\(
M_{\mathcal N}:=\max_{u\in\mathcal N}|u^\top A u|.
\)
For every fixed \(u\in\mathcal N\), the preceding Bernstein bound gives
\[
\mathbb P\left(
|u^\top A u|
\ge
C_\kappa\sigma^2(\sqrt{p_0t}+t)
\right)
\le
2e^{-t}.
\]
Hence, by the union bound,
{\small \[
\begin{aligned}
\mathbb P\left(
M_{\mathcal N}
\ge
C_\kappa\sigma^2(\sqrt{p_0t}+t)
\right) &\le
\sum_{u\in\mathcal N}
\mathbb P\left(
|u^\top A u|
\ge
C_\kappa\sigma^2(\sqrt{p_0t}+t)
\right) \le
2|\mathcal N|e^{-t}
\le
2\exp(n\log 9-t),
\end{aligned}
\]}
where we used \(|\mathcal N|\le 9^n\). Taking
\(
t=n\log 9+s
\), combining with \(
\|A\|\le 2M_{\mathcal N},
\) and absorbing constants yields
\[
\mathbb P\left(
\|A\|
\ge
C_\kappa\sigma^2
\left\{
\sqrt{p_0(n+s)}+n+s
\right\}
\right)
\le
2e^{-s}.
\]
We now integrate the tail bound. First note that, for every \(s>0\),
\(
\sqrt{p_0(n+s)}
\le
\sqrt{np_0}+\sqrt{p_0s}.
\)
Hence the preceding tail bound implies
\[
\mathbb P\left(
\|A\|
\ge
C_\kappa\sigma^2
\left\{
\sqrt{np_0}+n+\sqrt{p_0s}+s
\right\}
\right)
\le
2e^{-s}.
\]
Equivalently, for every \(u>0\), taking
\(
s=c_0\min\left\{\frac{u^2}{p_0},u\right\}
\)
with \(c_0>0\) sufficiently small gives
\(
\sqrt{p_0s}+s\le u.
\)
Therefore, after adjusting the absolute constant in the exponent,
\[
\mathbb P\left(
\|A\|
\ge
C_\kappa\sigma^2
\left\{
\sqrt{np_0}+n+u
\right\}
\right)
\le
2\exp\left[
-c\min\left\{\frac{u^2}{p_0},u\right\}
\right].
\]
Using the identity
\(
\mathbb E\|A\|
=
\int_0^\infty
\mathbb P(\|A\|\ge t)\,dt,
\)
split the integral at
\(
C_\kappa\sigma^2(\sqrt{np_0}+n).
\)
Then
\[
\begin{aligned}
\mathbb E\|A\|\le
C_\kappa\sigma^2(\sqrt{np_0}+n)
+
\int_{C_\kappa\sigma^2(\sqrt{np_0}+n)}^\infty
\mathbb P(\|A\|\ge t)\,dt .
\end{aligned}
\]
For the integral, make the change of variables
\(
t=C_\kappa\sigma^2(\sqrt{np_0}+n+u),
\) \(
dt=C_\kappa\sigma^2\,du .
\)
When
\(
t=C_\kappa\sigma^2(\sqrt{np_0}+n),
\)
we have \(u=0\), and as \(t\to\infty\), \(u\to\infty\). Therefore,
\[
\begin{aligned}
\int_{C_\kappa\sigma^2(\sqrt{np_0}+n)}^\infty
\mathbb P(\|A\|\ge t)\,dt
&=
C_\kappa\sigma^2
\int_0^\infty
\mathbb P\left(
\|A\|
\ge
C_\kappa\sigma^2(\sqrt{np_0}+n+u)
\right)du .
\end{aligned}
\]
Consequently,
\[
\mathbb E\|A\|
\le
C_\kappa\sigma^2(\sqrt{np_0}+n) +
C_\kappa\sigma^2
\int_0^\infty
\mathbb P\left(
\|A\|
\ge
C_\kappa\sigma^2(\sqrt{np_0}+n+u)
\right)du.
\]
Using the previously established tail bound, 
we obtain
\[
\begin{aligned}
\mathbb E\|A\|
&\le
C_\kappa\sigma^2(\sqrt{np_0}+n) +
C_\kappa\sigma^2
\int_0^\infty
2\exp\left[
-c\min\left\{\frac{u^2}{p_0},u\right\}
\right]du .
\end{aligned}
\]
Splitting the last integral at \(u=p_0\), we have
\[
\begin{aligned}
\int_0^\infty
\exp\left[
-c\min\left\{\frac{u^2}{p_0},u\right\}
\right]du
&\le
\int_0^{p_0}
\exp\left(-c\frac{u^2}{p_0}\right)du
+
\int_{p_0}^{\infty}
e^{-cu}\,du  \le
C\sqrt{p_0}+C .
\end{aligned}
\]
Thus
\(
\mathbb E\|A\|
\le
C_\kappa\sigma^2
\left(
\sqrt{np_0}+n+\sqrt{p_0}+1
\right).
\)
Since \(n\ge 1\), we have \(\sqrt{p_0}\le \sqrt{np_0}\). Therefore,
\(
\mathbb E\|A\|
\le
C_\kappa\sigma^2(\sqrt{np_0}+n).
\)
Recall the bound,
\(
\mathbb E\sup_{H\in\mathcal T}
\left|
\left\langle Z_0Z_0^\top-\sigma^2p_0I_n,H\right\rangle
\right|
\le
\sqrt{2r}\mathbb E\|A\|.
\)
Hence,
\[
\mathbb E\sup_{H\in\mathcal T}
\left|
\left\langle Z_0Z_0^\top-\sigma^2p_0I_n,H\right\rangle
\right|
\le
C_\kappa\sigma^2\sqrt r(\sqrt{np_0}+n).
\]
That is,
\[
\mathbb E\sup_{H\in\mathcal T}
\left|
\left\langle Z_0Z_0^\top-\sigma^2p_0I_n,H\right\rangle
\right|
\le
C_\kappa\sigma^2
\left(
\sqrt{nrp_0}+n\sqrt r
\right).
\]
Since \(r\ge 1\),
\(
n\sqrt r\le nr.
\)
Therefore,
\(
\mathbb E\sup_{H\in\mathcal T}
\left|
\left\langle Z_0Z_0^\top-\sigma^2p_0I_n,H\right\rangle
\right|
\le
C_\kappa\sigma^2
\left(
\sqrt{nrp_0}+nr
\right).
\)
This proves the third claimed bound.

Then we combine the three bounds.
Recall the definitions 
\(
T_1
\leq
\sup_{H\in\mathcal T}
\left|
\left\langle X_0Z_0^\top,H\right\rangle
\right|,\) \(
T_2
\leq
\sup_{H\in\mathcal T}
\left|
\left\langle Z_0X_0^\top,H\right\rangle
\right|.
\)
For the quadratic term, the original definition is
\[
T_3
=
\sup_{W\in \mathbb O(n,r)}
\operatorname{tr}\left(
Z_0^\top
\frac{WW^\top-U_0U_0^\top}
{\|WW^\top-U_0U_0^\top\|_F}
Z_0
\right).
\]
For \(W\in \mathbb O(n,r)\), define
\(
H(W)
=
\frac{WW^\top-U_0U_0^\top}
{\|WW^\top-U_0U_0^\top\|_F}.
\)
Then, 
\(
\operatorname{tr}\left(Z_0^\top H(W)Z_0\right)
=
\left\langle Z_0Z_0^\top,H(W)\right\rangle .
\)
Moreover,
\(
\operatorname{tr}\{H(W)\}
=
\frac{\operatorname{tr}(WW^\top)-\operatorname{tr}(U_0U_0^\top)}
{\|WW^\top-U_0U_0^\top\|_F}
=
0,
\)
because both \(WW^\top\) and \(U_0U_0^\top\) are rank-\(r\) projection
matrices. Hence
\[
\left\langle \sigma^2p_0I_n,H(W)\right\rangle
=
\sigma^2p_0\operatorname{tr}\{H(W)\}
=
0.
\]
Therefore, we have
\(
\left\langle Z_0Z_0^\top,H(W)\right\rangle
=
\left\langle Z_0Z_0^\top-\sigma^2p_0I_n,H(W)\right\rangle .
\)
Consequently, the original quadratic term is bounded by
\(
T_3
\le
\sup_{H\in\mathcal T}
\left|
\left\langle Z_0Z_0^\top-\sigma^2p_0I_n,H\right\rangle
\right|,
\)
where
\[
\mathcal T
=
\left\{
\frac{WW^\top-U_0U_0^\top}
{\|WW^\top-U_0U_0^\top\|_F}
:
W\in \mathbb O(n,r),\;WW^\top\neq U_0U_0^\top
\right\}.
\]
Thus, it suffices to control the centered
process
\(
T_3\leq \sup_{H\in\mathcal T}
\left|
\left\langle Z_0Z_0^\top-\sigma^2p_0I_n,H\right\rangle
\right|.
\)
Combining previous steps gives
\[
\mathbb E(T_1+T_2+T_3)
\le
C_\kappa
\left[
\sigma\alpha\sqrt{nr}
+
\sigma^2\sqrt{nrp_0}
+
\sigma^2nr
\right].
\]
Under the assumption \(nr\lesssim p_0\),
\(
\sigma^2nr
\lesssim
\sigma^2\sqrt{nrp_0}.
\)
Hence,
\[
\mathbb E(T_1+T_2+T_3)
\le
C_\kappa
\left[
\sigma\alpha\sqrt{nr}
+
\sigma^2\sqrt{nrp_0}
\right].
\]
Finally, by \(a+b\le \sqrt{2(a^2+b^2)}\), we have
\[
\sigma\alpha\sqrt{nr}
+
\sigma^2\sqrt{nrp_0}
\le
\sqrt{2}
\sqrt{
nr\sigma^2\alpha^2
+
nr\sigma^4p_0
}.
\]
Thus,
\(
\mathbb E(T_1+T_2+T_3)
\le
C_\kappa
\sqrt{
nr(\sigma^2\alpha^2+\sigma^4p_0)
}.
\)
This completes the proof taking $\sigma^2=1$.
\end{proof}

\end{document}